\documentclass[11pt]{article}
  \usepackage{hyperref}
  \usepackage{graphicx}
  \usepackage[margin=1in]{geometry}
  \usepackage{amsmath,amssymb,amsthm}
  \usepackage{multirow}
  \usepackage[table]{xcolor}
  \usepackage{enumitem}

  \usepackage{array}
  \usepackage{makecell}
  \usepackage{adjustbox}
  \usepackage{colortbl}

  \usepackage{pifont}
  \newcommand{\Cm}{\ding{51}}
  \newcommand{\Xm}{\ding{55}}

  \usepackage{thmtools}

  \newtheorem{theorem}{Theorem}[section]
  \newtheorem{lemma}[theorem]{Lemma}
  \newtheorem{corollary}[theorem]{Corollary}
  \newtheorem{proposition}[theorem]{Proposition}
  
  \theoremstyle{definition}
  \newtheorem{definition}[theorem]{Definition}
  
  \newtheorem{question}{Question}[section]

  \newcommand\trav[1]{\mathcal T\!\left(#1\right)}
  \newcommand\travseq[1]{\trav{#1}^*}

  \DeclareMathOperator\locs{locs}
  \DeclareMathOperator\deficit{def}

  \everymath{\displaystyle}
  \allowdisplaybreaks

  \graphicspath{{./figures/}}

\let\realbfseries=\bfseries
\def\bfseries{\realbfseries\boldmath}

\begin{document}

\title{Gadgets and Gizmos: A Formal Model of Simulation in the Gadget Framework for Motion Planning\thanks{An earlier version of this paper was the fourth author's Master's thesis \cite{dellathesis}}}

\author{
  Lily Chung \and
  Erik D. Demaine \and
  Jenny Diomidova \and
  Della Hendrickson \and
  Victoria Hu \and
  Hayashi Layers \and
  Jayson Lynch \and
  Ritam Nag
}
\date{}

\maketitle

\begin{abstract}
  Recent work has developed a theory of motion-planning gadgets, which are a useful tool for proving hardness for a variety of problems that can be thought of in terms of an agent navigating a dynamic environment. We introduce formal objects representing motion-planning gadgets, which we call \emph{gizmos}, and ask which gizmos simulate each other---simulations between gizmos yield reductions between natural decision problems, so this has consequences for complexity.
  We define several classes of gizmos, and prove that they are closed under simulation: gizmos with some property cannot simulate gizmos without it. For several of these classes, we also find a gizmo which can simulate every gizmo in the class; this is analogous to completeness for a complexity class.
\end{abstract}

\section{Introduction}\label{sec:intro}

  \subsection{History of gadgets}\label{sec:history}

    There is a long tradition of structuring reductions, typically those in hardness proofs, around `gadgets'. Informally, a gadget in such a reduction is a local component corresponding to a portion of the input; the output instance is constructed by replacing each part of the input with the appropriate gadget. For instance, reductions from 3SAT often consist of `clause gadgets' and `variable gadgets' \cite{edgecoloring,candycrush,gareyjohnson}.

    Szab\'o \cite{graphgadgetsszabo} attributes the use of gadgets in reductions to Tutte \cite{firstgraphgadgets}, who uses a local replacement to reduce finding $f$-factors of graphs to the special case of finding perfect matchings. This graph-theoretic type of gadget has been studied in detail: for instance, Loebl \cite{graphgadgetclassification} gives a characterization of exactly the degree constraints which can be enforced with gadgets in reductions from a generalization of finding $f$-factors to the problem of partitioning a graph into edges and designated triangles. Trevisan et al.\ \cite{constraintgadgets} consider a more general class of gadgets in reductions between constraint satisfaction problems, and demonstrate a powerful way to understand the limits of these gadgets based on linear programming. They prove bounds on the efficiency of gadgets in hardness of approximation reductions, and use computer search to achieve many of these bounds.

    Much of the work involving gadgets, and particularly the study of gadgets themselves, has focused on the kinds of gadgets used for reductions between constraint satisfaction problems. In particular, these gadgets are generally useful only for reductions between problems in NP. However, there are also plenty of hardness proofs for PSPACE and other classes which are based around gadgets in a similar way \cite{nintendo,pushing3color,pspacegames,atomix}. The general strategy for proving hardness has two parts: first build some gadgets in the problem of interest, and then use these gadgets to construct an instance of a known-hard problem.

    In 2018, Demaine et al.\ \cite{2statereversible} introduced a notion of `gadget' for another broad class of problems: motion planning problems. In a motion planning problem, an `agent' must navigate an environment which changes in response to the agent's actions. This kind of problem is too dynamic for constraint-satisfaction-style gadgets to apply, and often naturally lives in PSPACE. A motion-planning gadget has some `states,' some `locations,' and some `transitions,' which say that the agent is allowed to move from one location to another while switching the state from one to another.%
    \footnote{We describe motion-planning gadgets in more detail in \autoref{sec:intro gadgets}}
    Understanding these gadgets can simplify many hardness proofs, by preemptively performing the step of showing that navigating the gadgets is hard. All that needs to be done to prove a problem related to motion planning hard is the construction of a known-hard set of gadgets.

    For instance, Demaine et al.\ \cite{pushing3color} build four simple gadgets in a block-pushing problem, and then show that these gadgets suffice for NP-hardness through a fairly involved reduction from 3-coloring graphs. However, it turns out that one of the four gadgets alone is sufficient for NP-hardness \cite{planardoors}. Holzer and Schwoon \cite{atomix} build a gadget they call a `catalyst chamber' and some auxiliary gadgets in the game Atomix, and use these to simulate finite automata. However, the catalyst chamber can easily be used to build a gadget called `symmetric self-closing doors' or `mismatched dicrumblers' (see \autoref{fig:mismatched dicrumblers}), which alone is PSPACE-complete \cite{planardoors}.%
    \footnote{This proof also applies to Ricochet Robots, which has independently been shown to be NP-hard \cite{ricochetrobots}, and perhaps other games with similar mechanics, such as Pete's Pike, which is also PSPACE-complete \cite{petespike}.}
    This example is also interesting because in Atomix, the player can make moves anywhere in the game; it does not have an `agent' in the sense of motion-planing gadgets. The reduction forces some amount of locality which allows Atomix to simulate a motion-planning agent.

    Since Demaine et al.'s work in 2018 \cite{2statereversible}, there has been significant progress in understanding the complexity of motion-planning gadgets. Demaine, Hendrickson, and Lynch\ \cite{revdetdag} characterized the complexity of multiple decision problems for two large classes of gadgets. Demaine et al.\ \cite{iogadgets} considered a fully deterministic gadget model, and proved hardness of many gadgets within it. Bosboom et al.\ \cite{planardoors} showed additional gadgets PSPACE- and NP-complete, particularly in planar settings. Jayson Lynch's thesis \cite{jaysonthesis} synthesizes many of these results and extends them in a handful of ways.

    While the work on motion-planning gadgets has primarily focused on proving hardness, another natural question to ask is when gadgets can `simulate' each other. Simulation is relevant even one is interested only in complexity, since a simulation between gadgets immediately gives a reduction between the corresponding decision problems. Several prior papers \cite{planardoors,iogadgets,revdetdag} have proven nontrivial results about gadget simulation, which we describe in \autoref{sec:sim old}.

    Since the introduction of gizmos in an earlier version of this paper \cite{dellathesis},
    there has been some work building on and utilizing these ideas.
    In her thesis \cite{hayashithesis},
    Layers investigates a few more closed classes of gizmos,
    characterizes simulability between infinitely many gizmos similar to the dicrumbler,
    and obtains RE-hardness results for several nonregular gizmos
    (corresponding to gadgets with infinitely many states).
    MIT Hardness Group \cite{push-1} uses gizmos to prove PSPACE-hardness of
    a block-pushing game called Push-1.
    To do this, they briefly describe an adaptation of the framework to a planar setting:
    `planar gizmos' have a given cyclic order of locations,
    and simulations must respect planarity.
    The key to their hardness proof is \emph{postselection}:
    after reaching the goal location, the agent will be forced to
    walk through a sequence of tunnels before actually winning,
    which restricts the configuration the network was left in.
    The language of gizmos makes it very easy to state the definition:
    the postselection of a gizmo $G$ by a traversal sequence $C$ is
    $G^C=\{X\mid XC\in G\}$.
    MIT Hardness Group also defines `nonlocal simulation', a relation that is much more general
    than our simulation but has the same implications for complexity theory.

  \subsection{Outline of this paper}\label{sec:outline}
    Gadget simulation is interesting enough to warrant its own investigation, independent of its original motivation in complexity theory. The goal of this work is to study the natural question:

    \begin{question}\label{ques:gadget sim}
      When is it possible to build some gadget out of copies of some other gadget?
    \end{question}

    Before we can begin to answer this question, we need to say what it means to build a gadget out of other gadgets; this is gadget simulation, which has not been defined carefully before. Our approach involves first defining gadgets in a completely new way.

    In \autoref{sec:intro gadgets}, we define gadgets and gadget-related terminology as they have been defined in past work: as state machines. The only new contributions in this section are the definition of a family of decision problems we call `targeted (set) reconfiguration', and names for some gadgets we introduce.

    In \autoref{sec:formalization}, we define the objects we will study, called `gizmos'. Gizmos are a formal representation of gadgets which more easily yield a natural notion of simulation than the traditional state machines. As discussed in detail in Sections~\ref{sec:multiple notions} and \ref{sec:shortcomings}, gizmos are only applicable in the context of one-player targeted set reconfiguration, which includes one-player reachability as a special case. An important special class of gizmos, called `prefix-closed' gizmos, capture one-player reachability. Another important special class, called `regular' gizmos, capture gadgets with finitely many states.

    In the remaining sections, we consider primarily regular prefix-closed gizmos. Our overarching goal is to determine when regular prefix-closed gizmos simulate other regular prefix-closed gizmos.

    In \autoref{sec:unsimulability}, we prove several negative results. That is, we prove that various classes of gizmos are `closed under simulation,' meaning gizmos in the class cannot simulate gizmos outside the class. The classes we consider include one infinite family of closed gizmo classes, called `implication properties,' and a few other closed classes. Prefix-closed is an implication property, and thus prefix-closed gizmos are closed under simulation; this justifies studying specifically simulations between prefix-closed gizmos. Regular gizmos are also closed under simulation, provided we require simulations to use only finitely many gizmos. Several of our classes correspond to natural classes of gadgets which have been defined in past work \cite{2statereversible,revdetdag,jaysonthesis}.

    In \autoref{sec:universality}, we prove several general positive results. These take the form of showing that a specific small set of (regular, prefix-closed) gizmos simulates every regular prefix-closed gizmo in some class.

    Finally, in \autoref{sec:future}, we pose many remaining open problems and potential avenues to explore which are not covered by this paper.

    We summarize most of the results in this paper in three tables. \autoref{tbl:closure} lists the classes of gizmos we prove are closed under simulation.
    \autoref{tbl:universality} lists the closed classes for which we prove that
    a small number of gizmos can simulate every gizmo in the class.
    \autoref{tbl:gadgets} lists the gadgets we define, which properties the gizmos corresponding to them satisfy, and what class they are universal for.

    \def\arraystretch{1.2}

    \begin{table}
      \centering
      \begin{tabular}{|c|c|c|c|c|}
        \hline
        Class & Def. & Closure & Arb. & Universal gadget \\\hline\hline
        All (prefix-closed) & \ref{def:prefix-closed} & \multirow{3}{*}{\ref{thm:imp prop closed}} & \multirow{3}{*}{\Cm \ref{thm:imp prop closed}} & Door (\ref{thm:door universal all}) \\\cline{1-2}\cline{5-5}
        Implication properties & \ref{def:imp prop} & & & \cellcolor{gray} \\\cline{1-2}\cline{5-5}
        Unchanging & \ref{def:unchanging} & & & Diode (\ref{thm:diode universal unchanging}) \\\hline
        Reversible & \ref{def:reversible}, \ref{def:arb reversible} & \ref{cor:reversible closed} & \Cm\ref{cor:reversible closed} & 2-toggle (\ref{thm:2-toggle universal reversible}) \\\hline
        Strictly bounded & \ref{def:strictly bounded} & \ref{thm:strictly bounded closed} & \multirow{5}{*}{\Xm \ref{lem:bounded not arb closed}} & Ordered dicrumblers (\ref{thm:ordered dicrumblers universal strictly bounded}) \\\cline{1-3}\cline{5-5}
        Weakly bounded & \ref{def:weakly bounded} & \ref{thm:weakly bounded closed} & & Brittle door (\ref{thm:brittle door universal weakly bounded}) \\\cline{1-3}\cline{5-5}
        Opening state-preserving & \multirow{3}{*}{\ref{def:state preserving}} & \multirow{3}{*}{\ref{thm:state preserving closed}} & & \\\cline{1-1}\cline{5-5}
        Closing state-preserving & & & & \\\cline{1-1}\cline{5-5}
        Undirected state-preserving & & & & \\\hline
        Balanced & \ref{def:balanced} & \ref{thm:balanced closed} & \Xm \ref{lem:balanced not arb closed} & \\\hline
      \end{tabular}
      \caption{
        Table of gizmo classes.
        ``Def.''\ and ``Closure'' point to the definition and proof of closure for each class.
        ``Arb.''\ indicates whether the class is closed under arbitrary simulation.
        When we know of one, we provide an example of a gadget universal for the class.
      }
      \label{tbl:closure}
    \end{table}

    \begin{table}
      \newcommand\ffref[2]{#1 (Fig. \lowercase{\ref{fig:#2}})}
      \newcommand\fref[1]{\ffref{#1}{#1}}
      \centering
      \begin{tabular}{|c|c|c|}
        \hline
        Thm. & Class & Universal gadget(s) \\\hline\hline
        \ref{thm:door universal all} & \multirow{3}{*}{All (prefix-closed)} & \fref{Door} \\\cline{1-1}\cline{3-3}
        \multirow{2}{*}{\ref{cor:other universal all}} & & \fref{Self-closing door} \\\cline{3-3}
                                                       & & \fref{Mismatched dicrumblers} \\\hline
        \ref{thm:2-toggle universal reversible} & \multirow{2}{*}{Reversible} & \fref{2-toggle} \\\cline{1-1}\cline{3-3}
        \ref{cor:tripwire-lock universal reversible} & & \fref{Tripwire-lock} \\\hline
        \multirow{2}{*}{\ref{cor:universal balanced}} & \multirow{2}{*}{Balanced \& reversible} & \fref{Lockable toggle} \\\cline{3-3}
                                                             & & \fref{Locking 2-toggle} \\\hline
        \ref{thm:ordered dicrumblers universal strictly bounded} & Strictly bounded & \fref{Ordered dicrumblers} \\\hline
        \ref{thm:brittle door universal weakly bounded} & Weakly bounded & \fref{Brittle door} \\\hline
        \ref{thm:universal sb zxy->zyx} & Strictly bounded \& $[ZXY\implies ZYX]$ & \fref{Matched dicrumblers} \\\hline
        \ref{thm:universal sb yx->yx'} & Strictly bounded \& $[YX\implies YX^{-1}]$ & \fref{Matched crumblers} \\\hline
        \ref{thm:universal zxy->zyx} & $[ZXY\implies ZYX]$ & \makecell{\fref{Mutually closing diodes} \\ \fref{Dicrumbler}} \\\hline
        \ref{thm:universal yx->yx'} & $[YX\implies YX^{-1}]$ & \makecell{\fref{Mutually closing wires} \\ \fref{Crumbler}} \\\hline
        \ref{thm:universal usp zxy->zyx} & Undirected state-preserving \& $[ZXY\implies ZYX]$ & \makecell{\fref{Mutually closing wires} \\ \fref{Dicrumbler}} \\\hline
        \ref{thm:universal x->xx xy->yx} & $[X\implies XX]$ \& $[XY\implies YX]$ & \fref{Mutually closing diodes} \\\hline
        \ref{thm:universal x->xx yx->yx'} & $[X\implies XX]$ \& $[YX\implies YX^{-1}]$ & \fref{Mutually closing wires} \\\hline
        \ref{thm:diode universal unchanging} & Unchanging ($[XY\implies Y]$ \& $[X,Y\implies XY]$) & \fref{Diode} \\\hline
        \ref{thm:wire universal reversible unchanging} & Unchanging \& $[X\implies X^{-1}]$ & \fref{Wire} \\\hline
      \end{tabular}
      \caption{
        Table of our universality results.
        Each row lists a class of gizmos closed under simulation,
        and one or two gadgets in that class
        such that the prefix-closed gizmos corresponding to the states of the gadgets
        can together simulate every regular prefix-closed gizmo in the class.
        Ampersands indicate intersections of gizmo classes.
      }
      \label{tbl:universality}
    \end{table}

    \begin{table}
      \newcommand{\vertrot}[1]{\adjustbox{rotate=-90,valign=b}{ #1 }}
      \centering
      \rowcolors{5}{white}{gray!20}
      \def\Di{1.02em}
      \tabcolsep=4.5pt
      \begin{tabular}{|r|c|p{\Di}p{\Di}p{\Di}p{\Di}p{\Di}p{\Di}p{\Di}p{\Di}p{\Di}|p{\Di}|p{\Di}p{\Di}p{\Di}p{\Di}p{\Di}|p{\Di}|c|}
        \hline
        && \multicolumn{9}{c|}{Implication properties} & & \multicolumn{5}{c|}{Bounded} && \\\cline{3-11}\cline{13-17}
        \multicolumn{1}{|c|}{Gadget} &
        \vertrot{Figure} &
        \vertrot{$X,Y\implies XX^{-1}Y$} &
        \vertrot{$XYZ\implies XYY^{-1}YZ$} &
        \vertrot{$ZXY\implies ZYX$} &
        \vertrot{$YX\implies YX^{-1}$} &
        \vertrot{$X\implies XX$} &
        \vertrot{$XY\implies YX$} &
        \vertrot{$XY\implies Y$} &
        \vertrot{$X,Y\implies XY$} &
        \vertrot{$X\implies X^{-1}$} &
        \vertrot{Reversible} &
        \vertrot{Strictly} &
        \vertrot{Weakly} &
        \vertrot{Opening state-preserving} &
        \vertrot{Closing state-preserving} &
        \vertrot{Undirected state-preserving} &
        \vertrot{Balanced} &
        \vertrot{Universality result}
        \\\hline

        1-toggle          & \ref{fig:1-toggle}                &\Cm&\Cm&   &   &   &   &   &   &     &\Cm  &   &   &   &   &     &\Cm& \\
        Crumbler          & \ref{fig:crumbler}                &   &   &\Cm&\Cm&   &\Cm&\Cm&   &     &     &\Cm&\Cm&\Cm&\Cm&\Cm  &\Cm& \\
        Dicrumbler        & \ref{fig:dicrumbler}              &   &   &\Cm&   &   &   &\Cm&   &     &     &\Cm&\Cm&\Cm&\Cm&\Cm  &\Cm& \\
        Door              & \ref{fig:door}                    &   &   &   &   &   &   &   &   &     &     &   &   &   &   &     &   &\ref{thm:door universal all} \\
        Mism.\ dicrumb.s  & \ref{fig:mismatched dicrumblers}  &   &   &   &   &   &   &   &   &     &     &   &   &   &   &     &   &\ref{cor:other universal all} \\
        Self-closing door & \ref{fig:self-closing door}       &   &   &   &   &   &   &   &   &     &     &   &   &   &   &     &   &\ref{cor:other universal all} \\
        2-toggle          & \ref{fig:2-toggle}                &\Cm&\Cm&   &   &   &   &   &   &     &\Cm  &   &   &   &   &     &   &\ref{thm:2-toggle universal reversible} \\
        Tripwire-lock     & \ref{fig:tripwire-lock}           &\Cm&\Cm&   &   &   &   &   &   &     &\Cm  &   &   &   &   &     &   &\ref{cor:tripwire-lock universal reversible} \\
        Locking 2-toggle  & \ref{fig:locking 2-toggle}        &\Cm&\Cm&   &   &   &   &   &   &     &\Cm  &   &   &   &   &     &\Cm&\ref{cor:universal balanced} \\
        Lockable toggle   & \ref{fig:lockable toggle}         &\Cm&\Cm&   &   &   &   &   &   &     &\Cm  &   &   &   &   &     &\Cm&\ref{cor:universal balanced} \\
        Ord.\ dicrumb.s   & \ref{fig:ordered dicrumblers}     &   &   &   &   &   &   &   &   &     &     &\Cm&\Cm&\Cm&\Cm&\Cm  &\Cm&\ref{thm:ordered dicrumblers universal strictly bounded}\\
        Brittle door      & \ref{fig:brittle door}            &   &   &   &   &   &   &   &   &     &     &   &\Cm&   &   &     &   &\ref{thm:brittle door universal weakly bounded} \\
        Mat. dicrumb.s    & \ref{fig:matched dicrumblers}     &   &   &\Cm&   &   &\Cm&\Cm&   &     &     &\Cm&\Cm&\Cm&\Cm&\Cm  &\Cm&\ref{thm:universal sb zxy->zyx} \\
        Mat. crumb.s      & \ref{fig:matched crumblers}       &   &   &\Cm&\Cm&   &\Cm&\Cm&   &     &     &\Cm&\Cm&\Cm&\Cm&\Cm  &\Cm&\ref{thm:universal sb yx->yx'} \\
        Mut.\ cl.\ diodes & \ref{fig:mutually closing diodes} &   &   &\Cm&   &\Cm&\Cm&\Cm&   &     &     &   &\Cm&\Cm&   &     &   &\ref{thm:universal x->xx xy->yx} \\
        Mut.\ cl.\ wires  & \ref{fig:mutually closing wires}  &   &\Cm&\Cm&\Cm&\Cm&\Cm&\Cm&   &\Cm  &     &   &\Cm&\Cm&   &\Cm  &   &\ref{thm:universal x->xx yx->yx'} \\
        Diode             & \ref{fig:diode}                   &   &   &\Cm&   &\Cm&\Cm&\Cm&\Cm&     &     &   &\Cm&\Cm&\Cm&     &   &\ref{thm:diode universal unchanging} \\
        Wire              & \ref{fig:wire}                    &\Cm&\Cm&\Cm&\Cm&\Cm&\Cm&\Cm&\Cm&\Cm  &\Cm  &   &\Cm&\Cm&\Cm&\Cm  &   &\ref{thm:wire universal reversible unchanging} \\
        \hline
      \end{tabular}
      \caption{
        Table of gadgets. A check indicates that every
        gizmo corresponding to a state of the gadget with full target set
        satisfies the column's property. Each column is closed under simulation: a
        gadget can only simulate gadgets with a superset of its checks.
        A result in the final column indicates that the gadget is universal for the class defined by all
        of its checks.
        All gizmos here are prefix-closed and regular.
      }
      \label{tbl:gadgets}
    \end{table}

\section{Traditional description of motion-planning gadgets}\label{sec:intro gadgets}

  We now present motion-planning gadgets as they have been considered in previous work \cite{pullingblocks,planardoors,iogadgets,2statereversible,revdetdag,jaysonthesis}. In \autoref{sec:formalization} we will introduce a new, more formal, description.

  A gadget consists of some \emph{states}, some \emph{locations}, and some
  \emph{transitions} of the form $a\to b:s\to s'$ where $a$ and $b$ are
  locations and $s$ and $s'$ are states.
  Generally there are finitely many states and locations. The
  transition $a\to b:s\to s'$ is taken to mean that when the
  gadget is in state $s$, the agent can enter at $a$, leave at $b$, and
  put the gadget in state $s'$.

\begin{figure}
    \centering
    \includegraphics{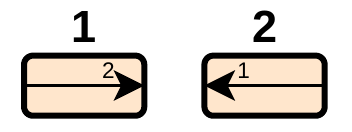}
    \caption{A state diagram for the 1-toggle.}
    \label{fig:1-toggle}
  \end{figure}

  A gadget can be conveniently described by drawing a \emph{state diagram},
  which shows the transitions available in each state labeled with the state
  they go to. For instance, \autoref{fig:1-toggle} shows a state diagram for a
  gadget called the \emph{1-toggle}, introduced by Demaine et al.\
  \cite{2statereversible}. The 1-toggle has two locations and two states,
  numbered $1$ and $2$. In each state, the gadget can be traversed in one
  direction to switch to the other state. More explicitly, if we call the
  locations $a$ and $b$, the 1-toggle has transitions $a\to b:1\to 2$ and
  $b\to a:2\to 1$. This can be thought of as a directed tunnel which flips
  direction every time it is traversed.

  Gadgets are combined into \emph{systems} or \emph{networks} by placing copies of them near each other and connecting the locations. Different prior papers \cite{2statereversible,revdetdag} have described the process of connecting locations in different but equivalent ways. We then imagine an agent, or sometimes multiple agents, moving around this network of gadgets. When an agent arrives at a gadget, it can make a transition through the gadget, changing its state. This is an abstraction for various problems involving agents navigating a dynamic environment; we ignore the details of the environment and only consider what motions are allowed and how they change the abstract state. Prior work on gadgets \cite{pullingblocks,planardoors,iogadgets,2statereversible,revdetdag,jaysonthesis,robots}, as well as related work which does not explicitly use the motion-planning gadget framework \cite{nintendo,viglietta,mariodoors,pushing3color,atomix}, includes many applications of problems which can be understood in this abstraction.

  Often, particularly for applications in two dimensions, it is worthwhile to consider \emph{planar} networks of gadgets. A network of gadgets is planar if it can be drawn in the plane without crossing; equivalently, when an appropriate graph constructed from the network is planar (see Demaine, Hendrickson, and Lynch \cite{revdetdag} or Lynch \cite{jaysonthesis} for details).

  \subsection{Examples of gadgets}\label{sec:gadget examples}

    We will now meet a cast of gadgets, many of which were introduced in prior work \cite{2statereversible,revdetdag,planardoors}. We have already seen the 1-toggle (\autoref{fig:1-toggle}). Most of the gadgets here are \emph{on tunnels}, meaning the locations can be partitioned into pairs $\{a_i,b_i\}_i$ called \emph{tunnels} such that every transition is between $a_i$ and $b_i$ for some $i$.

    When we draw gadgets elsewhere in this paper, we will say which gadgets are shown if it is at all ambiguous. For some gadgets, we use special notation or colors to indicate the gadget type and state.

\begin{figure}
        \centering
        \includegraphics{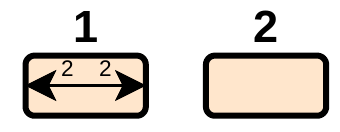}
        \caption{A state diagram for the crumbler.}
        \label{fig:crumbler}
      \end{figure}

    The \emph{crumbler},
      whose state diagram is shown in \autoref{fig:crumbler}, has 2 locations and 2 states. It has a undirected tunnel, which `crumbles' when used in either direction and is then impassable.

\begin{figure}
        \centering
        \includegraphics{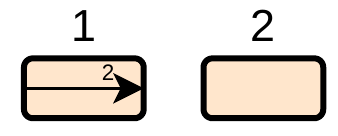}
        \caption{A state diagram for the directed crumbler.}
        \label{fig:dicrumbler}
      \end{figure}

    The \emph{directed crumbler} or \emph{dicrumbler},
      whose state diagram is shown in \autoref{fig:dicrumbler}, has 2 locations and 2 states. It is like a crumbler, but can only be traversed in one direction.

\begin{figure}
        \centering
        \includegraphics{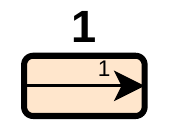}
        \caption{A state diagram for the diode.}
        \label{fig:diode}
      \end{figure}

    The \emph{diode},
      whose state diagram is shown in \autoref{fig:diode}, has 2 locations and 1 state. It can be traversed in only one direction.

\begin{figure}
        \centering
        \includegraphics{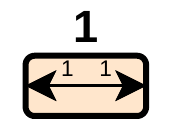}
        \caption{A state diagram for the wire.}
        \label{fig:wire}
      \end{figure}

    The \emph{wire},
      whose state diagram is shown in \autoref{fig:wire}, has 2 locations and 1 state, and can be traversed freely. The wire is almost a trivial gadget, and can be constructed in almost every situation where gadgets are applied. It will be a useful example to understand our formalization of gadgets.

\begin{figure}
        \centering
        \includegraphics{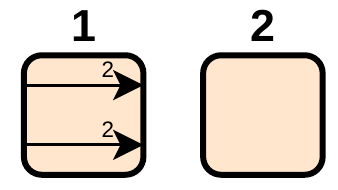}
        \caption{A state diagram for the matched dicrumblers.}
        \label{fig:matched dicrumblers}
      \end{figure}

    The \emph{matched dicrumblers},
      whose state diagram is shown in \autoref{fig:matched dicrumblers}, has 4 locations and 2 states. Each tunnel is a dicrumbler, and traversing one crumbles both.

\begin{figure}
        \centering
        \includegraphics{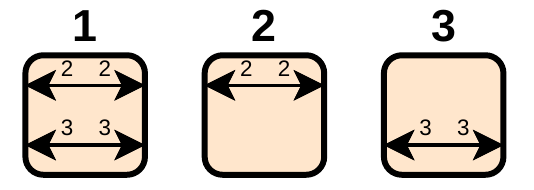}
        \caption{A state diagram for the matched crumblers.}
        \label{fig:matched crumblers}
      \end{figure}

    The \emph{matched crumblers},
      whose state diagram is shown in \autoref{fig:matched crumblers}, has 4 locations and 2 states. Each tunnel is a crumbler, and traversing one crumbles both.

\begin{figure}
        \centering
        \includegraphics{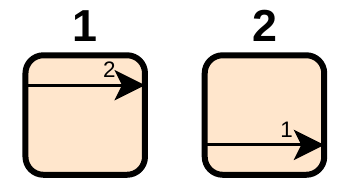}
        \caption{A state diagram for the mismatched dicrumblers.}
        \label{fig:mismatched dicrumblers}
      \end{figure}

    The \emph{mismatched dicrumblers},
      whose state diagram is shown in \autoref{fig:mismatched dicrumblers}, has 4 locations and 2 states. The agent must alternate which tunnels it takes, and each tunnel is directed. This gadget is composed of two dicrumblers, which are `mismatched' in that they have opposite state. The mismatched dicrumblers is called the `symmetric self-closing door' by Bosboom et al.\ \cite{planardoors}.

\begin{figure}
        \centering
        \includegraphics{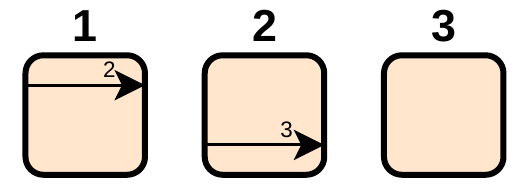}
        \caption{A state diagram for the ordered dicrumblers.}
        \label{fig:ordered dicrumblers}
      \end{figure}

    The \emph{ordered dicrumblers},
      whose state diagram is shown in \autoref{fig:ordered dicrumblers}, has 4 locations and 2 states. The top tunnel can be traversed, and then the bottom tunnel, and then there are no legal transitions. This is like the mismatched dicrumblers except that it can only be used twice.

\begin{figure}
        \centering
        \includegraphics{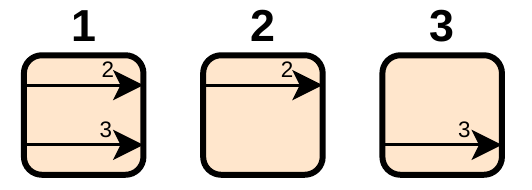}
        \caption{A state diagram for the mutually closing diodes.}
        \label{fig:mutually closing diodes}
      \end{figure}

    The \emph{mutually closing diodes},
      whose state diagram is shown in \autoref{fig:mutually closing diodes}, has 4 locations and 3 states. Either directed tunnel can be traversed freely as a diode, but once one is traversed the other cannot be.

\begin{figure}
        \centering
        \includegraphics{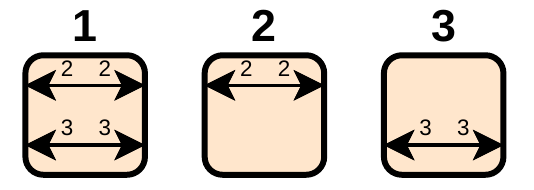}
        \caption{A state diagram for the mutually closing wires.}
        \label{fig:mutually closing wires}
      \end{figure}

    The \emph{mutually closing wires},
      whose state diagram is shown in \autoref{fig:mutually closing wires}, has 4 locations and 3 states. Either tunnel can be traversed freely, but once one is traversed the other cannot be.

\begin{figure}
        \centering
        \includegraphics{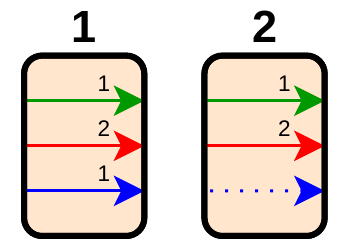}
        \caption{A state diagram for the door.}
        \label{fig:door}
      \end{figure}

    The \emph{door},
      whose state diagram is shown in \autoref{fig:door}, has 6 locations and 2 states. There are three directed tunnels, called the \emph{open}, \emph{close}, and \emph{door} tunnels from top to bottom. The open and close tunnels are always available, and the door is available in state 1. Traversing the open tunnel opens the door by switching to state 1, and traversing the close tunnel closes the door by switching to state 2.

\begin{figure}
        \centering
        \includegraphics{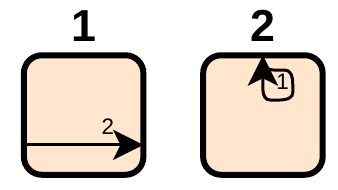}
        \caption{A state diagram for the self-closing door.}
        \label{fig:self-closing door}
      \end{figure}

    The \emph{self-closing door},
      whose state diagram is shown in \autoref{fig:self-closing door}, has 3 locations and 2 states. The bottom tunnel, called the \emph{door}, is directed and available only in state 1, and switches to state 2 when traversed (hence `self-closing'). The top location is the \emph{button}, and it can be visited to reset the state to 1, reopening the door.

\begin{figure}
        \centering
        \includegraphics{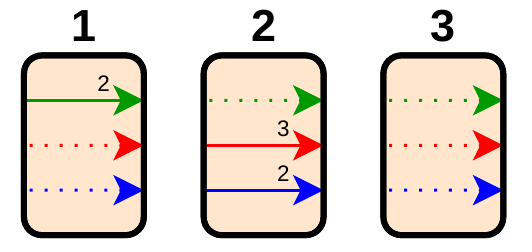}
        \caption{A state diagram for the brittle door.}
        \label{fig:brittle door}
      \end{figure}

    The \emph{brittle door},
      whose state diagram is shown in \autoref{fig:brittle door}, has 6 locations and 3 states. It can be thought of as a door which is destroyed the first time the door is traversed. We use the same names for the tunnels as in the door.

\begin{figure}
        \centering
        \includegraphics{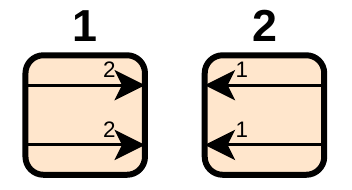}
        \caption{A state diagram for the 2-toggle.}
        \label{fig:2-toggle}
      \end{figure}

    The \emph{2-toggle},
      whose state diagram is shown in \autoref{fig:2-toggle}, has 4 locations and 2 states. It can be thought of as two 1-toggles sharing a state: traversing either 1-toggle flips them both.

\begin{figure}
        \centering
        \includegraphics{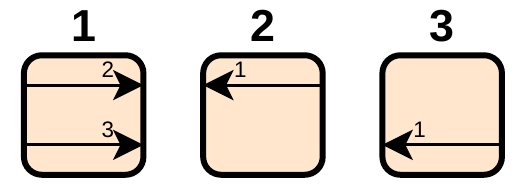}
        \caption{A state diagram for the locking 2-toggle.}
        \label{fig:locking 2-toggle}
      \end{figure}

    The \emph{locking 2-toggle},
      whose state diagram is shown in \autoref{fig:locking 2-toggle}, has 4 locations and 2 states. It is similar to a 2-toggle, except that after traversing a tunnel, the agent must come back across the same tunnel---the other tunnel is closed until this happens.

\begin{figure}
        \centering
        \includegraphics{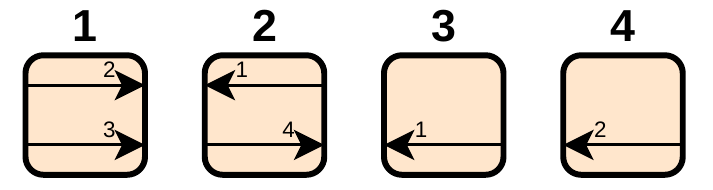}
        \caption{A state diagram for the lockable toggle.}
        \label{fig:lockable toggle}
      \end{figure}

    The \emph{lockable toggle},
      whose state diagram is shown in \autoref{fig:lockable toggle}, has 4 locations and 4 states. The top tunnel is a 1-toggle that can be `locked' by traversing the bottom tunnel,
      and unlocked by reversing this. This gadget differs from the locking 2-toggle
      in that the top tunnel doesn't lock the bottom one,
      which means the bottom tunnel can be used to lock the top tunnel
      in either state.

\begin{figure}
        \centering
        \includegraphics{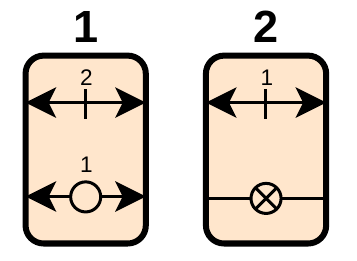}
        \caption{A state diagram for the tripwire-lock.}
        \label{fig:tripwire-lock}
      \end{figure}

    The \emph{tripwire-lock},
      whose state diagram is shown in \autoref{fig:tripwire-lock}, also has 4 locations and 2 states. The top tunnel, called the \emph{tripwire}, is always traversable and toggles the state of the gadget whenever it is traversed. The bottom tunnel, called the \emph{lock}, is traversable in both directions, or \emph{open}, in state 1, but not traversable, or \emph{closed}, in state 2.    We will generally omit the arrows when drawing the tripwire-lock; the state is indicated by the presence or absence of an \texttt{X} on the lock.

  \subsection{Gadget decision problems}\label{sec:desicion problems}

    We now introduce several decision problems related to gadgets which have been considered. These decision problems have been studied with the goal of finding reductions to problems outside of gadgets, so they are chosen to be convenient to reduce from. All of these decision problems are parameterized by set of gadgets $S$, which is usually finite and often a singleton.

    The simplest decision problem, and the one our formalization is intended for, is \emph{(one-player) reachability}. Reachability with $S$ asks: given a network of gadgets from $S$ and a specified \emph{start location} and \emph{target location}, can an agent get from the start location to the target location?

    Reachability is the natural gadget decision problem to reduce from for any problem involving trying to reach a location. This is the decision problem that has been the focus of all prior work on gadgets \cite{pullingblocks,planardoors,iogadgets,2statereversible,revdetdag,jaysonthesis}.

    \emph{Reconfiguration} with $S$ asks: given a network of gadgets from $S$, a start location, and a \emph{target configuration} consisting of a specified state for each gadget in the network, can an agent at the start location put all gadgets simultaneously in their target states? Lynch \cite{jaysonthesis} determines the complexity of reconfiguration for several gadgets.

    We introduce a few variations on reconfiguration. \emph{Targeted reconfiguration} with $S$ asks: given a network of gadgets from $S$, a start location, a target location, and a target configuration, can an agent at the start location reach the target location and leave the network in the target configuration? This is essentially solving reachability and reconfiguration at the same time. For many gadgets, targeted reconfiguration is not significantly different from reconfiguration, and in particular most complexity results for reconfiguration (including all from Lynch \cite{jaysonthesis}) apply equally to targeted reconfiguration.

    \emph{Set reconfiguration} and \emph{targeted set reconfiguration} generalize reconfiguration and targeted reconfiguration. Instead of specifying a single state for each gadget in the network, the problem gives a \emph{target set} of states for each gadget, and asks whether the agent can reach any configuration where each gadget is in a state in its target set. If each target set is a singleton, this is equivalent to the non-set decision problem. If each gadget's target set contains all states of the gadget, targeted set reconfiguration is equivalent to reachability.

    \emph{2-player reachability} with $S$ asks: given a network of gadgets from $S$, a start location for each of White and Black, and a target location for each of White and Black, can White win the following game? Starting with White, the two players alternate making a single transition in the network. A player wins when they reach their target location. The complexity of 2-player reachability is studied by Demaine, Hendrickson, and Lynch \cite{revdetdag}.

    \emph{Team imperfect information reachability} is similar to 2-player reachability, but there are multiple players on the same team, and players only know the states of gadgets they can reach. See Demaine, Hendrickson, and Lynch \cite{revdetdag} or Lynch \cite{jaysonthesis} for a full definition.

    It is also common to consider these decision problems when restricted to planar networks of gadgets. We abbreviate these restricted decision problems as e.g. \emph{planar (one-player) reachability}.

  \subsection{Gadget properties}

    In this section, we define some properties of gadgets which have been studied in prior work.

    A gadget is \emph{reversible} if every transition can be undone; that is, whenever there is a transition $a\to b:s\to s'$, there is also a transition $b\to a:s'\to s$. 

    A gadget is \emph{deterministic} if for every state $s$ and location $a$, there is at most one transition of the form $a\to b:s\to s'$. Reversible deterministic gadgets are studied in several previous papers \cite{2statereversible,revdetdag,jaysonthesis}.

    A gadget is \emph{DAG} if the directed graph (called the \emph{state graph}) whose vertices are states of the gadget and which has an edge $s\to s'$ for each transition $a\to b:s\to s'$ is acyclic. DAG gadgets are studied by Demaine, Hendrickson, and Lynch \cite{revdetdag}, and multiple generalizations of DAG gadgets (`LDAG' and `eventually static' gadgets) are studied by Lynch \cite{jaysonthesis}.

    A gadget is \emph{on tunnels} if its locations can be matched into tunnels where transitions never go between tunnels (this was defined in \ref{sec:gadget examples}). Most of the gadgets in prior work have been tunnel gadgets, since they are often the easiest to work with.

    A gadget is \emph{monotonically opening} if its traversability never decreases: that is, if $a\to b:s\to \cdot$ is legal and $\cdot\to\cdot:s\to s'$ is legal, then there is some legal transition $a\to b:s'\to\cdot$.%
    \footnote{We use $\cdot$ for an arbitrary and irrelevant value.}

    A gadget is \emph{monotonically closing} if its traversability never increases: that is, if $a\to b:s'\to\cdot$ is legal and $\cdot\to\cdot:s\to s'$ is legal, then there is some legal transition $a\to b:s\to\cdot$.

    A gadget is \emph{unchanging} if it is both monotonically opening and monotonically closing; this typically makes for fairly boring gadgets. Lynch \cite{jaysonthesis} introduced and studied monotonically opening, monotonically closing, and unchanging gadgets.

    Once we have a formal notion of gadgets, we will introduce definitions analogous to several of these properties in \autoref{sec:unsimulability} and \ref{sec:universality}. Our formalism will not have a notion of deterministic gadgets; in some sense nondeterministic gadgets will be converted to equivalent deterministic gadgets (see \autoref{sec:determinization}). Of the other properties listed, all but on tunnels and monotonically opening and closing are closed under simulation, so they are of interest in this paper.

  \subsection{Gadget simulation}\label{sec:sim old}

\begin{figure}
      \centering
      \includegraphics{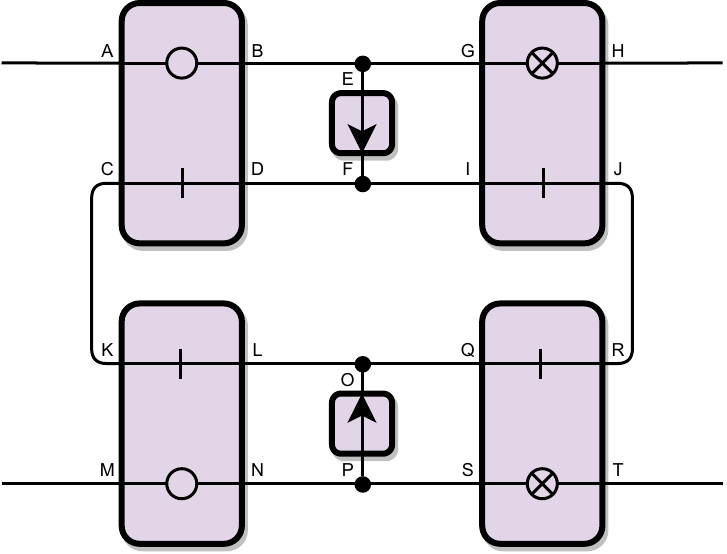}
      \caption{A simulation of a 2-toggle using tripwire-locks and 1-toggles, based on Figure~16 from Demaine et al.\ \cite{2statereversible}. Gadgets' locations are labeled.}
      \label{fig:sim:tripwire-lock -> 2-toggle}
    \end{figure}

    Consider how an agent can navigate the network of gadgets in \autoref{fig:sim:tripwire-lock -> 2-toggle}, consisting of tripwire-locks (\autoref{fig:tripwire-lock}) and 1-toggles (\autoref{fig:1-toggle}).

    The agent cannot enter at $H$ or $T$ because the locks are closed. If it enters at $A$, all it can do (other than exiting at $A$ with nothing changed) is cross the 1-toggle $E\to F$, go around the loop, and return across the same 1-toggle. This flips the state of all four tripwire-locks; now the agent can exit at $H$, but the locks at $A$ and $M$ are closed. All other nontrivial movements through this network are similar.

    One can see that this network then behaves exactly like a 2-toggle (\autoref{fig:2-toggle}). In the configuration shown, the agent can traverse $A\to H$ or $M\to T$, flipping all four tripwire-locks in either case. Then the agent can traverse $H\to A$ or $T\to M$, flipping the tripwire-locks back. These correspond to states 1 and 2 of the 2-toggle. Because of this equivalence, it is natural to say that the tripwire-lock and 1-toggle `simulate' a 2-toggle. In fact, the tripwire-lock simulates a 1-toggle,%
    \footnote{Connect one end of the tripwire to one end of the lock, to send the agent through both tunnels in series.}
    so the tripwire-lock alone simulates a 2-toggle.

    The goal of this paper is to formalize and investigate this notion of simulation. In prior work \cite{planardoors,iogadgets,2statereversible,revdetdag}, gadget simulation has been considered, but never fully defined. We discuss in \autoref{sec:formalization} some difficulties in defining simulation, justifying the decision not to do so. In any case, those papers were primarily interested in complexity, and all of their simulations have the properties related to reductions that they need. Our formalization will include all of the simulations in those papers, except for Demaine et al.\ \cite{iogadgets}, which requires a different model of simulation.

    Demaine et al.\ \cite{2statereversible} shows that several 2-state 4-location reversible deterministic gadgets, including the 2-toggle and tripwire-lock, all simulate each other. This is true even in planar simulations, for every planar embedding of the gadgets in question. This paper also showed that reversible gadgets can only simulate reversible gadgets.
    \footnote{Demaine et al.\ \cite{2statereversible} also prove that `any system of gadgets composed of two deterministic reversible gadgets is deterministic and reversible'. This is not true in our formalization: their notion of `system of gadgets' only allows locations to be connected in a (partial) matching, and connecting more than two locations requires an additional (nondeterministic) gadget called the `branching hallway'. Our formalization allows connecting locations freely.}

    Demaine, Hendrickson, and Lynch \cite{revdetdag} shows that every interacting%
    \footnote{Meaning some traversal on one tunnel changes the traversability of a different tunnel.}
    reversible deterministic gadget on tunnels simulates a locking 2-toggle. This is true even in planar simulation, and moreover every planar embedding of the locking 2-toggle can be simulated. They also prove the relatively simple fact that every nontrivial DAG gadget simulates either a directed or an undirected single-use tunnel---what we would call the dicrumbler or crumbler.

    Demaine et al.\ \cite{iogadgets} shows that every so-called `unbounded output-disjoint deterministic 2-state input/output gadget with multiple nontrivial inputs' simulates every so-called `deterministic input/output gadget'. This was the first universality result in gadget simulation, meaning a result that some gadget simulates every gadget in some infinite class. This result uses a slightly different model of motion planning than the one we consider here---in particular, theirs is fully deterministic---and formalizing these simulations is beyond the scope of this paper.

    Finally, Bosboom et al.\ \cite{planardoors} shows that each of several gadgets, including the door, the mismatched dicrumblers, and the self-closing door, can simulate every gadget. This is true even in planar simulations, for every planar embedding except for one, called `OTtocC'.

    Both of these universality results from Demaine et al.\ \cite{iogadgets} and Bosboom et al.\ \cite{planardoors} rely on the assumption that the gadget being simulated has finitely many states. In our formalization, we call such gadgets \emph{regular} (see \autoref{sec:regular}). The latter result holds in our formalization when restricted to regular gadgets, and we will present a more formal proof in \autoref{sec:all universal}.

\section{Formalization of gadget simulation}\label{sec:formalization}

  \subsection{Multiple notions of simulation}\label{sec:multiple notions}

    In different contexts, different understandings of `simulation' are appropriate. For instance, consider a gadget with an optional opening; that is, an agent walking through the gadget can choose whether to open some other tunnel or leave it closed. In one-player reachability, the player has no reason to choose not to open the tunnel, so we can assume they always open it. For one-player reachability, it is reasonable to consider this as a simple simulation of a similar gadget where opening is not optional; more generally, we can ignore any ways the player may make things worse for themselves. On the other hand, for multiplayer decision problems, it may well be advantageous to choose not to open a tunnel, since one's opponent may benefit from the tunnel being open. Thus in multiplayer contexts we would not consider the optional opening gadget to simulate the forced opening gadget.

    In this paper, our focus is primarily on simulations in the context of one-player reachability, and our formal notion of gadgets is designed for this context. Our formalization actually captures simulations in the more general context of one-player targeted set reconfiguration. To leave open the option of introducing alternative formalizations for other contexts, and since our formal objects do not exactly correspond to gadgets,%
    \footnote{They correspond more closely, but not exactly, to states of gadgets.}
    we call these formal objects \emph{gizmos}.

    It is likely that our definition can be adapted to apply to situations such as multiplayer games and untargeted reconfiguration with relatively small changes. For multiplayer, we likely need to consider an appropriate notion of `quantified traversal sequences' instead of traversal sequences. For reconfiguration, a difficulty arises where the agent may end inside a simulation of a gadget, though we do not allow the agent to end inside a gadget; targeted reconfiguration avoids this by specifying the location the agent must end. Studying simulation in these contexts is beyond the scope of this paper.

  \subsection{Desirable properties}\label{sec:desirables}

    In order to motivate our definition of gizmos, we discuss some properties we would like them to have. Some of these considerations are similar to those faced by Bosboom in designing a representation of gadgets for an automated search for simulations \cite{jeffreythesis}.

    \subsubsection{Simulations beget reductions}

      Gizmos are intended to represent gadgets in the context of one-player reachability problems. The question of whether a player can navigate a network of gadgets to reach a target location will become, in the language of gizmos, the question of whether the gizmo constructed by a particular simulation (corresponding to the gadget network) has a particular traversal (from the start location to the target location).

      We have not yet defined gizmos and simulation, but we would like to use the following definition of targeted set reconfiguration. It turns out that the machinery of simulations gives a concise way to define this decision problem. A `gizmo on $\{s,t\}$' will mean a gizmo with two locations $s$ and $t$.

      \begin{definition}
        For a finite%
        \footnote{One can consider targeted set reconfiguration with an infinite set of gizmos, but it requires a way to describe arbitrary gizmos in the set.} set $S$ of gizmos, \emph{targeted set reconfiguration with $S$} is the following decision problem: Given a simulation of a gizmo on $\{s,t\}$ from $S$, does the simulated gizmo allow the traversal $s\to t$?
      \end{definition}

      The input to targeted set reconfiguration with $S$ is given by specifying which of the finitely many gizmos from $S$ each gizmo in the simulation is a copy of; this takes constant space per gizmo for fixed $S$.

      Each gizmo will encode the legal transitions, the starting state, and the target set of states for the gadget it represents. Reachability is simply the special case of targeted set reconfiguration where each target set is the entire set of states. We call gizmos for this case \emph{prefix-closed} for reasons which will become clear.

      The motivation for studying simulations is as a tool for finding reductions. Thus we demand our definition satisfy the following lemma.

      \begin{lemma}\label{lem:simulation reduction}
        Let $S$ and $S'$ be finite sets of gizmos, and suppose $S$ simulates each gizmo in $S'$. Then there is a logarithmic-space reduction from targeted set reconfiguration with $S'$ to targeted set reconfiguration with $S$.
      \end{lemma}

      If all of the gizmos in $S$ and $S'$ are prefix-closed, then this is a reduction between reachability problems.

      Note that the reduction goes the opposite direction of the simulations. Intuitively, the reduction is to replace each gizmo in $S'$ with its simulation using gizmos from $S$.

      If one were to define formal objects analogous to gizmos to study other decision problems related to gadgets (e.g. multiplayer games, untargeted reconfiguration), the formal objects should satisfy an analog of \autoref{lem:simulation reduction} for the decision problem in question.

    \subsubsection{Ignore irrelevant differences}\label{sec:ignore irr diff}

      One guiding principle in designing our definition is that we would like to ignore differences between gadgets which are irrelevant in the context of one-player reachability. That is, if replacing an instance of $G$ with an instance of $G'$ never changes the answer to a reachability problem, we would like to consider $G$ and $G'$ to be equivalent. If one simulates $G$ with some gadgets, we would like to say that they have also simulated $G'$, at least for the purposes of one-player reachability. This notion of equivalence is obviously different when one considers other decision problems. Ultimately, gadgets which are equivalent in this sense will be represented by the same gizmo.

      \paragraph{One-player incentives.}

        One type of irrelevant difference is optional opening, as discussed in \autoref{sec:multiple notions}, and more generally `one-player incentives': whenever a gadget has a transition which is never required to solve a reachability problem, we can ignore it. The gadget is equivalent to a version of the gadget without that transition.

      \paragraph{Self-loops.}

        In the self-closing door (\autoref{fig:self-closing door}), the button to set the state to 1 is only available in state 2. Consider a modified version of this gadget where we add a transition that allows the player to press the button while in state 1, which does not change the state. Perhaps our gadget came from an application which includes an actual button an agent can press, and they can press the button regardless of the door's openness. We should consider this gadget equivalent to the original self-closing door, since the new self-loop transition is useless.

        This can be thought of as an instance of one-player incentives, but it is also something more specific: adding `self-loop' transitions of the form $a\to a:s\to s$ does not meaningfully change a gadget. In particular, if we can simulate a gadget, except that our simulation also allows the agent to enter, do nothing, and exit at the same location, we want to consider this a valid simulation. To keep gizmo equality simple, it will be most convenient to assume our gadgets always have all self-loops, and this will be built into the definition of gizmos.

      \paragraph{Transitivity.}

\begin{figure}
          \centering
          \includegraphics{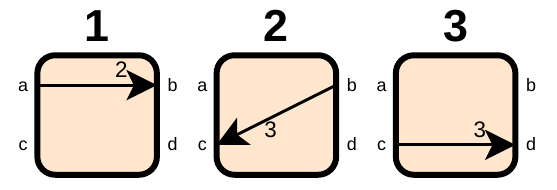}
          \caption{A state diagram for a gadget demonstrating transitive closure, with locations labeled $a$ through $d$.}
          \label{fig:nontransitive gadget}
        \end{figure}

        Consider the gadget whose state diagram is shown in
        \autoref{fig:nontransitive gadget}. From state 1, the agent can enter
        at $a$, move to $b$ switching to state 2, and then immediately move to
        $c$ switching to state 3. Consider also a modified version of this
        gadget where we add a transition $a\to c:1\to 3$, allowing the path
        described to occur in a single transition. This gadget is equivalent,
        since the same transition could be achieved through a combination of
        two transitions. Similarly we could introduce without meaningfully
        changing the gadget the transitions $b\to d:2\to 3$ and
        $a\to d:1\to 3$.

        Similarly to for self-loops, it will be most convenient to assume that
        all of our gadgets already have these transitions, and this will be
        built into our definition of gizmos. We call this property `transitive
        closure': if there are transitions $a\to b:r\to
        s$ and $b\to c:s\to t$, then there is also
        $a\to c:r\to t$.

        \subsubsection{Reversible is closed}\label{sec:want rev closed}

      As shown by Demaine et al.\ \cite{2statereversible}, reversible gadgets are closed under simulations. We would like this to be the case in our formalization.

\begin{figure}
        \centering
        \includegraphics{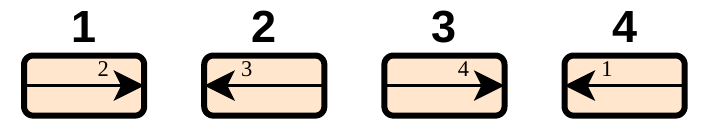}
        \caption{A state diagram for the doubly covered 1-toggle.}
        \label{fig:doubly covered 1-toggle}
      \end{figure}

      Consider the \emph{doubly covered 1-toggle}, whose state diagram is shown in \autoref{fig:doubly covered 1-toggle}. The doubly covered 1-toggle is much like a 1-toggle, except that it only returns to its starting state after being traversed twice in each direction.

      The doubly covered 1-toggle is equivalent to the (ordinary) 1-toggle for the purposes of reachability. This is analogous to (in fact, a special case of) a regular language which is recognized by multiple DFAs. The legal movements are the same, but are represented by states of gadgets differently.

      We would like to say that, in the context of reachability, the 1-toggle simulates the doubly covered 1-toggle. However, the doubly covered 1-toggle is not reversible as defined above: it contains the transition $a\to b:1\to 2$ but not $b\to a:2\to 1$.%
      \footnote{The transitive closure of the doubly covered 1-toggle does contain $b\to a:2\to 1$; one can easily construct more complicated examples where this would not be true.}
      It seems, then, that reversible gadgets are not closed under simulation. Either our definition of reversibility is wrong (and the doubly covered 1-toggle is actually reversible), or our notion of simulation is wrong (and the 1-toggle actually cannot simulate the doubly covered 1-toggle).

      Our stance will be that the 1-toggle can simulate the doubly covered 1-toggle, and the doubly covered 1-toggle is reversible. In fact, the doubly covered 1-toggle will be represented by precisely the same gizmo as the 1-toggle.%
      \footnote{This is true specifically for the gizmos representing this gadgets with full target set. The gizmo representing the doubly covered 1-toggle with a different target set, such as the set containing only state 1, does not represent the 1-toggle with any target set, and in fact cannot be simulated by 1-toggles and should not be considered reversible.}

      To resolve this difficulty using the description of gadgets in terms of states---essentially finite automata---one would have to perform some kind of NFA minimization in order to determine whether two gadgets are equivalent. This is the approach taken by Bosboom \cite{jeffreythesis}. Our definition of gizmos avoids this by directly saying which motions are legal, instead of going through finite automata. This is analogous (actually equivalent; see \autoref{sec:regular}) to considering languages instead of the NFAs that recognize them.

  \subsection{The definition}\label{sec:gizmo def}

    \subsubsection{Gizmos}
      The idea is for a gizmo to be described by the set of legal sequences of traversal that can be made. In the following $L$ and $L'$ are (usually finite) sets, representing the set of locations of a gadget.

      \begin{definition}
        A \emph{traversal} on $L$ is a pair of elements $a,b\in L$, written $a\to b$. We write $\trav L= L\times L$ for the set of traversals on $L$.
      \end{definition}

      \begin{definition}
        A \emph{traversal sequence} on $L$ is a sequence of traversals on $L$. If $X$ and $Y$ are traversal sequences on $L$, we write their concatenation $XY$. We write explicit traversal sequences using brackets, such as $[a\to b,c\to d]$. We denote the set of traversal sequences on $L$ by $\travseq L$.
      \end{definition}

      \begin{definition}
        A function $f:L\to L'$ induces functions $f_\circ:\trav L\to\trav {L'}$ and $f_\circ^*:\travseq L\to\travseq{L'}$, by
        \begin{align*}
        f_\circ : a\to b &\mapsto f(a)\to f(b) \\
        f_\circ^* : [t_1,\dots,t_n] &\mapsto [f_\circ(t_1),\dots,f_\circ(t_n)].
        \end{align*}
        Clearly $\cdot_\circ$ and $\cdot_\circ^*$ are (covariant) functors.%
        \footnote{That is, $(f\circ g)_\circ = f_\circ\circ g_\circ$, and similarly for $\cdot_\circ^*$.}
      \end{definition}

      \begin{definition}\label{def:gizmo}
        A \emph{gizmo} on a set $L$ is a set of traversal sequences $G\subset\travseq L$ such that (for all $X,Y\in\travseq L$, $a,b,c\in L$)
        \begin{enumerate}
        \item $G$ is transitively closed: if $X[a\to b,b\to c]Y\in G$, then $X[a\to c]Y\in G$.
        \item $G$ is closed under insertion of self-loops: if $XY\in G$, then $X[a\to a]Y\in G$.
        \end{enumerate}
        If $G$ is a gizmo on $L$, we write $\locs G=L$.
      \end{definition}

      These conditions are clearly suggested by the discussion in \autoref{sec:ignore irr diff}. It is interesting that these two properties are all that is needed for a set of traversal sequences to make sense as the legal actions an agent could take that leave a gadget in a state in its target set.

      \begin{definition}
        Two gizmos $G$ and $G'$ are \emph{isomorphic}, and we write $G\cong G'$, if there is a bijection $f:\locs G\to\locs G'$ such that for all $X\in\travseq{\locs G}$, $X\in G$ if and only if $f_\circ^*(X)\in G'$. Such a bijection is called an \emph{isomorphism}.
      \end{definition}

      Isomorphic gizmos are the same except that their locations are labeled differently; all interesting properties of gizmos are preserved by isomorphism.

      \begin{definition}
        Let $G$ be a gizmo on $L$, and $X\in\travseq L$. Then $G$ \emph{after} $X$ is the set of traversal sequences $$G[X]=\{Y\mid XY\in G\}\subset\travseq L.$$
      \end{definition}

      $G$ after $X$ represents the state a gadget changes to after traversing $X$; see \autoref{prop:gizmo after}.

      \begin{definition}\label{def:prefix-closed}
        A gizmo $G$ is \emph{prefix-closed} if for every $XY\in G$, also $X\in G$.
      \end{definition}

      An agent navigating a network of gadgets changes the gizmos corresponding to those gadgets with every traversal: moving from $a$ to $b$ replaces a gizmo $G$ with $G[[a\to b]]$. The empty sequence $[~]$ being in $G[X]$, or equivalently $X\in G$, means that after traversing the sequence $X$, the gizmo $G$ is `happy': if this is true for every gizmo and the agent is at the target location, the targeted set reconfiguration problem is solved. A prefix-closed gizmo $G$ is one which never goes from being `sad' to being `happy'---formally, for any sequence $X$, if $[~]\notin G[X]$ then $G[X]=\emptyset$, which will never be satisfied. One can think of the states of a gizmo $G$ as the nonempty reachable gizmos $G[X]$ (an empty gizmo representing something illegal having happened), so prefix-closed gizmos represent gadgets with every reachable state in the target set. We will show in \autoref{sec:imp prop} that prefix-closed gizmos are closed under simulation, which is expected: if we do not care what state gadgets end in, we should not care what state the gadgets they simulate end in either.

      Let us translate some gadgets into this formalism. The legal traversal sequences for state 1 of the 1-toggle (\autoref{fig:1-toggle}), with locations $A$ and $B$, include $[~]$, $[A\to B]$, $[A\to B,B\to A]$, and $[A\to B, A\to A, B\to B, B\to A, B\to B]$. Note in particular that we can freely insert $A\to A$ and $B\to B$ because of condition 3 in \autoref{def:gizmo}. We can precisely describe the gizmo corresponding to this state with target set containing both states, which is the set of all legal traversal sequences, with a regular expression, using $A$, $B$, $\rightarrow$, and $\leftarrow$ as shorthand for $A\to A$, $B\to B$, $A\to B$, and $B\to A$, respectively:%
      \footnote{See \autoref{sec:regular} for more on the connection to regular languages.}

      $$((A|B)^*{\rightarrow}(A|B)^*{\leftarrow})^*(A|B)^*({\rightarrow}|\varepsilon)(A|B)^*.$$

      Describing the gizmo explicitly in this way quickly becomes cumbersome. It is more convenient to describe it as the minimal prefix-closed gizmo containing $({\rightarrow}{\leftarrow})^*$, and let closure under prefixes and insertion of self-loops handle the rest. There is always a unique minimal gizmo and minimal prefix-closed gizmo on a set of locations containing some set of traversal sequences: it is the set of sequences obtainable from sequences in the given set by inserting self-loops, applying transitive contractions, and, for prefix-closed, taking prefixes.

      There are two other nontrivial gizmos%
      \footnote{And the empty gizmo, where the target set is empty.}
      corresponding to state 1 of the 1-toggle, with different target sets. If the target set contains just state 1, we have the minimal gizmo containing $({\rightarrow}{\leftarrow})^*$; unlike the gizmo for the full target set, this does not contain $[{\rightarrow}]$. If the target set contains just state 2, we have the minimal gizmo containing $({\rightarrow}{\leftarrow})^*{\rightarrow}$.

      The gizmos for state 2 of the 1-toggle are different; for instance the gizmo for the full target set includes $[B\to A]$ but not $[A\to B]$. However, this is equivalent to the gizmo for state 1 with full target set if we turn the 1-toggle around; formally, these gizmos are isomorphic by swapping $A$ and $B$.

      State 1 of the 2-toggle (\autoref{fig:2-toggle}) with full target set is the minimal prefix-closed gizmo containing $((A\to B\mid C\to D)(B\to A\mid D\to C))^*$, if we label locations appropriately. State 2 of the 2-toggle (also with full target set) is isomorphic to state 1 under $A\leftrightarrow B$, $C\leftrightarrow D$.

      Unless otherwise specified, when we define a gizmo from a gadget and a state, we mean for the target set to be the entire set of states, and in particular the gizmo is prefix-closed.

      For one more example, state 1 of the tripwire-lock (\autoref{fig:tripwire-lock}) is the minimal prefix-closed gizmo containing 
      $$((A\to B\mid B\to A)(A\to B\mid B\to A)\mid C\to D\mid D\to C)^*.$$

      State 2 of the tripwire-lock is not isomorphic to state 1;%
      \footnote{You can see this by noting that state 1 contains eight length-1 traversal sequences ($A\leftrightarrow B$, $C\leftrightarrow D$, and 4 self-loops) while state 2 contains only six (the same ones except for $C\leftrightarrow D$).}
      it is the minimal prefix-closed gizmo containing
      $$((A\to B\mid B\to A)(C\to D\mid D\to C)^*(A\to B\mid B\to A))^*.$$

    \subsubsection{Simulations}

      We now move on to defining simulations between gizmos. We think of gadget simulations as being done in three steps: first, put some gadgets next to each other. Second, connect some locations. Finally, designate which locations are to be `ports' of the simulation accessible from outside. We first define our notion for putting gadgets next to each other.

      \begin{definition}
        Let $I$ be an index set, and suppose $G_i$ is a gizmo for each $i\in I$. The \emph{tensor product} of $G_i$, denoted $\bigotimes\limits_{i\in I}G_i$, is the set of traversal sequences $X$ on $\bigsqcup\limits_{i\in I}\locs G_i$%
        \footnote{$\bigsqcup$ denotes disjoint union: formally, $\bigsqcup\limits_{i\in I}S_i = \{(i,x)\mid i\in I,x\in S_i\}$, which is isomorphic to $\bigcup\limits_{i\in I}S_i$ when $S_i$ are disjoint. For convenience, we generally treat $(i,x)\in\bigsqcup_{i\in I}S_i$ and $x\in S_i$ as equal.}
        such that
        \begin{enumerate}
          \item For each traversal $a\to b$ in $X$, both locations are on the same multiplicand: for some $i$, we have $a,b\in\locs G_i$.
          \item For each $i\in I$, the restriction $X|_{\locs G_i}$, i.e the sequence of traversals in $X$ which only use locations in $\locs G_i$, is in $G_i$.
        \end{enumerate}
        We say that $X$ is an \emph{interleaving} of $X|_{\locs G_i}$.
      \end{definition}

      The tensor product represents putting the gadgets $G_i$ next to each other, and allowing the agent to make traversals on them in any order. It may be easier to think about the situation when $|I|=2$, where we have

      $$G\otimes H = \{X_1Y_1\cdots X_nY_n \mid X_1\cdots X_n\in G, Y_1\cdots Y_n\in H\}.$$

      While we could use this formula to define tensor products, using the unbiased definition above allows us to simplify proofs that would otherwise use induction on the number of gizmos, and to have the option of discussing simulations involving infinitely many gizmos.

      Next, we define a notion for connecting locations of a gadget.
      \begin{definition}
        Let $G$ be a gizmo, and let $\sim$ be an equivalence relation on $\locs G$. The \emph{quotient} $G/{\sim}$ is the transitive closure of the set $\{{\pi_\sim}_\circ^*(X)\mid X\in G\}$ of traversal sequences on $\locs (G)/{\sim}$, where $\pi_\sim:\locs G\to\locs G/{\sim}$ is the projection to equivalence classes induced by $\sim$.
      \end{definition}

      By \emph{transitive closure}, we mean the smallest superset which is transitively closed as defined in \autoref{def:gizmo}.

      The quotient $G/{\sim}$ represents the gadget formed by connecting locations of $G$ which are related by $\sim$. We need to take transitive closure because connected locations may allow traversal sequences to be contracted: if $X[a\to b,c\to d]Y\in G$ and $b\sim c$, the transitive closure induces a new traversal sequence $X[a\to d]Y$ in $G/{\sim}$.

      We can describe the quotient in a slightly different way, which will be more convenient for many proofs.

      \begin{definition}
        Let $X$ and $Y$ be traversal sequences on $L$. We say that $Y$ is a \emph{transitive contraction} of $X$, and write $X\leadsto Y$, if we can obtain $Y$ from $X$ by a sequence of local replacements of the form $[a\to b,b\to c]\mapsto [a\to c]$. Formally, $\leadsto$ is the minimal reflexive transitive relation with $X[a\to b,b\to c]Y\leadsto X[a\to c]Y$.
      \end{definition}

      Clearly the transitive closure of a set $S$ of traversal sequences is $$\{Y\mid X\in S, X\leadsto Y\}.$$
      Thus we have another description of the quotient:

      \begin{proposition}
        Suppose $G$ is a gizmo and $\sim$ is an equivalence relation on $\locs G$. Then for any traversal sequence $X$, $X\in G/{\sim}$ if and only if ${\pi_\sim}_\circ^*(Y)\leadsto X$ for some $Y\in G$.
      \end{proposition}

      Finally, we define a notion for specifying accessible ports of a gadget.
      \begin{definition}
        Let $G$ be a gizmo, and let $L\subset\locs G$. The \emph{subgizmo} $G|_L$ is $G\cap\travseq L$.
      \end{definition}

      The subgizmo $G|_L$ represents the gadget formed by ignoring all the locations in $G$ except for those in $L$. Think of $L$ as indicating the `ports' of a simulation, and only those locations are accessible to the outside world.

      \begin{definition}\label{def:simulation}
        Let $S$ be a set of gizmos, and let $G$ be a gizmo. Then $S$ \emph{arbitrarily simulates} $G$ if there is a collection of gizmos $G_i\in S$ indexed by a set $I$, an equivalence relation $\sim$ on $\bigsqcup\limits_{i\in I}\locs G_i$, and a set $L\subset\left.\bigsqcup\limits_{i\in I}\locs G_i\right/{\sim}$, such that $$G \cong \left.\left.\bigotimes\limits_{i\in I}G_i\right/{\sim}~\right|_{L}.$$

        Such a combination $(I,\{G_i\}_{i\in I},\sim,L)$ is called an \emph{arbitrary simulation} of $G$ from $S$. We say that $G$ is \emph{arbitrarily simulable} from $S$ if such a simulation exists, and \emph{arbitrarily unsimulable} from $S$ otherwise.

        A \emph{finite simulation} is one where $I$ is finite, and we say \emph{finitely simulable}, etc. We also use \emph{simulation}, \emph{simulable}, etc. to refer to this finite version.
        In this paper, we are primarily interested in finite simulations.
        We define arbitrary simulations because they are a simple generalization,
        and some of our results will apply to arbitrary simulations without
        any additional effort.

        When $S=\{G'\}$ is a singleton, we will often say simply that $G'$ simulates $G$.
      \end{definition}

      Note that our definition of simulation allows for simulations which use multiple different gizmos. Usually when one is interested in a finding a simulation, $S$ is a finite set, and often a singleton. Since gizmos represent individual states of a gadget, often $S$ is taken to contain a gizmo for each such state.

      To illustrate our definition of simulation, we will translate the simulation in \autoref{fig:sim:tripwire-lock -> 2-toggle} into the formalism. The (prefix-closed) gizmos we are using are $$S=\{\text{1-toggle},\text{open tripwire-lock},\text{closed tripwire-lock}\}$$ (recall that the two states of the 1-toggle are isomorphic, so there is no need to specify which one). The index set $I$ has 6 elements, and there are two $G_i$s which are each element of $S$. The tensor product is a gizmo (see \autoref{prop:tensor product gizmo}) with 20 locations labeled $A$ through $T$ and 64 states (since each of the 6 components has two states; see \autoref{sec:regular} for the correct notion of `state').

      Next we take a quotient to connect locations. In this case, we have $B\sim E\sim G$, $D\sim F\sim I$, $C\sim K$, $J\sim R$, $L\sim O\sim Q$, and $N\sim P\sim S$. We use a letter to denote its equivalence class. This gizmo (see \autoref{prop:quotient gizmo}) has 9 locations, corresponding to the connected regions outside of gadgets in the network, and still has 64 states. It includes traversal sequences such as $[A\to E]$, $[E\to F]$, $[A\to E,E\to F]$, $[A\to F]$ (because of transitivity), and $[A\to H,T\to M]$, but not $[A\to M]$ or $[F\to C, P\to O,E\to A]$.

      Finally, we take the subset $L=\{A,H,M,T\}$ of locations representing the `ports' of the simulation. The resulting subgizmo (see \autoref{prop:sub gizmo}) includes e.g. $[A\to H,T\to M]$ but not $[A\to M]$. It can be verified that this gizmo is isomorphic to the 2-toggle.

      With our definition of simulation in hand, we can refine \autoref{ques:gadget sim} into a more well-defined question:

      \begin{question}\label{ques:gizmo sim}
        For a set $S$ of gizmos and a gizmo $G$, when does $S$ simulate $G$?
      \end{question}

      Since we are primarily interested in reachability, which corresponds to prefix-closed gizmos, our goal is to answer this special case:

      \begin{question}\label{ques:gizmo sim prefix-closed}
        For a set $S$ of prefix-closed gizmos and a prefix-closed gizmo $G$, when does $S$ simulate $G$?
      \end{question}

      We will partially answer this question by considering closed classes of gizmos,
      which are analogous to complexity classes,
      but with simulations instead of reductions.

      \begin{definition}
        A set $S$ of gizmos is \emph{closed under (finite) simulation} if whenever $S$ (finitely) simulates a gizmo $G$, $G\in S$.

        $S$ is \emph{closed under arbitrary simulation} if whenever $S$ arbitrarily simulates a gizmo $G$, $G\in S$.
      \end{definition}

      \begin{question}\label{ques:classes}
        Which classes of (prefix-closed) gizmos are closed under simulation?
      \end{question}

  \subsection{Basic properties}\label{sec:gizmo props}

    In this section, we state several basic properties of gizmos
    which one expects should hold if our definitions are reasonable.
    The proofs are routine and sometimes tedious,
    so we relegate them to \autoref{app:proofs}.

    `After' behaves well:

    \begin{restatable}{proposition}{propgizmoafter}\label{prop:gizmo after}
      Let $G$ be a gizmo on $L$, and $X,Y\in\trav L$.
      \begin{enumerate}
      \item $G[X]$ is a gizmo.
      \item $G[X][Y]=G[XY]$
      \item If $G$ is prefix-closed, then $G[X]$ is prefix-closed.
      \end{enumerate}
    \end{restatable}

    Our gizmo operations actually give us gizmos:

    \begin{restatable}{proposition}{tensorproductgizmo}\label{prop:tensor product gizmo}
      Suppose $G_i$ is a gizmo for every $i\in I$. Then $\bigotimes\limits_{i\in I}G_i$ is a gizmo.
    \end{restatable}

    \begin{restatable}{proposition}{propquotientgizmo}\label{prop:quotient gizmo}
      Let $G$ be a gizmo and $\sim$ be an equivalence relation on $\locs G$. Then $G/{\sim}$ is a gizmo.
    \end{restatable}

    \begin{restatable}{proposition}{propsubgizmo}\label{prop:sub gizmo}
      Let $G$ be a gizmo and $L\subset\locs G$. Then $G|_L$ is a gizmo.
    \end{restatable}

    Gizmo operations commute with each other in the natural ways:

    \begin{restatable}{proposition}{propsimaftercommute}\label{prop:sim after commute}
      Let $I$ be an index set, $G_i$ and $G$ be gizmos, $\sim$ be an equivalence relation on $\locs G$, $L\subset\locs G$, and $X$ be a traversal sequence on the appropriate set. Then
      \begin{enumerate}
        \item If $\left(\bigotimes_{i\in I}G_i\right)[X]$ is nonempty, then $\left(\bigotimes_{i\in I}G_i\right)[X]=\bigotimes_{i\in I}(G_i[X|_{\locs G_i}])$.
        \item $(G/{\sim})[X]=\bigcup_{\stackrel{\widetilde X\in\travseq{\locs G}}{{\pi_\sim}_\circ^*(\widetilde X)\leadsto X}}G[\widetilde X]/{\sim}$
        \item $(G|_L)[X]=G[X]|_L$.
      \end{enumerate}
    \end{restatable}

    \begin{restatable}{proposition}{propsimalgebra}\label{prop:sim algebra}
      Let $I$ and $\{H_i\}_{i\in I}$ be index sets; $G$, $\{G_i\}_{i\in I}$, and $\{G_{ih}\}_{i\in I, h\in H_i}$ be gizmos; $\sim$, $\sim'$, and $\sim_i$ be equivalence relations on appropriate sets; and $L$, $L'$, and $L_i$ be appropriate sets. Tensor product, quotient, and subgizmo obey the following identities:

      \begin{enumerate}
        \item $\bigotimes\limits_{i\in I}\bigotimes\limits_{h\in H_i}G_{ih} \cong \bigotimes\limits_{(i,h)\in\bigsqcup\limits_{i\in I} H_i}G_{ih}$
        \item $G/{\sim}/{\sim'} \cong G/(\sim'\circ \sim)$
        \item $G|_L|_{L'} = G|_{L'}$
        \item $\bigotimes\limits_{i\in I}G_i/{\sim_i} \cong \left.\bigotimes\limits_{i\in I}G_i\right/\bigsqcup\limits_{i\in I}{\sim_i}$
        \item $\bigotimes\limits_{i\in I}G_i|_{L_i} = \left.\bigotimes\limits_{i\in I}G_i\right|_{\bigsqcup\limits_{i\in I}L_i}$
        \item $G|_L/{\sim} = G/{(\sim\cup=)}|_{L/{\sim}}.$
      \end{enumerate}
    \end{restatable}

    To explain notation:
    \begin{itemize}
      \item The composition $(\sim'\circ\sim)$ of equivalence relations is the equivalence relation on the same set as $\sim$
        where $a~(\sim'\circ\sim)~b$ whenever $[a]_\sim\sim'[b]_\sim$, where $[x]_\sim$ is the $\sim$-equivalence class of $x$
        Equivalently, $(\sim'\circ\sim)$ is the unique
        equivalence relation such that
        $\pi_{(\sim'\circ\sim)}=\pi_{\sim'}\circ\pi_\sim$
        (up to isomorphism).
      \item The disjoint union $\bigsqcup\limits_{i\in I}{\sim_i}$ of equivalence relations $\sim_i$ on $A_i$ is the natural equivalence relation on $\bigsqcup\limits_{i\in I}A_i$.
        That is, $a\in A_i$ and $b\in A_j$ are related
        when $i=j$ and $a\sim_i b$.
      \item $(\sim\cup=)$ is the extension of $\sim$ to an equivalence relation on $\locs G$, meaning $a~(\sim\cup=)~b$ if $a\sim b$ or $a=b$.
    \end{itemize}

    For tensor products of only two gizmos, identities 1, 4, and 5 can be written
    \begin{align*}
      G_1 \otimes (G_2 \otimes G_3) &\cong (G_1 \otimes G_2) \otimes G_3 \\
      G/{\sim}\otimes G/{\sim}' &\cong (G\otimes G')/(\sim\sqcup \sim') \\
      G|_j\otimes G|_{j'} &\cong (G\otimes G')|_{j\sqcup j'}.
    \end{align*}

    Using the above, it is straightforward to prove that
    simulations are transitive in the natural sense:

    \begin{restatable}{lemma}{lemsimtransitive}\label{lem:sim transitive}
      Let $S$ and $S'$ be sets of gizmos, and let $G$ be a gizmo. Suppose $S$ finitely (resp. arbitrarily) simulates each gizmo in $S'$, and $S'$ finitely (resp. arbitrarily) simulates $G$. Then $S$ finitely (resp. arbitrarily) simulates $G$.
    \end{restatable}

    \begin{restatable}{corollary}{coreasysim}\label{cor:easy sim}
      Let $S$ be a set of gizmos. For both finite and arbitrary simulation, with $I$ finite in the case of finite simulation:
      \begin{enumerate}
      \item If $S$ simulates $G_i$ for $i\in I$, then $S$ simulates $\bigotimes\limits_{i\in I}G_i$.
      \item If $S$ simulates $G$, then $S$ simulates $G/{\sim}$.
      \item If $S$ simulates $G$, then $S$ simulates $G|_L$.
      \end{enumerate}
    \end{restatable}

    \autoref{lem:simulation reduction}---that simulations yield logarithmic-space reductions between targeted set reconfiguration problems---now follows easily.

    \begin{proof}[Proof of \autoref{lem:simulation reduction}]
      We have finite sets $S$ and $S'$ of gizmos, a simulation of each gizmo in $S'$ from $S$, and a simulation of an unknown gizmo on $\{s,t\}$ from $S'$; we wish to construct a simulation of the same gizmo from $S$.%
      \footnote{The lemma only requires that the gizmo we simulate has the same opinion about the legality of $[a\to b]$, but it is no harder to construct exactly the same gizmo.}

      This is exactly the simulation provided by \autoref{lem:sim transitive}. It must be noted that this simulation can be constructed in logarithmic space, since $S$ and $S'$ are finite and thus the simulations of the gizmos in $S'$ from $S$ have constant size.
    \end{proof}

  \subsection{Consequences of our definition}\label{sec:shortcomings}

    In this section, we discuss some of the less intuitive consequences of our definitions of gizmo and simulation. Some of these consequences seem to inevitably result from formalizing gadgets, and some are the result of choices we made when crafting our definition. 

    \subsubsection{Specific to one-player targeted set reconfiguration}

      As discussed in \autoref{sec:multiple notions}, different notion of simulation are relevant in different contexts. Gizmos themselves only make sense in the context of one-player targeted set reconfiguration. For situations such as multiplayer games or (untargeted) reconfiguration, one would need a new type of object distinct from gizmos. We are specifically interested in the more narrow context of one-player reachability, which prefix-closed gizmos are appropriate for.

    \subsubsection{Reductions not from simulations}\label{sec:checked sims}

      We have defined simulation such that a simulation between gizmos yields a reduction between the corresponding targeted set reconfiguration problems (\autoref{lem:simulation reduction}). However, there can be reductions between these problems which do not come from simulations. From a certain point of view, this is obvious: for instance, reachability with the 2-toggle (\autoref{fig:2-toggle}) is PSPACE-complete \cite{2statereversible}, so there is a reduction from reachability with the door (\autoref{fig:door}) to reachability with the 2-toggle. But the 2-toggle is reversible and thus cannot simulate the door (\autoref{thm:imp prop closed}).

      However, there are also reductions between reachability problems which have the same flavor as simulations between gadgets, but are not quite simulations. For instance, consider the notion of `verified' gadgets from Lynch \cite{jaysonthesis}. To simulate a verified version of a gadget $G$, you simulate a gadget with the same locations as $G$ and an additional tunnel, such that the added tunnel is only available if $G$ was used correctly. The verified gadget may have additional transitions, but using them must close the added tunnel. It is reasonable to describe this as a form of simulation, but does not fit our definition. `Nonlocal simulation' \cite{push-1} is a more general concept that captures this, but is outside the scope of this paper.

    \subsubsection{Determinization}\label{sec:determinization}

      When described as state machines, there is a natural notion of deterministic gadgets. This notion does not at all translate to gizmos: gizmos only care about the legal sequences that can be made. If the player is able to nondeterministically choose the state of a gadget when making a traversal, the gadget can be thought of as being in a `superposition' state: it may be in any of the states that could have been chosen, and `collapses' to one of them when the agent makes another traversal which was only legal in one such state.

\begin{figure}
        \centering
        \includegraphics[scale=.5]{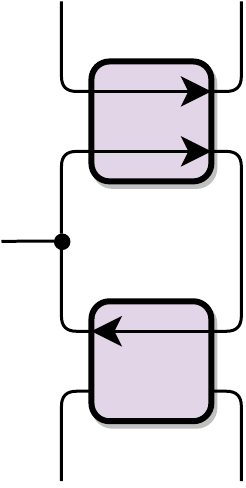}
        \caption{An NCL edge built out of locking 2-toggles; Figure~7a in Demaine, Hendrickson, and Lynch \cite{revdetdag}. Used here as an example of a nondeterministic gadget.}
        \label{fig:l2t ncl edge}
      \end{figure}

      For instance, consider the NCL edge built out of locking 2-toggles
      (\autoref{fig:locking 2-toggle}) from Demaine, Hendrickson, and Lynch
      \cite{revdetdag}, shown in \autoref{fig:l2t ncl edge}. If the agent
      enters at the left, it can choose to either immediately exit or go around
      the loop and then exit. In terms of state machines, we would say that
      $\ell\to\ell:1\to 2$ and $\ell\to\ell:1\to 1$ are both legal traversals, where $\ell$
      is the left location and the states are named $1$ and $2$. Which of these
      paths is taken controls which of the other two tunnels---let us call them
      $a\to b$ and $c\to d$---is available. After traversing $\ell\to \ell$, think of
      the gadget as being in a superposition of both of these states, with both
      tunnels open. If one of the tunnels is used, the state collapses to the
      state in which that tunnel was legal.

      As a gizmo $G$, this allows the sequences $[\ell\to \ell,a\to b,b\to a]$ and
      $[\ell\to \ell,c\to d,d\to c]$, but not $[\ell\to \ell,a\to b,b\to a,c\to d]$. The
      gizmo corresponding to the superposition state $G[[\ell\to \ell]]$ is not
      reversible:%
      \footnote{See \autoref{sec:reversible closed} for the precise definition of reversible gizmo.}
      taking the tunnel $a\to b$ collapses the state, and even after returning $b\to a$, $c\to d$ is closed. However, the initial gizmo $G$ is reversible, since it is simulated by the reversible locking 2-toggle. Thus we have the following surprising fact:

      \begin{lemma}\label{lem:reversible not closed under traversals}
        Reversible gizmos are not closed under making traversals. That is, even if $G$ is reversible and $X\in G$, $G[X]$ may not be reversible.
      \end{lemma}

      In general, superpositions can result when merging locations to form a quotient gizmo. If we want our gizmos to always have a `definite' state, then the states of $G/{\sim}$ are really \emph{subsets} of the states of $G$, representing the states $G$ could be in depending which path was taken through $G$ among paths indistinguishable in $G/{\sim}$.

    \subsubsection{Representations of gizmos}

      We do not have a universal way to describe gizmos, along the lines of state diagrams. In particular, finite state diagrams cannot describe all gizmos; see \autoref{sec:regular}. Moreover, there are uncountably many gizmos even with just 3 locations,%
      \footnote{For any infinite sequence on $\{A\to B,A\to C\}$, there is a distinct gizmo which allows exactly the prefixes of the sequence with self-loops inserted.}
      and any finite convention can describe at most countably many of them. Fortunately, we are almost exclusively interested in gizmos which can be represented by finite state diagrams (again, see \autoref{sec:regular}), of which there are countably many.

    \subsubsection{Unreachable states}

      One could consider a gadget which has four locations and four states: the first two states behave like the 2-toggle, and the last two states behave like the mismatched dicrumblers. Consider the gizmo corresponding to the first state of this gadget. This gizmo is exactly state 1 of the 2-toggle. Gizmos only know about legal traversal sequences, and thus cannot detect states which can never be reached. If one is interested in simulations using this four-state gadget, it would be best to allow any of its states to be used; thus $S$ would consist of four gizmos (only two up to isomorphism). More generally, one needs to distinguish between the situation in which a single gizmo is being used for simulations, and the situation in which a gizmo corresponding to each state of a gadget is being used.

    \subsubsection{Identical ports in simulations}

      Consider a gadget similar to the 1-toggle (\autoref{fig:1-toggle}), but with one location duplicated. That is, in state 1 the traversals $A\to C$ and $B\to C$ both switch to state 2, and in state 2 the traversals $C\to A$ and $C\to B$ both switch to state 1. The gizmo corresponding to state 1 trivially simulates the 1-toggle by merging $A$ and $B$, or by discarding either of $A$ and $B$. It seems reasonable to say that the 1-toggle also simulates this 3-location gizmo: just connect $A$ and $B$ to one end of a 1-toggle and $C$ to the other. However, this simulation is not valid,
      and more generally, one cannot simply connect multiple `ports' of a simulated gizmo to the same location in the simulation. This is because our notion of connecting locations, the quotient gizmo, identifies the locations rather than leaving two locations with free traversals between them, and because our notion of subgizmo simply takes a subset of locations. If, for instance, we had instead defined subgizmo using an arbitrary `port-labeling' function, we could make identical ports.

      Often when one would like to have identical ports, it is possible to create them, such as by adding a wire (\autoref{fig:wire}) to the simulation and using each location of the wire as a port. One advantage of not allowing simulations to freely duplicate ports in this way is that it becomes easier to define `balanced' gizmos, which we do in \autoref{sec:balanced closed}: under our definition, the gadget described above is not balanced, so we can prove that the 1-toggle cannot simulate it.

  \subsection{Regular gizmos}\label{sec:regular}

    The definition of gizmos allows for gizmos that are exotic infinite sets, not arising from a gadget which can be drawn with a finite state diagram. To prevent this, we introduce a notion of \emph{regular} gizmos, exactly analogous to regular languages. Most gizmos we consider are regular.

    Observe that a state diagram of a gadget can be thought of as describing a finite automaton on the language of traversals, which accepts exactly the legal traversal sequences.

    \begin{definition}
      A gizmo $G$ is \emph{regular} if $\locs G$ is finite and $G$ is regular when considered as a language over $\trav{\locs G}$.
    \end{definition}

    We can think of regular gizmos as those corresponding to gadgets with finitely many states. The collection of states reachable from a gizmo $G$ is $\{G[X]\mid X\in \travseq{\locs G}\}$.

    In the NFAs we consider, we do not allow transitions on the empty string $\varepsilon$. All of our DFAs and NFAs will have alphabet $\trav L$ for some location set $L$. We use $\mathcal L(D)$ to express the language recognized by an automaton $D$. We use the notation $t:s\to s'$ to say that an NFA or DFA has a transition from state $s$ to $s'$ when reading symbol $t$; since $t$ is a traversal, this often looks like $a\to b:s\to s'$.
    
    \begin{lemma}\label{lem:myhill-nerode}
      Let $G$ be a gizmo with finitely many locations. Then $G$ is regular if and only if $\{G[X]\mid X\in \travseq{\locs G}\}$ is finite.
    \end{lemma}

    This is exactly a specialization of the Myhill-Nerode theorem \cite{myhillnerode}. We provide a proof for completeness.

    \begin{proof}
      Suppose $G$ is regular, so there is a DFA $D$ which recognizes $G$. If two traversal sequences $X,Y$ on $\locs G$ put $D$ in the same state, then $G[X]=G[Y]$: $$Z\in G[X]\iff D\text{ accepts }XZ\iff D\text{ accepts }YZ\iff Z\in G[Y].$$ Since $D$ has finitely many states, there are finitely many options for $G[X]$.

      Now suppose $T=\{G[X]\mid X\in \travseq{\locs G}\}$ is finite. We construct a DFA on $\trav{\locs G}$ with states $T$. For each $G'\in T$ and $a\to b\in\trav{\locs G}$, the DFA has a transition $a\to b:G'\to G'[[a\to b]]$. We set each state $G'$ to accept if and only if $[~]\in G'$. The result of feeding $X$ into this DFA starting in state $G$ is $G[X]$, which is accepting if and only if $X\in G$. So the DFA recognizes $G$, and thus $G$ is regular.
    \end{proof}

    Regular prefix-closed gizmos are recognized by an NFA with a specific structure, which we will take advantage of in \autoref{sec:universality}.

    \begin{lemma}\label{lem:all-accepting nfa}
      If $G$ is a nonempty regular prefix-closed gizmo, $G$ is recognized by an NFA where every state is accepting.
    \end{lemma}

    \begin{proof}
      Begin with the DFA constructed by the proof of \autoref{lem:myhill-nerode}, which has one state for each reachable state $G[X]$. Since $G$ is prefix-closed, if $G[X]$ is nonempty then $[~]\in G[X]$. In particular, the only rejecting state is the empty gizmo $\emptyset$, and all transitions from $\emptyset$ stay there. Remove this rejecting state and all transitions to it to obtain the desired NFA.
    \end{proof}

    This makes more explicit the relationship between prefix-closed gizmos and gadgets with full target set (for reachability): the only way the NFA can reject is by making an illegal traversal, and then there is no way to fix it. The operation of removing the rejecting state is simple enough that it preserves all of the other properties of NFAs we consider. Hereafter, all NFAs we discuss for prefix-closed gizmos have all accepting states.

    \begin{theorem}\label{thm:reg finitely closed}
      Regular gizmos are closed under finite simulation.
    \end{theorem}
    \begin{proof}
      We consider each operation in simulation, and construct an NFA for the resulting gizmo using NFAs for the input gizmos. The correctness of each NFA follows immediately from the definitions of the operations.
      \begin{itemize}
        \item Let $I$ be a finite set and suppose $D_i$ is an NFA recognizing $G_i$ for each $i\in I$. We build a product DFA whose states are tuples containing a state of each $D_i$. For each transition $a\to b:s\to s'$ of $D_i$, we include a transition $a\to b:(\dots,s,\dots)\to(\dots,s',\dots)$. A state $(s_i)_{i\in I}$ is accepting if each $s_i$ is.

        \item Suppose $D$ recognizes $G$ and $\sim$ is an equivalence relation on $\locs G$. We build an NFA for $G/{\sim}$ in two steps. First, change the alphabet to $\trav{\locs G/{\sim}}$ by replacing label $t$ of a transition with ${\pi_\sim}_\circ(t)$. Then ensure transitive closure: whenever there are transitions $a\to b:s_1\to s_2$ and $b\to c:s_2\to s_3$, add a transition $a\to c:s_1\to s_3$.

        \item Suppose $D$ recognizes $G$ and $L\subset\locs G$. To build an NFA for $G|_L$, simply remove from $D$ all transitions that use locations outside $L$.
      \end{itemize}
    \end{proof}

    If we start with all DFAs, quotient is the only operation that
    can result in an NFA. This reflects the fact that quotients can yield superpositions, as discussed in \autoref{sec:determinization}.

    \begin{lemma}\label{lem:reg not arb closed}
      Regular gizmos are \emph{not} closed under arbitrary simulation.
    \end{lemma}
    \begin{proof}
      Let $G$ be the gizmo corresponding to state 1 of the ordered dicrumblers
      (\autoref{fig:ordered dicrumblers}); clearly $G$ is regular.
      We name the four locations of so that $G$ is the minimal prefix-closed gizmo
      containing $[A\to B,C\to D]$.
      Let $$X=[X_0,X_1,\dots]=[x_0\to y_0,x_1\to y_1,\dots]$$ be a nonconstant infinite sequence on $\{A\to B,C\to D\}$.
      We will show that $G$ can arbitrarily simulate the minimal gizmo $G_X$ on $\{A,B,C,D\}$ containing every prefix of $X$.
      This minimal gizmo contains exactly the prefixes of $X$ with self-loops inserted.

      First, we will use $G$ to arbitrarily simulate a gizmo $G_\infty$ with a countable set of locations $\{A_i,B_i\}_{i\in\mathbb N}$, which is the minimal gizmo containing every sequence $[A_0\to B_0,\dots,A_n\to B_n]$. Think of $G_\infty$ as having an infinite sequence of directed tunnels, which must be traversed in order.

      To simulate $G_\infty$ using $G$, first take $I=\mathbb N$, and $G_i=G$ for all $i$. We will describe a location of $\bigotimes\limits_{i\in\mathbb N}G_i$ using subscripts; e.g. $A_0$ is the copy of location $A$ in $G_0$. Let $D_i\sim A_{i+1}$ for all $i$, and let $$L=\{B_i\mid i\in\mathbb N\}\cup\{C_i\mid i\in\mathbb N\}\cup\{A_0\}.$$ Then $\left.\left.\bigotimes\limits_{i\in\mathbb N}G_i\right/{\sim}~\right|_L\cong G_\infty$, where the isomorphism sends $A_0\mapsto A_0$, $C_i\mapsto A_{i+1}$, and $B_i\mapsto B_i$. This simulation is shown in \autoref{fig:sim:ordered dicrumblers -> g_infty}.

      \begin{figure}
        \centering
        \includegraphics{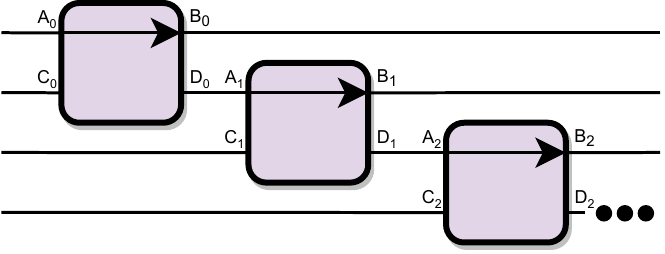}
        \caption{The arbitrary simulation of $G_\infty$ using ordered dicrumblers. This pattern continues infinitely. The only nontrivial sequences of traversals that can be made is $[A_0\to B_0, C_0\to B_1,C_1\to B_2,C_2\to B_3,\dots]$.}
        \label{fig:sim:ordered dicrumblers -> g_infty}
      \end{figure}

      Next we use $G_\infty$ to simulate $G_X$. This is relatively simple: set $A_i\sim A_j$ and $B_i\sim B_j$ when $X_i=X_j$. The resulting quotient has four locations because $X$ is nonconstant, and the isomorphism will be given by $[A_i]\mapsto x_i$, $[B_i]\mapsto y_i$. This merges the infinitely many tunnels in $G_\infty$ down to the two tunnels in $G_X$, such that the $i$th tunnel becomes the tunnel that is supposed to be used on the $i$th (non self-loop) traversal. Thus we have $G_\infty/{\sim}=G_X$, and hence $G$ arbitrarily simulates $G_X$.

      By \autoref{lem:myhill-nerode}, $G_X$ is regular if and only if $X$ is eventually periodic. Taking $X$ to be any sequence which is not eventually periodic, we have that $G$ arbitrarily simulates a nonregular gizmo.
    \end{proof}

    We will often discuss both traversals and transitions, which may be easy terms to confuse. A \emph{traversal} looks like $a\to b$, and is a member of the alphabet one of our gizmos or NFAs uses. A \emph{transition} is meaningless for a gizmo on its own; it has the form $t:s\to s'$ for a traversal $t$, and describes how an NFA can change state. For an NFA that recognizes a gizmo, there may be several transitions corresponding to the same traversal.

\section{Unsimulability}\label{sec:unsimulability}

  In this section, we prove several results implying that some gizmos cannot simulate other gizmos. These take the form of showing that a class $\mathcal C$ of gizmos is closed under simulation, and sometimes closed under arbitrary simulation. Such a result provides a negative answer to \autoref{ques:gizmo sim} when $S\subset \mathcal C$ and $G\notin\mathcal C$. We have already seen one result of this form: \autoref{thm:reg finitely closed}, that regular gizmos are closed under simulation.

  First, we will show that an infinite family of gizmo classes, defined by ``implication properties,'' are each closed under arbitrary simulations. In particular, this family includes the prefix-closed gizmos. Then we will see several gizmo classes which, like regular gizmos, are closed under finite simulation but not arbitrary simulation.

  While we are primarily interested in simulations between regular prefix-closed gizmos, most of the results in this section apply to non-prefix-closed gizmos. Similarly, many of our results apply even to nonregular gizmos and arbitrary simulations.

  To prove that a class $\mathcal C$ of gizmos is closed under simulations, we must show that performing each of the operations in a simulation---tensor product, quotient, subgizmo, and isomorphism---on gizmos in $\mathcal C$ yields a gizmo also in $\mathcal C$. That isomorphism preserves $\mathcal C$ will always be trivial since our definitions of gizmo classes are invariant under isomorphism, so we will generally not mention it. When proving $\mathcal C$ is closed under finite simulation, we need only consider finite tensor products, but for arbitrary simulations we must allow arbitrary tensor products.

  \subsection{Implication properties}\label{sec:imp prop}

    Our first results in this section concern an infinite family of gizmo classes. This is a natural generalization of properties like prefix-closed, which can be expressed in a particular convenient form. The infinite family is based on the crucial facts about these properties that are used to prove that they are closed under simulations, so we are able to prove a much more general result.

    \begin{definition}
      Let $X=[a_1\to b_1,\dots,a_n\to b_n]$ be a traversal sequence on $L$. Its \emph{reverse} $X^{-1}$ is the traversal sequence $[b_n\to a_n,\dots,b_1\to a_n]$ on $L$.
    \end{definition}

    The reverse is intuitively the traversal sequence resulting from walking through $X$ backwards.

    \begin{definition}\label{def:imp prop}
      Let $\Sigma$ be a finite set of \emph{variables}. A \emph{traversal formula} is a finite sequence of variables and their formal inverses, such as $XX^{-1}Y$ or $XX$ (which we abbreviate $X^2$) if $X,Y\in\Sigma$.
      For a gizmo $G$, a \emph{variable assignment} is a function $\Sigma\to\travseq{\locs G}$.
      The \emph{evaluation} $f[t]$ of a traversal formula $t$ under a variable assignment $f$ is the traversal sequence obtained by replacing each variable in the formula with its assignment, interpreting inverse as the reverse sequence and concatenating.
      A set $S$ of traversal formulas is \emph{simple} if each element of $\Sigma$ appears exactly once in exactly one element of $S$, and no inverses appear in elements of $S$. For a simple set $S$ of traversal formulas and a traversal formula $x$, the \emph{implication property} $S\implies x$ is the following statement about a gizmo $G$: for any variable assignment for $G$, if the evaluation of each element of $S$ is in $G$, then the evaluation of $x$ is in $G$. An implication property defines a class of gizmos, namely the gizmos for which $S\implies x$ is true.
    \end{definition}

    We generally write $S$ as a comma-separated list, without braces. For instance, the implication property $XY\implies X$ says of a gizmo $G$ that whenever $XY\in G$, also $X\in G$. This is exactly the statement that $G$ is prefix-closed, so the prefix-closed gizmos are described by $XY\implies X$.

    We often use implication properties as adjectives, using brackets for readability. For instance, a `$[X\implies X^{-1}]$ gizmo' is a gizmo satisfying $X\implies X^{-1}$.

    The hypothesis that $S$ is simple is necessary for the resulting class to be closed. For instance, the mismatched dicrumblers (\ref{fig:mismatched dicrumblers}) satisfies $XX\implies XXX$, which is \emph{not} an implication property since $X$ appears twice in $XX$. But as we will see in \autoref{cor:other universal all}, the mismatched dicrumblers simulates every regular gizmo, including ones which do not satisfy $XX\implies XXX$.

    It is important to note that the variables in an implication property can stand for arbitrary traversal \emph{sequences}, not just single traversals. This means implication properties are quite strong, and checking whether a specific gizmo satisfies one is not trivial.

    For an implication property $S\implies x$, we can assume without loss of generality that $S$ is finite: finitely many variables (counting inverses) appear in $x$, and each appears it only one element of $S$. Take the finite set $S'\subset S$ of traversal formulas in $S$ containing a variable that appears in $x$, and remove all variables in $\Sigma$ which only appear in elements of $S\setminus S'$. Then $S'\implies x$ is equivalent to $S\implies x$.%
    \footnote{This fails only for the trivial case with the empty gizmo and an implication property of the form $S\implies[~]$.}

    \begin{theorem}\label{thm:imp prop closed}
      For any implication property $S\implies x$, the class of gizmos satisfying $S\implies x$ is closed under arbitrary simulation.
    \end{theorem}

    \begin{proof}
      We consider each operation in simulation.
      \begin{itemize}
        \item Let $I$ be an arbitrary index set, and suppose $G_i$ satisfies $S\implies x$ for $i\in I$. Let $G=\bigotimes\limits_{i\in I}G_i$. Consider a variable assignment $f:\Sigma\to\travseq {\locs G}$, and assume the evaluation under $f$ of each element of $S$ is in $G$. For each $i\in I$, there is an induced variable assignment $f_i:\Sigma\to\travseq{\locs G_i}$ with $f_i:X\mapsto f(X)|_{G_i}$.

        Since $S$ is simple, each variable $X$ appears in some $t\in S$.
        Since $f[t]$ contains $f(X)$ as a substring and is in $G$, each traversal in $f(X)$ is on a single $G_i$.
        Thus for any traversal formula $t$, $f[t]$ is an interleaving of $f_i[t]$, and in particular $f_i[t]=f[t]|_{G_i}$.

        For each $t\in S$ and $i\in I$, since $f[t]\in G$, we have $f_i[t]\in G_i$. But $G_i$ satisfies $S\implies x$, so $f_i[x]\in G_i$. Since $f[x]$ is an interleaving of $f_i[x]$, we have $f[x]\in G$.

        \item Suppose $G$ satisfies $S\implies x$ and $\sim$ is an equivalence
          relation on $\locs G$. Let $f:\Sigma\to\travseq{\locs G/{\sim}}$ be a
          variable assignment such that for every $t\in S$, $f[t]\in G/{\sim}$.
          So ${\pi_\sim}_\circ^*(X_t)\leadsto f[t]$ for some $X_t\in G$, and we
          can decompose $X_t$ into sequences that transitively contract to the evaluations of
          individual variables in $t$. Since each variable in $\Sigma$ appears
          exactly once in some $t\in S$, this gives a variable assignment
          $\widetilde f:\Sigma\to\travseq{\locs G}$ such that $\widetilde
          f[t]=X_t\in G$ for each $t\in S$, and ${\pi_\sim}_\circ^*(\widetilde
          f(X))\leadsto f(X)$ for each $X\in\Sigma$. Thus
          ${\pi_\sim}_\circ^*(\widetilde f[t])\leadsto f[t]$ for any traversal
          formula $t$. Since $G$ satisfies $S\implies x$, $\widetilde f[x]\in
          G$, but then $f[x]\in G/{\sim}$.

        \item Suppose $G$ satisfies $S\implies x$ and $L\subset\locs G$. Let $f:\Sigma\to \travseq L$ be a variable assignment such that for every $t\in S$, $f[t]\in G|_L$. Then $f[t]\in G$, so $f[x]\in G$, and since $f[x]$ is on $L$ also $f[x]\in G|_L$.
      \end{itemize}
    \end{proof}

    Here is a more intuitive but less careful argument for this theorem: suppose we have a network of gadgets all satisfying $S\implies x$ and an assignment $f$ of variables to paths through the network, where the concatenation of these paths $f[t]$ is legal for each $t\in S$. If we restrict to any particular gadget, the restricted path $f[t]|_{G_i}=f_i[t]$ is still legal, so by hypothesis the path $f_i[x]$ is legal for that gadget. But then the path $f[x]$ corresponding to $x$ is legal according to every gadget, so it is legal over all. The assumption that $S$ is simple is needed to obtain a unique assignment for each variable: if $X$ appears multiple times in $S$, the different occurrences might represent different paths through the network, and we would not obtain consistent variable assignments for the individual gadgets.

    Since prefix-closed gizmos are exactly $[XY\implies X]$ gizmos, we have an immediate corollary:

    \begin{corollary}\label{cor:prefix-closed closed}
      Prefix-closed gizmos are closed under arbitrary simulation.
    \end{corollary}

    This fact helps justify considering simulation specifically between prefix-closed gizmos. If some class $\mathcal C$ of prefix-closed gizmos is closed within prefix-closed gizmos, meaning it cannot simulate any prefix-closed gizmos outside $\mathcal C$, then it is also closed for general gizmos.

    If we interpret prefix-closed gizmos as representing gadgets for reachability (as opposed to targeted set reconfiguration), then it seems obvious that prefix-closed gizmos should be closed under simulation: if none of the gadgets available care what state they end in, how could we possibly simulate a gadget which does care?

  \subsection{Reversible gizmos}\label{sec:reversible closed}
    As discussed in \autoref{sec:want rev closed},
    it was noticed early in the study of gadgets
    that reversible gadgets are closed under simulation \cite{2statereversible}.
    We now confirm that our definitions of gizmos and simulation achieve this.
    To adapt the definition of reversible
    \cite{jaysonthesis,revdetdag,2statereversible}
    to apply to gizmos,
    we will ask whether a gizmo has \emph{some}
    NFA with the appropriate property:

    \begin{definition}\label{def:reversible}
      An NFA with alphabet $\trav{L}$ is \emph{reversible} if for every transition $a\to b:s\to s'$, there is a reverse transition $b\to a:s'\to s$.%
      \footnote{Reversible NFAs are unrelated to the more widely studied reversible DFAs, where there are never multiple transitions for the same symbol leading into a state. Reversible DFAs are more related to the reverse-deterministic gadgets of Lynch \cite{jaysonthesis}, which do not correspond a class of gizmos.}
      A regular gizmo is \emph{reversible} if it is recognized by a reversible NFA with a single starting state.
    \end{definition}

    This definition sidesteps some of the issues mentioned in \autoref{sec:want rev closed}
    by not caring which NFA is used---a regular gizmo is recognized by many NFAs,
    and it's reversible as long as at least one of them is reversible.
    One consequence is that it is not obvious how to check whether
    a given gizmo (described using an NFA) is reversible.
    We require a single starting state to rule out superpositions;
    see \autoref{sec:determinization}
    and recall that we do not allow $\varepsilon$ transitions in our NFAs.

    It's not hard to show that, under this definition,
    reversible gizmos are closed under simulation:
    the operations on NFAs in the proof of \autoref{thm:reg finitely closed}
    preserve reversibility.
    We will instead take the approach of showing that reversible gizmos
    can be described using implication properties.
    This demonstrates some of the power of implication properties,
    and also gives slightly stronger results including
    closure under arbitrary simulation.

    Before proving our main results of this section,
    we need to understand which traversal sequences
    can be made by repeatedly applying the implication property
    $XYZ\implies XYY^{-1}YZ$.

    \begin{definition}
      Let $T=[a_1\to b_1,\dots,a_n\to b_n]$ be a traversal sequence,
      and let $W$ be a walk from $0$ to $k$ on the path graph with $n+1$ vertices,
      numbered $0$ through $n$.
      The \emph{zigzag on $T$ of shape $W$} is the traversal sequence
      that corresponds to performing $T$ forwards and backwards according to $W$.
      That is, a \emph{forward} step $i-1\to i$ in $W$
      corresponds to the traversal $a_i\to b_i$,
      and a \emph{backward} step $i\to i-1$ corresponds to $b_i\to a_i$.
      The \emph{height} of a zigzag is the number $k$ where its shape ends,
      which is the number of forward steps minus the number of backward steps.
    \end{definition}

    \begin{proposition}\label{prop:concat zigzag}
      Let $X$ be a zigzag on $S$ of height $|S|$,
      and let $Y$ a zigzag on $T$ of height $k$.
      Then $XY$ is a zigzag on $ST$ of height $|S|+k$.
    \end{proposition}
    \begin{proof}
      Let $V$ and $W$ be the shapes of $X$ and $Y$, respectively.
      We obtain a walk $V(W+|S|)$ that start at $0$,
      follows $V$ (which ends at $|S|$),
      and then follows a copy of $W$ translated to start at $|S|$
      and end at $|S|+k$.
      The zigzag of this shape on $ST$ is $XY$:
      edges before $|S|$ correspond to traversals in $S$ as in $X$,
      and edges after $|S|$ correspond to traversals in $T$ as in $Y$,
      since the indices in both $W$ and $Y$
      have been shifted by $|S|$.
    \end{proof}

    \begin{lemma}\label{lem:zigzag}
      Let $T$ be a traversal sequence of length $n$.
      The traversal sequences that can be generated
      by repeatedly applying $XYZ\implies XYY^{-1}YZ$ to $T$
      are precisely the height-$n$ zigzags on $T$.
    \end{lemma}

    \begin{proof}
      Clearly $T$ is a zigzag on itself, with shape the trivial (all forward) walk from $0$ to $n$.
      If $XYZ$ is a height-$n$ zigzag on $T$, we can partition its shape
      in the analogous way $UVW$.
      Then $XYY^{-1}YZ$ is a height-$n$ zigzag of shape $UVV^{-1}VW$,
      where $V^{-1}$ means the walk that is $V$ backwards.
      Thus every traversal sequence generated in this way is a height-$n$ zigzag on $T$.

      For the other direction, it suffices to show that every walk from $0$ to $n$
      can be generated from the trivial walk via $XYZ\implies XYY^{-1}YZ$.
      Consider a nontrivial walk $W$, which must contain a backward step.
      Consider a run of minimum length $m$ of consecutive steps in the same direction in $W$.
      If this run contains the first step, then $W$ starts with $m$ forward steps
      followed by a run of $i$ backward steps.
      But since $m$ is minimal, $i\geq m$, and since the walk can't go past $0$, $i\leq m$.
      We will use this run of $m$ backward steps instead.
      We handle the run containing the last step similarly.

      We now have a shortest run which is not at either end of $W$.
      In particular, there are runs of at least $m$ steps in the other direction
      both before and after our run.
      Call the run of $m$ steps in the other direction $R$, so our shortest run is $R^{-1}$.
      Then the walk has the form $W=QRR^{-1}RS$ for some $Q$ and $S$,
      so $W$ is the result of applying the implication property to a shorter walk $QRS$.
      The result then follows by induction on the length of $W$.
    \end{proof}

    \begin{theorem}\label{thm:reversible nfa xyyyz}
      A regular gizmo is recognized by a reversible NFA
      (possibly with multiple starting states)
      if and only if it satisfies $XYZ\implies XYY^{-1}YZ$.
    \end{theorem}

    \begin{proof}
      The forward direction is easy:
      if a reversible NFA accepts $XYZ$, consider a corresponding path from a starting state
      to an accepting state.
      To accept $XYY^{-1}YZ$, follow the same path through $X$ and $Y$,
      rewind backward along the path
      for $Y^{-1}$,
      and then resume following the path forward for $Y$ and $Z$.

      For the reverse direction,
      let $G$ be a $[XYZ\implies XYY^{-1}YZ]$ gizmo,
      and let $M$ be a DFA recognizing it.
      We write $\delta(s,a\to b)$ for the state $M$ transitions to
      from $s$ upon reading $a\to b$.

      We construct an NFA $N$ as follows:
      \begin{itemize}
        \item The states of $N$ are the non-empty sets of states of $M$.
        \item The starting states of $N$ are those that contain the starting state of $M$.
        \item The accepting states of $N$ are those that contain only accepting states of $M$.
        \item For a traversal $a\to b$ and states $S$ and $T$ of $N$,
          there is a transition $a\to b:S\to T$ if and only if
          \begin{itemize}
            \item for all $s\in S$, $\delta(s,a\to b)\in T$, and
            \item for all $t\in T$, $\delta(t,b\to a)\in S$.
          \end{itemize}
      \end{itemize}

      The idea is that as we move through $N$, the current state $S$
      is the set of states that $M$ might be in.
      Unlike a superposition, we never get to chose which state $M$ is actually in:
      we can only take actions that are legal in all possible states.
      In this sense, $S$ acts like the intersection
      of the (languages recognized by) all of the states in $S$.
      To transition from $S$ to $T$, we require that
      every state in $S$ transitions to some state in $T$,
      so that $T$ contains all possible states after the transition.
      We also require the reverse condition to make $N$ reversible.

      Since the definition of the transitions of $N$ is symmetric,
      $N$ is reversible: it allows $a\to b:S\to T$ if and only if it allows $b\to a:T\to S$.
      To complete the proof,
      we will show that $N$ and $M$ recognize the same language, namely $G$.

      Let $T=[a_1\to b_1,\dots,a_n\to b_n]$ be a traversal sequence accepted by $N$,
      and consider the sequence of states $S_0,\dots,S_n$ that $N$ passes through,
      with $S_0$ a starting state and $S_n$ an accepting state.
      Let $s_0\in S_0$ be the starting state of $M$,
      and let $s_{i} = \delta(s_{i-1},a_i\to b_i)$ be the state $M$ is in after reading
      $i$ traversals from $T$.
      By the construction of $N$ and using induction, $s_i\in S_i$.
      Since $s_n\in S_n$, in particular $s_n$ is an accepting state, so $M$ accepts $T$.

      Conversely, let $T=[a_1\to b_1,\dots,a_n\to b_n]$ be a traversal sequence accepted by $M$.
      Since $G$ satisfies $XYZ\implies XYY^{-1}YZ$, by \autoref{lem:zigzag}
      $M$ also accepts every height-$n$ zigzag on $T$.

      Let $S_k$ be the set of states that
      $M$ can be in after reading a height-$k$ zigzag on $T$.
      We will prove that $S_0,\dots,S_n$ is a path that $N$ can take to accept $T$.
      To do this, we must show that $S_0$ is initial, $S_n$ is accepting,
      and both conditions hold for $N$ to have the transition
      $a_k\to b_k:S_{k-1}\to S_k$ for $0<k\leq n$.

      \begin{itemize}
        \item After reading the empty traversal sequence,
          which is a height-$0$ zigzag on $T$,
          $M$ is in its starting state $s_0$.
          Thus $s_0\in S_0$.
        \item Consider some state $s\in S_n$,
          and let $Z$ be a height-$n$ zigzag witnessing this,
          meaning $M$ is in $s$ after reading $Z$.
          Since $M$ accepts $Z$, $s$ is accepting.
        \item Consider some $s\in S_{k-1}$,
          and let $Z$ be a height-$(k-1)$ zigzag witnessing this.
          Then $Z'=Z[a_k\to b_k]$ is a height-$k$ zigzag on $T$,
          and $M$ is in state $t=\delta(s,a_k\to b_k)$ after reading $Z'$.
          Thus $t\in S_k$, as desired.
        \item Finally, consider some $t\in S_k$,
          and let $Z$ be a height-$k$ zigzag witnessing this.
          Then $Z'=Z[b_k\to a_k]$ is a height-$(k-1)$ zigzag on $T$,
          and $M$ is in state $s=\delta(t,b_k\to a_k)$ after reading $Z'$.
          Thus $s\in S_{k-1}$, as desired.
      \end{itemize}
    \end{proof}

    It's worth noting that nothing in this proof (or the next one)
    requires that $G$ is a gizmo---the
    result holds for any regular language with alphabet $\trav L$,
    or really any alphabet with an `inverse' involution.

    \autoref{thm:reversible nfa xyyyz} doesn't directly tell us about reversible
    gizmos, because the reversible NFA it produces may have multiple starting states
    (this is sometimes necessary, such as in the example in \autoref{sec:determinization}).
    But since the language of an NFA with multiple starting states
    is the union of the language of each starting state,
    the gizmos recognized by reversible NFAs
    are precisely the unions (or superpositions) of finitely many reversible gizmos.
    Combining with \autoref{thm:imp prop closed}, we have a
    closure result for this kind of gizmo.

    \begin{corollary}\label{cor:union of reversible closed}
      The class of gizmos which are the union of finitely many reversible gizmos
      is closed under arbitrary simulation.
    \end{corollary}

    Now we will move towards characterizing reversible gizmos.
    It turns out adding the implication property
    $XZ,Y\implies XX^{-1}Y$
    is enough to rule out superpositions.
    Once again, we begin by exploring its implications.

    \begin{definition}
      For a gizmo $G$,
      a \emph{cancelable} traversal sequence is
      a concatenation of zero or more zigzags $Z_1\dots Z_j$,
      where $Z_i$ is a height-zero zigzag
      on some $T_i\in G$.
    \end{definition}

    \begin{lemma}\label{lem:cancelable}
      Let $G$ be a $[XYZ\implies XYY^{-1}YZ]$ $[XZ,Y\implies XX^{-1}Y]$ gizmo.
      Let $T\in G$ have length $n$ and let $C$ be cancelable.
      Then $CT\in G$.
      Moreover, for any height-$n$ zigzag $Z$ on $T$,
      also $CZ\in G$.
    \end{lemma}

    \begin{proof}
      We will show that if $T\in G$ and $V$ is a height-zero zigzag on some $S\in G$,
      then $VT\in G$.
      The result follows: $CT\in G$ by induction on $j$,
      and $CZ\in G$ by this to $Z$,
      which is in $G$ by \autoref{lem:zigzag}.

      Let $k$ be the furthest $V$ gets through $S$,
      meaning the highest-numbered vertex its shape $W$ uses.
      Then $W$ is a walk on the path graph with vertices $0$ through $k$.
      Write $S=XZ$ where $X$ is the first $k$ traversals.
      Split $W=W_1W_2$ at the first time it reaches $k$,
      so $W_1$ is a walk from $0$ to $k$ and $W_2$ is a walk from $k$ to $0$.
      Split $V=V_1V_2$ accordingly.
      Then $V_1$ is a zigzag on $X$ of shape $W_1$,
      and $V_2$ is a zigzag on $X^{-1}$ of shape $W_2'$,
      which is $W_2$ with vertex $i$ relabeled $k-i$
      (so that $W_2'$ is a walk from $0$ to $k$).

      Now by \autoref{prop:concat zigzag},
      $V=V_1V_2$ is a zigzag on $XX^{-1}$ of height $2k$,
      and $VT$ is a zigzag on $XX^{-1}T$.
      Since $T$ and $S=XZ$ are in $G$, by assumption $XX^{-1}T\in G$,
      and by \autoref{lem:zigzag}, $VT\in G$.
    \end{proof}

    \begin{theorem}\label{thm:reversible gizmo xyyyz xxy}
      A regular gizmo is recognized by a reversible NFA with a single starting state
      if and only if it satisfies
      $XYZ\implies XYY^{-1}YZ$ and $XZ,Y\implies XX^{-1}Y$.
    \end{theorem}

    For prefix-closed gizmos, $XZ,Y\implies XX^{-1}Y$ is equivalent to
    $X,Y\implies XX^{-1}Y$.

    \begin{proof}
      The proof is very similar to the proof of \autoref{thm:reversible nfa xyyyz}.
      The forward direction is similarly easy.
      For the reverse direction, we again let $M$ be a DFA recognizing $G$.
      We begin with the same construction of $N$,
      but we need to make an NFA with only one starting state.

      The implication property $XZ,Y\implies XX^{-1}Y$
      says that if $XZ\in G$, then $G[XX^{-1}]\subset G$,
      or that performing $XX^{-1}$ can't hurt.
      The idea behind our starting state is that more generally,
      if we aren't in a superposition, performing a cancelable sequence can't hurt.
      If we make a starting state that covers all cancelable sequences,
      the most constrained state in it is the starting state of $M$,
      and when we perform a cancelable sequence we return to the starting state.

      Let $N'$ be $N$ except that the only starting state $Q_0$ of $N'$
      is the set of states $M$ can be in after reading a cancelable traversal sequence.

      Since the empty sequence is cancelable, $Q_0$ contains the starting state of $M$,
      meaning $Q_0$ is a starting state of $N$.
      Thus the language of $N'$ is a subset of that of $N$.
      In particular, $M$ accepts everything that $N'$ does,
      and $N'$ is reversible.
      What remains is showing that $N'$ accepts everything $M$ does.

      Let $T=[a_1\to b_1,\dots,a_n\to b_n]$ be a traversal sequence accepted by $M$.
      By \autoref{lem:cancelable}, $M$ also accepts $CZ$
      for any cancelable $C$ and height-$n$ zigzag $Z$ on $T$.

      Let $S_k$ be the set of states $M$ can be in after reading
      $CZ$, where $C$ is cancelable and $Z$ is a height-$k$ zigzag on $T$.
      We verify the same four conditions as in \autoref{thm:reversible nfa xyyyz}.

      \begin{itemize}
        \item If $s\in Q_0$, then some cancelable $C$ takes $M$ to $s$.
          With that $C$ and $Z=[~]$, we have $s\in S_0$.
          Conversely, if $s\in S_0$, then $CZ$ takes $M$ to $s$.
          But $C$ is cancelable and $Z$ is a height-$0$ zigzag, so $CZ$ is cancelable
          and $s\in Q_0$. Thus $S_0=Q_0$ is the starting state.
        \item If $s\in S_n$, some $CZ$ takes $M$ to $s$.
          But $C$ and $Z$ fit the assumptions of \autoref{lem:cancelable},
          so $CZ\in G$ and thus $s$ is accepting.
        \item Let $s\in S_{i-1}$, and let $CZ$ be a witness.
          Reading $CZ[a_i\to b_i]$ puts $M$ in state $t=\delta(s,a_i\to b_i)$.
          Since $Z[a_i\to b_i]$ is a height-$i$ zigzag on $T$,
          we have $t\in S_i$.
        \item Similarly, if $t\in S_i$,
          then $\delta(t,b_i\to a_i)\in S_{i-1}$ by considering $CZ[b_i\to a_i]$.
      \end{itemize}
    \end{proof}

    This provides a natural way to extend reversibility to nonregular gizmos:%
    \footnote{
      Alternatively, we could consider reversible NFAs
      that are allowed to have infinitely many states.
    }

    \begin{definition}\label{def:arb reversible}
      A gizmo is \emph{reversible}
      if it satisfies
      $XYZ\implies XYY^{-1}YZ$ and $XZ,Y\implies XX^{-1}Y$.
    \end{definition}

    \begin{corollary}\label{cor:reversible closed}
      Reversible gizmos are closed under arbitrary simulation.
    \end{corollary}

  \subsection{Strictly bounded gizmos}\label{sec:strictly bounded closed}
    Our next classes are defined by bounding the number of `interesting' traversals we can make. This corresponds to DAG or LDAG gadgets \cite{revdetdag,jaysonthesis}, depending on what we mean by `interesting'. These classes will turn out to be closed under finite but not arbitrary simulation, since the bound for a tensor product becomes infinite when there are infinitely many multiplicands.

    \begin{definition}\label{def:strictly bounded}
      A gizmo $G$ is \emph{strictly bounded by} a number $n$ if every traversal sequence $X\in G$ contains at most $n$ traversals other than self-loops $a\to a$.

      A gizmo is \emph{strictly bounded} if it is strictly bounded by any number.
    \end{definition}

    Strictly bounded gizmos correspond to DAG gadgets \cite{revdetdag,jaysonthesis}.

    \begin{theorem}\label{thm:strictly bounded closed}
      Strictly bounded gizmos are closed under simulation.
    \end{theorem}

    \begin{proof}
      We consider each operation in simulation.
      \begin{itemize}
        \item Let $I$ be a finite set, and suppose $G_i$ is strictly bounded by $n_i$ for each $i\in I$. Let $X\in\otimes_{i\in I}G_i$. Each non-self-loop traversal in $X$ corresponds to exactly one non-self-loop traversal in some $X|_{\locs G_i}$. But $X|_{\locs G_i}\in G_i$ has at most $n_i$ such traversals, so $X$ has at most $\sum_{i\in I}n_i$ traversals other than self-loops. Thus $\otimes_{i\in I}G_i$ is strictly bounded by $\sum_{i\in I}n_i$.
        \item Suppose $G$ is strictly bounded by $n$, and let $\sim$ be an equivalence relation on $\locs G$. Let $X\in G/{\sim}$. Then there is some $\widetilde X\in G$ with ${\pi_\sim}_\circ^*(\widetilde X)\leadsto X$. By assumption, $\widetilde X$ has at most $n$ non-self-loop traversals. Since ${\pi_\sim}_\circ$ preserves self-loops, ${\pi_\sim}_\circ^*(\widetilde X)$ also has at most $n$ non-self-loop traversals. Transitive contraction cannot increase the number of non-self-loop traversals, so $X$ also has at most $n$ of them. So $G/{\sim}$ is strictly bounded by $n$.
        \item Suppose $G$ is strictly bounded by $n$, and $L\subset\locs G$. Any $X\in G|_L$ is also in $G$, and hence has at most $n$ traversals other than self-loops.
      \end{itemize}
    \end{proof}

  \subsection{Weakly bounded gizmos}\label{sec:weakly bounded closed}
    The key characteristic of the LDAG gadgets defined by Lynch \cite{jaysonthesis} is that they can change state boundedly many times. Unfortunately for us, changing state is not a natural notion for gizmos, and in fact some gizmos corresponding to LDAG gadgets can change state arbitrarily many times, in the sense that $G[XY]=G\neq G[X]$. For instance, let $G$ be the minimal gizmo containing $(A|B)^*AC$ where the letters are disjoint traversals; this gizmo describes an LDAG gadget, but $G[AB]=G\neq G[A]$.

    It seems that defining gizmos corresponding to LDAG gadgets directly would require another layer of abstraction, to keep track of which traversals are considered `state-changing'. Instead, we resort to state machines, using essentially the same definition as Lynch \cite{jaysonthesis}.

    \begin{definition}\label{def:weakly bounded}
      An NFA is \emph{weakly acyclic} if it has no cycles containing multiple states. A gizmo is \emph{weakly bounded} if it is recognized by an acyclic NFA.
    \end{definition}

    We say `weakly' since we allow loops on single states, and there is a stricter notion which defines NFAs which describe strictly bounded gizmos (see \autoref{lem:strictly bounded char}).

    For the example gizmo containing $(A|B)^*AC$, there is a weakly acyclic NFA with three states and transitions $A,B:1\to 1$, $A:1\to 2$, and $C:2\to 3$. The apparent state changing when fed $AB$ is a superposition which is entered and then collapsed, which can occur arbitrarily many times despite each path having bounded length (ignoring loops).

    We will show in \autoref{cor:strictly => weakly bounded} that strictly bounded gizmos are also weakly bounded.

    \begin{theorem}\label{thm:weakly bounded closed}
      Weakly bounded gizmos are closed under simulation.
    \end{theorem}

    \begin{proof}
      Each operation in the proof of \autoref{thm:reg finitely closed} preserves weakly acyclic NFAs.
    \end{proof}

    \begin{lemma}\label{lem:bounded not arb closed}
      Weakly and strictly bounded gizmos are \emph{not} closed under arbitrary simulation.
    \end{lemma}

    \begin{proof}
      Consider the arbitrary simulation from \autoref{lem:reg not arb closed}. Take $X=[A\to B,C\to D]^\infty$ to alternate between the two traversals. Then $G_X$ is the mismatched dicrumblers (\autoref{fig:mismatched dicrumblers}). So we have a simulation from the ordered dicrumblers, which is both weakly and strictly bounded, to the mismatched dicrumblers, which is neither.
    \end{proof}

  \subsection{Between weakly and strictly bounded}\label{sec:statepreserving}

    We next consider a handful of restrictions one can apply to the weakly acyclic NFA
    recognizing a weakly bounded gizmo, which yield additional closed classes.
    Specifically, we consider the \emph{state-preserving transitions}
    $a\to b:s\to s$ of the NFA.

    \begin{definition}\label{def:state preserving}
      Let $D$ be a weakly acyclic NFA (with an alphabet of traversals).
      \begin{itemize}
        \item If for every state-preserving transition $a\to b:s\to s$
          and transition from $s$ to $t$, there is another state-preserving transition
          $a\to b:t\to t$, we say $D$ is \emph{opening state-preserving (OSP)}.
        \item If for every state-preserving transition $a\to b:t\to t$
          and transition from $s$ to $t$, there is another state-preserving transition
          $a\to b:s\to s$, we say $D$ is \emph{closing state-preserving (CSP)}.
        \item If for every state-preserving transition $a\to b:s\to s$,
          there is another state-preserving transition $b\to a:s\to s$,
          we say $D$ is \emph{undirected state-preserving (USP)}.
      \end{itemize}
      A gizmo $G$ has each property if there is a weakly acyclic NFA
      with the property that recognizes $G$.
    \end{definition}

    More intuitively: opening state-preserving says that state-preserving
    transitions can open (become traversable) but can never close;
    closing state-preserving is the opposite,
    and undirected state-preserving says that state-preserving transitions
    must go both ways.

    Because a strictly bounded gizmo has a weakly acyclic NFA with no
    nontrivial state-preserving transitions, it vacuously satisfies all three properties.
    So these three classes of gizmos---and intersections of them---lie between
    weakly and strictly bounded.

    Before proving closure, we note that these properties would not define
    closed classes without the requirement that $G$ is weakly bounded:
    the mismatched dicrumblers (\autoref{fig:mismatched dicrumblers})
    has no nontrivial state-preserving transitions and thus would satisfy all three,
    but it can simulate gadgets that don't (see \autoref{cor:other universal all}).

    \begin{theorem}\label{thm:state preserving closed}
      OSP weakly bounded gizmos,
      CSP weakly bounded gizmos,
      and USP weakly bounded gizmos
      are each closed under simulation.
    \end{theorem}

    \begin{proof}
      Consider the operations in the proof of \autoref{thm:reg finitely closed}.
      The constructions for tensor product and subgizmo
      straightforwardly respect state-preserving transitions,
      and so preserve all three properties.
      Quotients require a bit more care.

      Consider a state-preserving transition $a\to b:s\to s$
      in the NFA for $G/\sim$ constructed
      from a weakly acyclic NFA $D$.
      This transition comes from contracting a sequence of transitions in $D$
      that form a path from $s$ to $s$.
      Since $D$ is weakly acyclic, any such path must remain at $s$,
      and thus consists entirely of state-preserving transitions.

      For OSP, each transition in the path remains open (and state-preserving)
      upon making some other transition
      to state $t$,
      so the full path is still available as the transition $a\to b:t\to t$ in the quotient.
      CSP is similar.

      For USP, each transition in the path has a reverse, so the reverse of the path
      can be contracted to the transition $b\to a:s\to s$.
    \end{proof}

  \subsection{Balanced gizmos}\label{sec:balanced closed}

    Our next gizmo class distinguishes the 2-toggle (\autoref{fig:2-toggle}) from the locking 2-toggle (\autoref{fig:locking 2-toggle}). Both are reversible, and it is easy to simulate a locking 2-toggle with 2-toggles (by protecting each tunnel with a 1-toggle), but not the other way around. We will see that the locking 2-toggle is balanced but the 2-toggle is not, so it is impossible to simulate the 2-toggle with locking 2-toggles. Intuitively, the relevant property of the locking 2-toggle is that if the agent enters some location, it must exit that location before it enters it again. Balanced gizmos make this explicit, and allow any constant number of consecutive entrances to `build up' before they need corresponding exits.

    \begin{definition}\label{def:balanced}
      For a set $L$, let $X\in\travseq{L}$, and $a\in L$. The \emph{deficit} $\deficit_aX$ at $a$ in $X$ in the net number of times $a$ is entered; that is, the number of traversals in $X$ of the form $a\to\cdot$ minus the number of the form $\cdot\to a$. The \emph{total deficit} of $X$ is the sum of the absolute deficits at each location $\deficit X=\sum\limits_{a\in L}|\deficit_aX|$.

      A gizmo $G$ is \emph{balanced} if its \emph{maximum total deficit} $\max\limits_{X\in G}\deficit X$ is finite.
    \end{definition}

    For gizmos with finitely many locations, it is equivalent to say that the absolute deficit $|\deficit_aX|$ at each location is bounded.

    \begin{theorem}\label{thm:balanced closed}
      Balanced gizmos are closed under simulation.
    \end{theorem}

    \begin{proof}
      We consider each operation in simulation.
      \begin{itemize}
        \item Let $I$ be a finite set, and suppose $G_i$ has maximum total deficit $n_i$ for each $i\in I$. Consider a traversal sequence $X\in\bigotimes\limits_{i\in I}G_i$. Then $X|_{\locs G_i}\in G_i$, so $$\deficit X=\sum_{i\in I}\deficit X|_{\locs G_i}\leq\sum_{i\in I}n_i.$$ Hence $\bigotimes\limits_{i\in I}G_i$ has maximum total deficit at most $\sum\limits_{i\in I}n_i$, which is finite.
        \item Suppose $G$ has maximum total deficit $n$, and let $\sim$ be an equivalence relation on $\locs G$. Contracting $[a\to b][b\to c]\leadsto[a\to c]$ removes one entrance and one exit at $b$, which does not change the deficit at $b$. Thus if $X\leadsto Y$, $\deficit X=\deficit Y$. Let $X\in G/{\sim}$, so ${\pi_\sim}_\circ^*(Y)\leadsto X$ for some $Y\in G$. Then $\deficit X=\deficit {\pi_\sim}_\circ^*(Y)\leq \deficit Y\leq n$ by the triangle inequality, so $G/{\sim}$ has maximum total deficit at most $n$.
        \item Suppose $G$ has maximum total deficit $n$ and $L\subset\locs G$. If $X\in G|_L$, then $X\in G$ so $\deficit X\leq n$. Thus $G|_L$ has maximum total deficit at most $n$.
      \end{itemize}
    \end{proof}

    \begin{lemma}\label{lem:balanced not arb closed}
      Balanced gizmos are not closed under arbitrary simulation.
    \end{lemma}

    \begin{proof}
      We can use exactly the same counterexample as for bounded gizmos, in the proof of \autoref{lem:bounded not arb closed}. The ordered dicrumblers is balanced, with maximum total deficit $4$, but the mismatched dicrumblers is not.
    \end{proof}

\section{Universal simulation}\label{sec:universality}

  In this section, we provide positive answers to many instances of \autoref{ques:gizmo sim prefix-closed}.

  We will show, for several classes $\mathcal C$, that a specific small set $S$ of gizmos simulates every nonempty regular prefix-closed gizmo in $\mathcal C$. Note that if $\mathcal C$ is closed under finite simulation, which it will be in each of our results, then so is the set of regular prefix-closed gizmos in $\mathcal C$. If in addition $S\subset\mathcal C$, which again will be the case for us, we exactly characterize the gizmos which can be simulated by $S$: they are precisely the nonempty regular prefix-closed gizmos in $\mathcal C$. Thus we are able to answer every instance of \autoref{ques:gizmo sim prefix-closed} for a particular value of $S$.

  \begin{definition}
    A set $S$ of gizmos is \emph{universal} for a class $\mathcal C$ of gizmos if $S\subset \mathcal C$ and $S$ simulates every nonempty gizmo in $\mathcal C$.
    We define \emph{arbitrarily universal} similarly.
  \end{definition}
  We avoid empty gizmos because they would otherwise be an uninteresting technical detail in each of our universality results. Empty gizmos are boring; there is only one empty gizmo on each set of locations, and there is little to say about simulations of empty gizmos. We shall say what there is:
  empty gizmos are closed under arbitrary simulation,
  and gizmos containing $[~]$ are those satisfying the implication property $\emptyset\implies[~]$,
  so they are also closed under arbitrary simulation.
  A prefix-closed gizmo is nonempty iff it contains $[~]$,
  so nonempty prefix-closed gizmos are closed under arbitrary simulation.
  Any gizmo $G$ with at least one location $\ell$ which doesn't contain $[~]$ simulates $(G\otimes G)|_{\{(0,\ell)\}}$, which is the empty gizmo with one location. The empty gizmo with one location can simulate any finite empty gizmo and arbitrarily simulate any empty gizmo.

  We often say that a gadget is universal for a class to mean that the set of gizmos corresponding to the states of that gadget is universal. If $S$ is finite, then the tensor product $\bigotimes S$ of the gizmos in $S$ can be simulated by $S$ and can simulate each element of $S$, so $\bigotimes S$ alone is universal as well. Thus, unless we aim to minimize our universal gizmos, finding any finite universal set is as good as finding a single universal gizmo. All of the universal sets in our results will be small and contain only relatively simple, regular, ``natural'' gizmos.

  Universality is very closely analogous to the notion of hardness for a complexity class in complexity theory; we have replaced classes of decision problems with classes of gizmos, and reductions with simulations.%
  \footnote{Formally, these both define preorders, and a complete problem or universal gizmo is precisely a maximum element of a downwards-closed subset of the preorder.}
  One of the crucial facts in complexity theory---that reductions preserve hardness---also has an analog for gizmos.

  \begin{lemma}\label{lem:sim preserves universality}
    Suppose a set $S$ is (resp. arbitrarily) universal for a class $\mathcal C$, and another set $S'$ (resp. arbitrarily) simulates every gizmo in $S$. Then $S'$ is also (resp. arbitrarily) universal for $\mathcal C$.
  \end{lemma}

  \begin{proof}
    This follows from transitivity of simulation: if $H\in\mathcal C$, then $S$ simulates $H$, so $S'$ also simulates $H$.
  \end{proof}

  As in complexity theory, once we know of one universal set $S$ of gizmos for a class, it is easy to find more by simply showing they simulate each gizmo in $S$. For instance, we will prove (\autoref{thm:door universal all}) that the door (\autoref{fig:door}) is universal for regular prefix-closed gizmos; the mismatched dicrumblers (\autoref{fig:mismatched dicrumblers}) simulates the door \cite{planardoors}, so it is also universal for regular prefix-closed gizmos.

  For the remainder of this section,
  we are exclusively concerned with finite simulations
  and prefix-closed, regular, nonempty gizmos.
  In particular, when we describe gizmos in terms of gadgets
  we do not need to specify which states are accepting: they all are.

  We begin with some abstract results in \autoref{sec:basis theory} which will help to prove our simulations correct. In the remaining subsections, we prove several universality results, in roughly decreasing order of the power of the gizmo classes involved.

  \subsection{How to verify simulations}\label{sec:basis theory}

    Before we prove specific universality results, we will develop a bit of theory which makes it easier to discuss and prove correctness of simulations.

    \begin{definition}\label{def:basis}
      Let $S=(I,\{G_i\}_{i\in I},\sim,L)$ be a simulation using regular gizmos. Let $G_\otimes=\bigotimes\limits_{i\in I}G_i$ and $G=G_\otimes/{\sim}|_L$, so $G$ is the simulated gizmo. A \emph{basis} for $S$ is a set $\mathcal B\subset\travseq{\locs G_\otimes}$ of traversal sequences such that
      \begin{enumerate}
        \item For each $X\in G$, there is a sequence $B_1,\dots,B_k$ of elements of $\mathcal B$ and a traversal sequence $\widetilde X$ such that $B_1\cdots B_k\in G_\otimes$, we can construct $\widetilde X$ by inserting self-loops into $B_1\cdots B_k$, and ${\pi_\sim}_\circ^*(\widetilde X)\leadsto X$.
        \item For each $B\in\mathcal B$, for some $a,b\in L$, ${\pi_\sim}_\circ^*(B)\leadsto [a\to b]$.
        \item For each $B=[a_1\to b_1,\dots,a_k\to b_k]\in\mathcal B$, the only locations in ${\pi_\sim}_\circ^*(B)$ which are in $L$ are the very first and last, namely $[a_1]$ and $[b_k]$.
      \end{enumerate}

      An \emph{internal state} of $S$ is a state of $G_\otimes$, i.e. a nonempty gizmo of the form $G_\otimes[X]$. An internal state is \emph{reachable} if it can be written as $G_\otimes[B_1\cdots B_k]$ for $B_1,\dots,B_k\in\mathcal B$.

      The \emph{induced NFA}
      $D_\mathcal B$ has for states the reachable internal states, alphabet $\trav{L}$, and a transition $a\to b:s\to s'$ if there is some $B\in\mathcal B$ with $s[B]=s'$ and ${\pi_\sim}_\circ^*(B)\leadsto[a\to b]$. A state $G_\otimes[X]$ is accepting if $[~]\in G_\otimes[X]$. The starting state is $G_\otimes$.
    \end{definition}

    A basis is supposed to capture all the nontrivial paths the agent might need to take through the simulation. For the example simulation in \autoref{fig:sim:tripwire-lock -> 2-toggle}, one basis contains
    \begin{align*}
    [A\to B,E\to F,I\to J,R\to Q,L\to K,C\to D,F\to E,G\to H],\\
    [M\to N,P\to O,L\to K,C\to D,I\to J,R\to Q,O\to P,S\to T],
    \end{align*}
    and the reverses of these two sequences.

    The NFA induced by a basis is an abstract description of how the basis paths behave and interact. This abstraction makes it easier to reason about simulations, particularly since the simulated gizmo is entirely determined by $D_\mathcal B$:

    \begin{theorem}\label{thm:basis minimal gizmo}
      Let $\mathcal B$ be a basis for a simulation $(I,\{G_i\}_{i\in I},\sim,L)$. Then the simulated gizmo $\bigotimes_{i\in I}G_i/{\sim}|_L$ is the minimal gizmo containing $\mathcal L(D_\mathcal B)$.
    \end{theorem}

    \begin{proof}
      We write $G_\otimes=\bigotimes_{i\in I}G_i$ and $G=G_\otimes/{\sim}|_L$.
      We first prove a characterization of $\mathcal L(D_\mathcal B)$:

      \begin{lemma}\label{lem:induced nfa char}
        For any $X=[a_1\to b_1,\dots,a_k\to b_k]\in\travseq{L}$ and reachable internal state $G_\otimes'$, $D_\mathcal B$ accepts $X$ starting at state $G_\otimes'$ if and only if there is a sequence $B_1,\dots,B_k\in\mathbb B$ such that $B_1\cdots B_k\in G_\otimes'$ and for each $i$, ${\pi_\sim}_\circ^*(B_i)\leadsto[a_i\to b_i]$.
      \end{lemma}

      \begin{proof}
        This only relies on the definition of $D_\mathcal B$; we do not even need the fact that $\mathcal B$ is a basis. We proceed by induction on $X$. For $X=[~]$, $k=0$, so the only possible sequence $B_i$ is empty. By construction, $D_\mathcal B$ accepts $[~]$ starting at $G_\otimes'$ if and only if $G_\otimes'$ is an accepting state if and only if $[~]\in G_\otimes'$.

        Let $X=[a_1\to b_1,\dots,a_k\to b_k]=[a_1\to b_1]X'$. Suppose $D_\mathcal B$ accepts $X$ starting at $G_\otimes'$. Then for some internal state $G_\otimes^{\prime\prime}$, $D_\mathcal B$ has a transition $a\to b:G_\otimes'\to G_\otimes^{\prime\prime}$ and $D_\mathcal B$ accepts $X'$ starting from $G_\otimes^{\prime\prime}$. This transition means there is some $B_1\in\mathcal B$ with $G_\otimes'[B_1]=G_\otimes^{\prime\prime}$ and ${\pi_\sim}_\circ^*(B_1)\leadsto[a_1\to b_1]$. By inductive hypothesis, there is a sequence $B_2,\dots,B_k\in\mathcal B$ where $B_2\cdots B_k\in G_\otimes^{\prime\prime}$ and ${\pi_\sim}_\circ^*(B_i)\leadsto[a_i\to b_i]$ for $i\geq 2$. But then $B_1,\dots, B_k$ is the desired sequence.

        Conversely, suppose $B_1,\dots, B_k$ satisfy the hypothesis. Consider the reachable internal state $G_\otimes^{\prime\prime}=G_\otimes'[B_1]$. We know $B_2\cdots B_k\in G_\otimes^{\prime\prime}$, and for each $i\geq 2$, ${\pi_\sim}_\circ^*(B_i)\leadsto[a_i\to b_i]$. So by inductive hypothesis $D_\mathcal B$ accepts $X'$ starting at $G_\otimes^{\prime\prime}$. But by the definition of $D_\mathcal B$, it has a transition $a_1\to b_1:G_\otimes'\to G_\otimes^{\prime\prime}$, so $D_\mathcal B$ accepts $X$ starting at $G_\otimes'$.
      \end{proof}

      We will show that if $D_\mathcal B$ accepts $X$ (from the starting state $G_\otimes$), then $X$ is in $G$, and if $X$ is in $G$, then $X$ can be constructed from some sequence which $D_\mathcal B$ accepts by inserting self-loops and performing transitive contractions. This is exactly the condition for $X$ to be in the minimal gizmo containing $\mathcal L(D_\mathcal B)$. Together these two claims suffice to prove the theorem.

      Suppose $D_\mathcal B$ accepts $X$. \autoref{lem:induced nfa char} gives us a sequence $B_1,\dots,B_k$ with each $B_i\in G_\otimes$ and\linebreak ${\pi_\sim}_\circ^*(B_1\cdots B_k)\leadsto X$. Thus $X\in G_\otimes/{\sim}$, and since $X$ is on $L$, also $X\in G$.

      Now let $X\in G$. Since $\mathcal B$ is a basis, there is a sequence $B_1,\dots,B_k\in\mathcal B$ and a traversal sequence $\widetilde X$ such that $B_1\cdots B_k\in G_\otimes$, we can construct $\widetilde X$ be inserting self-loops into $B_1\cdots B_k$, and ${\pi_\sim}_\circ^*(\widetilde X)\leadsto X$.

      Since $\mathcal B$ is a basis, we have $a_i$ and $b_i$ such that ${\pi_\sim}_\circ^*(B_i)\leadsto[a_i\to b_i]$. By \autoref{lem:induced nfa char}, $D_\mathcal B$ accepts $X'=[a_1\to b_1,\dots,a_k\to b_k]$. We will show that $X$ can be constructed from $X'$ by inserting self-loops and performing transitive contractions.

      Consider the sequence of contractions realizing ${\pi_\sim}_\circ^*(\widetilde X)\leadsto X$. Since $X$ is on $L$, every location in ${\pi_\sim}_\circ^*(\widetilde X)$ not in $L$ must be contracted away, and thus is adjacent to the same location in the next or previous traversal. In particular, since $\mathcal B$ is a basis, all locations internal to each $B_i$ must be contracted away. Transitive contractions commute, so we may assume we perform these contractions first. Specifically: first, if there are extra self-loops inserted inside some $B_i$, contract them with either adjacent traversal. Now the sequence has the form $\bullet B_1\bullet\cdots\bullet B_k\bullet$, where each $\bullet$ consists of self-loops. We can now safely contract each $B_i$ to $[a_i\to b_i]$. Hence ${\pi_\sim}_\circ^*(\widetilde X)\leadsto X$ factors through ${\pi_\sim}_\circ^*(\widetilde X)\leadsto\bullet[a_i\to b_i]\bullet\cdots\bullet[a_k\to b_k]\bullet \leadsto X$, where each $\bullet$ consists of self-loops. Call this intermediate traversal sequence $Y$. Then we have shown that we can insert self-loops into $X'$ to obtain $Y$, and perform transitive contractions in $Y$ to obtain $X$, as desired.
    \end{proof}

    \begin{corollary}\label{cor:basis exact gizmo}
      If $\mathcal L(D_\mathcal B)$ is a gizmo, $\bigotimes_{i\in I}G_i/{\sim}|_L=\mathcal L(D_\mathcal B)$.
    \end{corollary}

    Finally, we have a lemma which will help with proving that a set of sequences is a basis.

    \begin{lemma}\label{lem:good preimage}
      Suppose $G$ is a gizmo, $\sim$ an equivalence relation on $\locs G$, and $L\subset\locs G/{\sim}$. Then for any $X\in G/{\sim}|_L$, there is a sequence $\widetilde X\in G$ with ${\pi_\sim}_\circ^*(\widetilde X)\leadsto X$, such that each segment of $\widetilde X$ which contracts to a single traversal in $X$ cannot be transitively contracted before applying $\pi_\sim$, meaning it contains no consecutive traversals of the form $[a\to b,b\to c]$.

      If, for some location $a\in\locs G$, we have $G[Y[a\to a]]=G[Y]$ for all $Y$, then we can additionally stipulate that each such segment of $\widetilde X$ which has length more than 1 does not contain $a\to a$.
    \end{lemma}

    \begin{proof}
      Begin with the minimum-length $\widetilde X\in G$ with ${\pi_\sim}_\circ^*(\widetilde X)\leadsto X$. Consider each segment of $\widetilde X$ which contracts to a single traversal separately. All locations in the segment except for the very first and last must be transitively contracted. Suppose a segment contains $[a\to b,b\to c]$, and let $\widetilde X'$ be the sequence with these traversals replace by $[a\to c]$. Since transitive contractions commute, we can assume the corresponding $[b]$ (after applying $\pi_\sim$) is contracted first. Then after this contraction the sequence is exactly ${\pi_\sim}_\circ^*(\widetilde X')$, so ${\pi_\sim}_\circ^*(\widetilde X')\leadsto X$. This violates our assumption that $\widetilde X$ has minimum length.

      Suppose $G[Y[a\to a]]=G[Y]$ for all $Y$, and a segment contains $[a\to a,b\to c]$ (or symmetrically $[c\to b,a\to a]$). Let $\widetilde X'$ be the sequence obtained by removing $a\to a$. Since all internal locations are contracted, we must have $a\sim b$. Assume this contraction happens first; the resulting portion of the sequence is $[[a]\to [c]]=[[b]\to [c]]$, so the resulting sequence is again ${\pi_\sim}_\circ^*(\widetilde X')$, and similarly we violate the minimum-length assumption.
    \end{proof}

    Our universality results will generally follow the following structure, to show that $S$ is universal for $\mathcal C$:
    \begin{enumerate}
      \item Show that every gizmo $G$ in $\mathcal C$ is recognized by an NFA $D$ with a particular property.
      \item Construct a simulation using $S$ based on $D$, using the particular property.
      \item Describe a basis $\mathcal B$ for the simulation, and show that $D_\mathcal B\cong D$.
      \item By \autoref{cor:basis exact gizmo}, the simulated gizmo is isomorphic to $G$.
    \end{enumerate}
    For clarity, we treat gizmo isomorphisms as equality, and in particular we do not distinguish between the locations of $G$ and the locations of the simulated gizmo, which are technically equivalence classes of the locations of the gizmos in the tensor product.

    One may wonder why we do not define gizmo classes in terms of finite automata in the first place, since we show automaton-based characterizations anyway on our way to proving universality results, and automaton-based definitions would more directly align with definitions in prior work on gadgets. Here are three reasons we prefer to use definitions which do not require automata when possible, all related to the fact that the objects we are actually interested in are the sets of legal traversal sequences, not the automata which recognize them:
    \begin{enumerate}
      \item It is often easier to prove closure under simulation, and especially under arbitrary simulation, for gizmo classes defined `internally'. Implication properties (\autoref{sec:imp prop}) are a superb example of this. However, this elegance comes at the cost of having to prove connections to NFAs to unify closure and universality results, and in some cases it is not hard to show that a class of NFAs is closed under the operations corresponding to simulation of the gizmos they recognize (e.g. \autoref{thm:reg finitely closed}).
      \item A gizmo is typically recognized by many different NFAs, not all of which will have the property in question; see for instance the discussion in \autoref{sec:determinization}. A significant part of the motivation for the definition of gizmos is to stop distinguishing between gadgets which behave identically but are described by different state machines. Definitions beginning `there exists an NFA such that' obscure the properties of the more fundamental set of legal sequences.
      \item To usefully apply automaton-based definitions to nonregular gizmos, we would need to allow the automata to have infinitely many states.
    \end{enumerate}

  \subsection{All gizmos}\label{sec:all universal}

    Our first universality result concerns \emph{all} regular prefix-closed gizmos. The `nice' NFAs for regular prefix-closed gizmos are simply those with no rejecting states.

    \begin{theorem}\label{thm:door universal all}
      The door gadget (\autoref{fig:door}) is universal for regular prefix-closed gizmos.
    \end{theorem}

    Recall that when we say the door gadget simulates something, we mean the two gizmos representing the states of the door gadget simulate it. A version of \autoref{thm:door universal all} is proved by Bosboom et al.\ \cite{planardoors}, and that proof can be adapted to gizmos. We will present a somewhat different proof, which follows the structure described in \autoref{sec:basis theory}.

    \begin{proof}
      We name the locations on the door $O$, $o$, $C$, $c$, $T$, and $t$ as in Bosboom et al.\ \cite{planardoors}: these stand for `open,' `close,' and `traverse,' corresponding to the green, red, and blue tunnels in \autoref{fig:door}. Capital letters represent entrances and lowercase letters represent exits. So the closed state is represented by the minimal prefix-closed gizmo containing $$((C\to c\mid O\to o)^*~O\to o~(O\to o\mid T\to t)^*)^*.$$

      Let $G$ be a nonempty regular prefix-closed gizmo.
      By \autoref{lem:all-accepting nfa}, $G$ is recognized by an NFA $D$ with only accepting states.

      Suppose $G$ has $n$ locations, and $D$ has $k$ states $s_1,\dots,s_k$, starting state $s_1$, and $m\leq k^2n^2$ transitions. Then we will simulate $G$ using $k+2m$ doors, labeled $i$ for each state $s_i$, and $(a\to b,i\to j)$ and $(a\to b,i\to j)'$ for each transition $a\to b:s_i\to s_j$. Door $1$ is open, and all others are closed. We use subscripts to indicate the copy of the door a location belongs to.

      Informally, door $i$ will be open exactly when the simulated version of $G$ is in state $i$. We will build a path for each transition $a\to b:s_i\to s_j$ that lets the agent enter at $a$, close door $i$, open door $j$, and exit at $b$, but only when the simulated $G$ was initially in state $i$.

      First, we identify $t_i\sim C_i$ for each $i$.

      For each transition $a\to b:s_i\to s_j$, we identify 
      \begin{align*}
        o_{(a\to b,i\to j)}&\sim T_i \\
        c_i&\sim T_{(a\to b,i\to j)} \\
        t_{(a\to b,i\to j)}&\sim C_{(a\to b,i\to j)} \\
        c_{(a\to b,i\to j)}&\sim O_{(a\to b,i\to j)'} \\
        o_{(a\to b,i\to j)'}&\sim O_j \\
        o_j&\sim T_{(a\to b,i\to j)'} \\
        t_{(a\to b,i\to j)'}&\sim C_{(a\to b,i\to j)'}.
      \end{align*}

      Next, for each location $a\in\locs G$, we identify all locations of the form $O_{(\cdot, a\to\cdot)}$ or $c_{(\cdot, \cdot\to a)'}$ into a single location which will correspond to $a$. We take the subgizmo on this locations, and claim that this gives an isomorphism to $G$.

      The portion of our simulation corresponding to a single transition is shown in \autoref{fig:sim:door -> all}. The two doors $(a\to b,i\to j)$ and $(a\to b,i\to j)'$ are used to prevent `leaking': the agent can only exit along the traverse and close tunnels of $(a\to b,i\to j)'$ if it crossed the same open tunnel, which requires using the traverse and close tunnels of $(a\to b,i\to j)$, so the agent must have entered on the open tunnel of $(a\to b,i\to j)$. This has the effect of `duplicating' the tunnels on doors $i$ and $j$, since each copy of this construction provides an independent way the agent can traverse those tunnels.

      \begin{figure}
        \centering
        \includegraphics{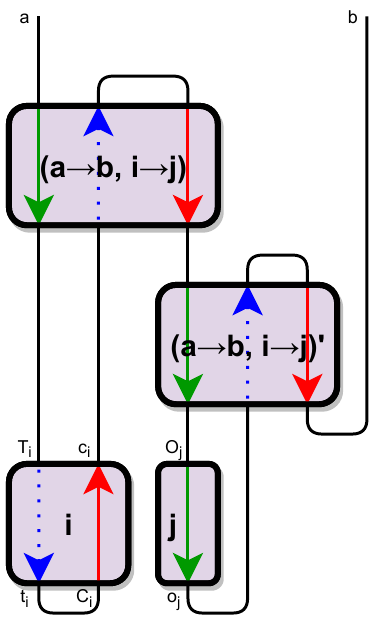}
        \caption{How to simulate an arbitrary regular prefix-closed gizmo using doors, showing the four doors involved in implementing a single transition $a\to b:s_i\to s_j$.}
        \label{fig:sim:door -> all}
      \end{figure}

      To show that this is a simulation of $G$, we will show that the simulated gizmo is recognized by the same NFA $D$, by giving a basis and proving that the induced NFA is isomorphic to $D$. Then \autoref{cor:basis exact gizmo} proves that our simulation is correct.
      Let $G_\otimes^i$ be the tensor product of the doors in our simulation with door $i$ open and all others closed, and let $G^i$ be the gizmo our simulation constructs when we make door $i$ open and all others closed. Then the alleged simulation of $G$ simulates $G^1$, and $G^i=G_\otimes^i/{\sim}$.

      By construction, the only nontrivial paths through the simulation have the form
      \begin{align*}
        a&\sim O_{(a\to b,i\to j)}\to o_{(a\to b,i\to j)}\sim T^i\to t^i \sim C_i\to c_i
        \sim T_{(a\to b,i\to j)}\to t_{(a\to b,i\to j)}\\&\sim C_{(a\to b,i\to j)}\to C_{(a\to b,i\to j)}\sim O_{(a\to b,i\to j)'}\to o_{(a\to b,i\to j)'}
        \sim O^j\to o^j\\&\sim T_{(a\to b,i\to j)'}\to t_{(a\to b,i\to j)'}\sim C_{(a\to b,i\to j)'}\to c_{(a\to b,i\to j)'}\sim b
      \end{align*}
      for some transition $a\to b:s_i\to s_j$. This is the obvious path through \autoref{fig:sim:door -> all}. We call such a path a \emph{transition path} and denote it by $B_{i\to j}^{a\to b}$. Specifically, $B_{i\to j}^{a\to b}$ is the sequence of traversals (but not $\sim$ relations) above, which is a traversal sequence on $\locs G_\otimes$. Take $\mathcal B$ to be the set containing $B_{i\to j}^{a\to b}$ for each transition $a\to b:s_i\to s_j$. We will show that $\mathcal B$ is a basis, and then than $D_\mathcal B\cong D$. For a transition $a\to b:s_i\to s_j$, clearly $G_\otimes^i[B_{i\to j}^{a\to b}]=G_\otimes^j$, so the reachable internal states are the $G_\otimes^i$ and possibly the empty gizmo.

      The second and third properties of a basis are immediate from our definition of $B_{i\to j}^{a\to b}$. To prove the first property, let $X\in G^1$. Then there is a $\widetilde X\in G_\otimes^1$ with ${\pi_\sim}_\circ^*(\widetilde X)\leadsto X$. Self-loops never affect the traversability of the door, so the sequence $\widetilde X'$ obtained by removing all self-loops from $X$ is also in $G_\otimes^1$.

      We claim that if for any $i$ and any $Y\in G_\otimes^i$, if ${\pi_\sim}_\circ^*(Y)\leadsto Z\in G^i$ and $Y$ contains no self-loops, then $Y$ is a concatenation of transition paths. To prove this carefully, we consider the first nine traversals in $Y=[a_1\to b_1,\dots,a_9\to b_9]Y'$, show that they are a transition path, and induct on $Y'$. Since ${\pi_\sim}_\circ^*(Y)\leadsto Z\in G^i$, the equivalence class of the first entrance $[a_1]$ is a location of $G$, so $a_1$ has one of the forms $O_{(\cdot, a\to\cdot)}$ or $c_{(\cdot, \cdot\to a)'}$. Only the former starts a non-self-loop traversal, so $a_1\to b_1$ is the open tunnel on door $(i', a\to b)$ for some $i'$ and $b$. Then $b_1$ must be contracted, so $a_2=b_1$. The only location related to $a_2$ by $\sim$ which starts a non-self-loop traversal is $T_{i'}$, so $a_2\to b_2$ is the traverse tunnel on door $i'$. Moreover, this traversal is only legal if door $i'$ is open, so $i'=i$. Continuing in this fashion, $a_3\to b_3$ is the close tunnel on door $i$, and $a_4\to b_4$ must be the traverse tunnel on some door $(i,\dot\to\dot)$, but the only open one is $(a\to b,i\to j)$ which we just opened. The remaining five traversals are similar, and must complete the transition path $B_{i\to j}^{a\to b}$. Now the equivalence class of $b_9$ is a location of $G$, so we cannot argue that $b_9$ must be contracted. But we have shown that the first nine traversals of $Y$ are a transition path $B_{i\to j}^{a\to b}$, and after traversing them the state is $G_\otimes^i[B_{i\to j}^{a\to b}]=G_\otimes^j$, so by induction $Y$ consists entirely of transition paths.

      In particular, $\widetilde X'$ consists entirely of transition paths. So we can write it as $\widetilde X'=B_1\dots B_k\in G_\otimes^1$ for $B_i\in\mathcal B$. By the definition of $\widetilde X'$, we can construct $\widetilde X$ by inserting self-loops into $B_1\dots B_k$. Thus $B_i$ and $\widetilde X$ are a witness to the first property of a basis.

      Now we show that $D_\mathcal B\cong D$. The (nonempty) states of $D_\mathcal B$ are $G_\otimes^i$, which corresponds to state $s_i$ of $D$. There is a transition $a\to b:G_\otimes^i\to G_\otimes^j$ exactly when there is a $B\in\mathcal B$ with $G_\otimes^i[B]=G_\otimes^j$ and ${\pi_\sim}_\circ^*(B)\leadsto[a\to b]$, but then $B$ must be $B_{i\to j}^{a\to b}$. So such a $B$ exists if and only if we built a path for it in the simulation, which we did for exactly the transitions $a\to b:s_i\to s_j$ in $D$. Since $[~]$ is legal in both the open and closed door, $[~]\in G_\otimes^i$, so every state of $D_\mathcal B$ is accepting; this is also true of $D$ by assumption.
    \end{proof}

    \begin{corollary}\label{cor:other universal all}
      The mismatched dicrumblers (\autoref{fig:mismatched dicrumblers}) and the self-closing door (\autoref{fig:self-closing door}) are each universal for regular prefix-closed gizmos.
    \end{corollary}

    \begin{proof}
      This follows from \autoref{thm:door universal all} using \autoref{lem:sim preserves universality}, since Bosboom et al.\ \cite{planardoors} showed that each of these gadgets can simulate the door.
    \end{proof}

  \subsection{Reversible gizmos}\label{sec:reversible universal}

    We now move on to reversible gizmos,
    which as we saw in \autoref{thm:reversible gizmo xyyyz xxy}
    can be defined either in terms of reversible NFAs or in terms of implication properties.
    For universality, we will work with NFAs:
    we can show how to build any reversible NFA out of 2-toggles.

    \begin{theorem}\label{thm:2-toggle universal reversible}
      The 2-toggle (\autoref{fig:2-toggle}) is universal for regular reversible prefix-closed gizmos.
    \end{theorem}

    \begin{proof}
      We call the states of the 2-toggle `left' and `right' indicating the direction each tunnel can currently be traversed. We label the locations $L$, $\ell$, $R$, and $r$, where the letter indicates the side at the capitalization indicates the tunnel. In particular, in the left state $R\to L$ and $r\to\ell$ are traversable, and in the right state $L\to R$ and $\ell\to r$ are. The 1-toggle is the subgizmo of the 2-toggle on $\{L,R\}$, so we can use 1-toggles in our simulation.

      Let $G$ be a reversible regular prefix-closed gizmo.
      Let $D$ be a reversible NFA with unique starting state $s_0$ that recognizes $G$.
      For a state $s$ of $D$, let $G_\otimes^s$ be the tensor product of:
      \begin{itemize}
        \item For each state $s$ of $D$, a 1-toggle labeled $s$.
        \item For each transition $a\to b:s\to s'$ of $D$, a 2-toggle labeled $(a\to b,s\to s')$.
      \end{itemize}

      Each 1-toggle is the left state except for the one labeled $s$, and every 2-toggle is the left state.

      The 1-toggles will encode the state of $D$ by having exactly one in the right state. The 2-toggles will prevent leaking when walking through the simulation. A pair of inverse transitions $a\leftrightarrow b:s\leftrightarrow s'$ is implemented together using both corresponding 2-toggles. For the trivial pair $a\leftrightarrow a:s\leftrightarrow s$, there is only one corresponding 2-toggle, so the construction will look different but our description is the same; the corresponding path through $G_\otimes$ will transitively contract to a self-loop.

      \begin{figure}
        \centering
        \includegraphics{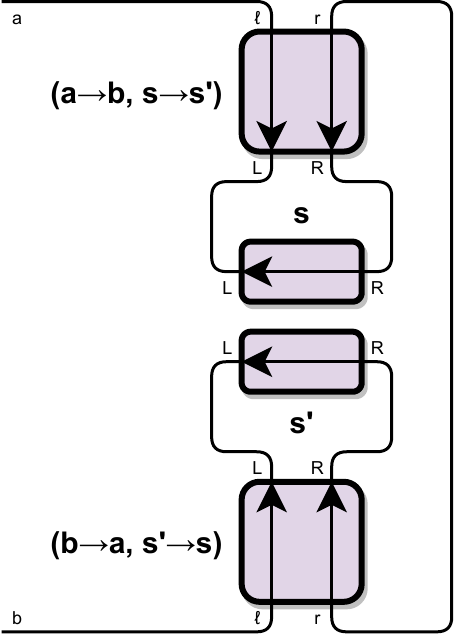}
        \caption{Our simulation of an arbitrary regular reversible prefix-closed gizmo using 2-toggles, showing the component involved in the transitions $a\leftrightarrow b:s\leftrightarrow s'$.}
        \label{fig:sim:2-toggle -> reversible}
      \end{figure}

      Now we connect locations as shown in \autoref{fig:sim:2-toggle -> reversible}. More specifically, for each transition $a\to b:s\to s'$, we relate:
      \begin{itemize}
        \item $L_{(a\to b,s\to s')}\sim L_s$
        \item $R_{(a\to b,s\to s')}\sim R_s$
        \item $r_{(a\to b,s\to s')}\sim r_{(b\to a,s'\to s)}$.
      \end{itemize}

      Finally, for each location $a$ on $G$, we merge all locations of the form $\ell_{(a\to\cdot,\cdot\to\cdot)}$ into a single location which corresponds $a$. Let $G^s$ be the subgizmo on $G_\otimes^s$ on these locations. We will show that $G^{s_0}\cong G$.

      The obvious path from $a$ to $b$ in \autoref{fig:sim:2-toggle -> reversible} corresponds to the transition $a\to b:s\to s'$. Let $B_{s\to s'}^{a\to b}$ be this traversal sequence on $G_\otimes^{s_0}$. To prove correctness, we must show that the set of these paths $\mathcal B$ is a basis:

      \begin{enumerate}
        \item Consider a sequence $X\in G^{s_0}$, and use the $\widetilde X\in G_\otimes^{s_0}$ provided by \autoref{lem:good preimage}. Consider a segment of $\widetilde X$ which contracts to a single traversal in $X$. Unless the segment is a single self-loop traversal, it contains no self-loops or contractible locations. The segment must begin and end at location $\ell$ on some 2-toggle. If it starts at $\ell_{(a\to b,s\to s')}$, the first traversal must be $\ell_{(a\to b,s\to s')}\to L_{(a\to b,s\to s')}$, and continuing the first six traversals must be $B_{s\to s'}^{a\to b}$. By induction, the segment is either a single self-loop or the concatenation of basis elements.
        \item We have ${\pi_\sim}_\circ^*(B_{s\to s'}^{a\to b})\leadsto[a\to b]$.
        \item The locations in the subgizmo are $\ell$ on some 2-toggle, and none of these is an internal location in $B_{s\to s'}^{a\to b}$.
      \end{enumerate}

      Now all that remains is showing that $D_\mathcal B$ is isomorphic to $D$. 
      For each transition $a\to b:s\to s'$ in $D$, we have $G_\otimes^s[B_{s\to s'}^{a\to b}]=G_\otimes^{s'}$, since the path traverses both relevant 1-toggles and resets every 2-toggle it uses. The sequence $B_{s\to s'}^{a\to b}$ is only legal when the $s$ 1-toggle is in the right state, which occurs only in $G_\otimes^s$. So the nonempty reachable internal states (starting from $G_\otimes^{s_0}$) are $G_\otimes^s$, and $D$ and $D_\mathcal B$ are isomorphic under the bijection $s\mapsto G_\otimes^s$.
    \end{proof}

    \begin{corollary}\label{cor:tripwire-lock universal reversible}
      The tripwire-lock (\autoref{fig:tripwire-lock}) is universal for (regular) reversible prefix-closed gizmos.
    \end{corollary}

    \begin{proof}
      As shown by Demaine et al.\ \cite{2statereversible} (and our example in \autoref{fig:sim:tripwire-lock -> 2-toggle}), the tripwire-lock simulates the 2-toggle.
    \end{proof}

  \subsection{Balanced reversible gizmos}
    We now consider gizmos that are both balanced and reversible.
    Ultimately we will prove that the locking 2-toggle (\autoref{fig:locking 2-toggle})
    is universal for such gizmos.
    The locking 2-toggle was introduced by Demaine, Hendrickson, and Lynch \cite{revdetdag},
    who proved that every interacting-tunnels reversible deterministic gadget simulates it.
    It follows that every such gadget
    can simulate every balanced reversible gizmo.

    Let $G$ be a balanced gizmo with a location $a$.
    There are constants $k,\ell\geq 0$ such that for every $X\in G$,
    we have $-\ell \leq \deficit_a X \leq k$:%
    \footnote{
      Recall from \autoref{def:balanced} that $\deficit_aX$ is the deficit
      at $a$ in $X$.
    }
    we can, on net, enter $a$ at most $k$ times, or exit $a$ at most $\ell$ times.
    To illustrate how our simulation will handle such a location,
    we define the \emph{$k,\ell$-tunnel}.
    This is the balanced reversible gizmo with two locations which
    can be traversed left to right up to $k$ times or right to left up to $\ell$ times.
    Note that traversing the $k,\ell$-tunnel left to right results in
    the $(k-1),(\ell+1)$-tunnel.

\begin{figure}
      \centering
      \includegraphics{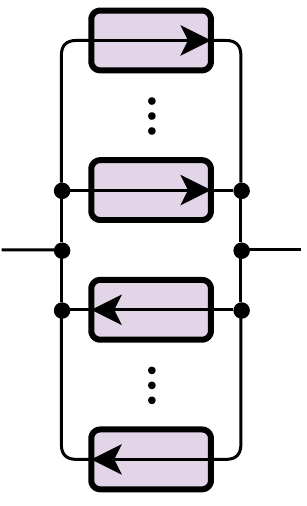}
      \caption{
        Simulating a $k,\ell$-tunnel with 1-toggles: $k$ pointing right
        and $\ell$ pointing left.
    }
      \label{fig:kl}
    \end{figure}

    The 1-toggle simulates the $k,\ell$-tunnel:
    place $k$ 1-toggles pointing right and $\ell$ pointing left, all connected in parallel,
    as show in \autoref{fig:kl}.
    Note that the $1,0$-tunnel is precisely a 1-toggle pointing right.

    Before we simulate an arbitrary balanced reversible gizmo,
    we will simulate some specific useful ones.

    \begin{lemma}\label{lem:l2t -> lockable}
      The locking 2-toggle simulates the lockable toggle (\autoref{fig:lockable toggle}).
    \end{lemma}

    \begin{proof}
      This simulation is from Demaine, Hendrickson, and Lynch \cite{revdetdag},
      who were concerned with planarity and called a particular planar embedding
      of our lockable toggle
      the `A/BA crossover'.
      The simulation is shown in \autoref{fig:l2t -> lockable}.

      \begin{figure}
        \centering
        \includegraphics{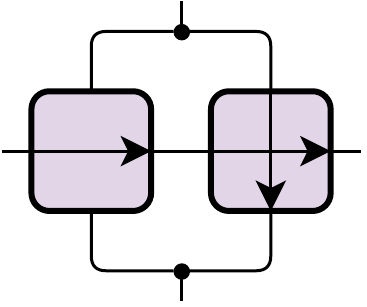}
        \caption{
          Simulating a lockable toggle with
          two locking 2-toggles \cite{revdetdag}.
          The horizontal tunnel is the 1-toggle that can be locked.
          When the agent traverses from top to bottom,
          it takes whichever path is available, making the horizontal
          tunnel unusable.
        }
        \label{fig:l2t -> lockable}
      \end{figure}
    \end{proof}

    The \emph{lockable $k,\ell$-tunnel} is a gadget with two tunnels.
    One is a $k,\ell$-tunnel, and the other is a 1-toggle that locks it:
    the $k,\ell$-tunnel is only traversable when the 1-toggle is in a particular orientation.
    In particular, the lockable $1,0$-tunnel is the lockable toggle.

    \begin{lemma}\label{lem:lockable kl}
      The lockable toggle simulates the lockable $k,\ell$-tunnel for any $k$ and $\ell$.
    \end{lemma}

    \begin{proof}
      The simulation is shown in \autoref{fig:lockable kl},
      and amounts to the construction in \autoref{fig:kl} with the addition of the locking
      tunnels connected in series.

      \begin{figure}
        \centering
        \includegraphics{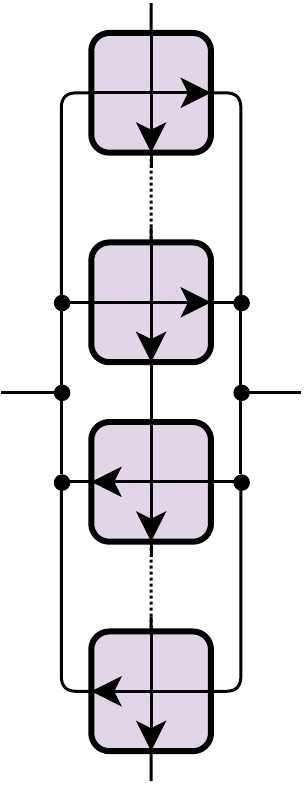}
        \caption{
          Simulating a lockable $k,\ell$-tunnel with lockable toggles.
          In each component gizmo, the horizontal tunnel is the 1-toggle
          that can be locked.
          There are $k$ of them pointing right and $\ell$ of them
          pointing left, as in \autoref{fig:kl}.
          If the agent traverses from top to bottom, they all become locked.
        }
        \label{fig:lockable kl}
      \end{figure}
    \end{proof}

\begin{figure}
      \centering
      \includegraphics{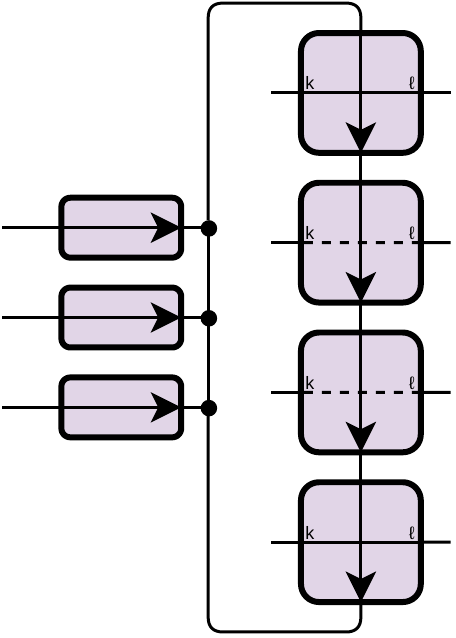}
      \caption{
        An example of a simulation of a flag.
        The gizmos on the left are 1-toggles, and those on the right
        are lockable $k,\ell$-tunnels for potentially different
        $k$ and $\ell$.
        This flag has three writing entrances on the left,
        and four checking tunnels, two of each sign.
        To change the state of the flag, the agent enters across a 1-toggle,
        goes around the loop
        to lock or unlock each checking tunnel,,
        and must exit at the same 1-toggle.
      }
      \label{fig:flag}
    \end{figure}

    The key idea in our universality proof is a type of gizmo that stores a single bit,
    and allows certain traversals conditional on the bit.
    We call this a \emph{flag}, and a simulation of one is shown in \autoref{fig:flag}.

    More precisely, a flag has some number of \emph{writing entrances}
    and some number of \emph{checking tunnels}, which can be \emph{positive}
    or \emph{negative}, and behave like $k,\ell$-tunnels.
    The flag allows precisely the following nontrivial traversals:
    \begin{itemize}
      \item The agent can arrive at any writing entrance,
        toggle the stored bit, and leave at the same entrance.
      \item If the stored bit is true,
        a positive checking tunnel can be freely used.
      \item If the stored bit is false,
        a negative checking tunnel can be freely used.
    \end{itemize}
    Note that a flag can contain checking tunnels of both sign.
    In our simulation for universality,
    the checking tunnels that represent entrances will be $k,\ell$-tunnels
    with $k$ and $\ell$ large enough to support the simulated entrance;
    all other checking tunnels will simply be 1-toggles (or $1,0$-tunnels).%
    \footnote{
      For these checking tunnels,
      we could even use locking 2-toggles instead of lockable toggles,
      because whenever they're used, the agent crosses them in both directions
      in quick succession.
    }

    \begin{lemma}
      The locking 2-toggle simulates every flag.
    \end{lemma}

    \begin{proof}
      It is straightforward to generalize the simulation in \autoref{fig:flag}.
      This simulation uses 1-toggles and lockable $k,\ell$-tunnels,
      which the locking 2-toggle simulates
      (\autoref{lem:l2t -> lockable} and \ref{lem:lockable kl}).
    \end{proof}

    \begin{theorem}
      Flags collectively simulate every regular balanced reversible prefix-closed gizmo.
    \end{theorem}

    \begin{proof}
      Let $G$ be a regular balanced reversible prefix-closed gizmo,
      and let $D$ be a reversible NFA that recognizes $G$.
      Most of the work will be in simulating an intermediate gizmo $G'$.
      We first formally describe $G'$ as a state machine; the reason
      for this choice of gizmo will become clear as we construct our simulation.

      The locations of $G'$ are
      \begin{itemize}
        \item for each location $a$ of $G$, two locations $a$ and $a'$;
        \item for each pair of inverse transitions $T$ of $D$
          of the form $a\leftrightarrow b:s\leftrightarrow t$, a location $T$.
      \end{itemize}
      The agent will enter and exit the simulation by traversing
      $a\to a'$ and $a'\to a$, respectively,
      and will perform a self-loop $T\to T$ in order to apply either transition.

      The states of (an NFA for) $G'$ are described by
      \begin{itemize}
        \item a bit for each state of $D$,
        \item a bit for each location of $G$,
        \item a bit for each pair of inverse transitions of $D$,
        \item for each location $a$ of $G$ with bounds $k_a$ and $\ell_a$,
          a number $-\ell_a \leq n_a \leq k_a$.
      \end{itemize}
      Each bit will be represented by a flag, and the numbers will
      describe the states of lockable $k,\ell$-tunnels at entrances.
      If a flag bit is true, we will say that the state `has' that object,
      and we will describe transitions in terms of `producing' and `consuming'
      objects, meaning toggling the corresponding bit from false to true
      or vice-versa.
      When we use $G'$ to simulate $G$, only a few flags will be true at a time:
      the current state of the simulated gadget, and any flags involved
      in a transition currently underway.

      The nontrivial transitions of $G'$ are
      \begin{itemize}
        \item for each location $a$ of $G$,
          and each state that lacks $a$ and has $n_a<k_a$,
          a transition $a\to a'$ that produces $a$ and increments $n_a$;
        \item for each location $a$ of $G$,
          and each state that has $a$ and has $n_a>-\ell_a$,
          a transition $a'\to a$ that consumes $a$ and decrements $n_a$;
        \item for each pair of inverse transitions
          $T = a\leftrightarrow b:s\leftrightarrow t$ of $D$,
          \begin{itemize}
            \item if $a\neq b$ and $s\neq t$,
              from every possible state,
              a transition $T\to T$ that consumes $a$ and $s$
              and produces $b$ and $t$, and vice-versa,
            \item if $a=b$ and $s\neq t$,
              from every possible state that has $a$,
              a transition $T\to T$ that consumes $s$
              and produces $t$, and vice-versa,
            \item if $a\neq b$ and $s=t$,
              from every possible state that has $s$,
              a transition $T\to T$ that consumes $a$
              and produces $b$, and vice-versa.
          \end{itemize}
      \end{itemize}
      This $G'$ is reversible: there first two types of transitions are inverses
      of each other,
      and the others come in pairs.
      It's also balanced: the only traversals using $T$ are self-loops,
      and $a\to a'$ behaves like a $k_a,\ell_a$-tunnel.

      We now describe how to simulate $G'$ using flags.
      We use one flag for each bit in the state of $G'$:
      each state, location, and pair of transitions in $G$.
      Each flag will have as many writing entrances and
      checking tunnels as necessary for the construction.
      We must implement each transition of $G'$.

      For the $a\leftrightarrow a'$ transitions,
      we use one writing entrance
      and one checking tunnel of each sign
      from $a$'s flag, as shown in \autoref{fig:flag entrance}.
      The checking tunnels are $k_a,\ell_a$-tunnels.
      If the current state lacks $a$,
      the agent is able to enter on the left,
      go to the writing entrance to produce $a$,
      and then exit on the right.
      This increments $n_a$.
      The reverse transition is the time-reverse of this,
      because we are working with reversible gizmos.

      \begin{figure}
        \centering
        \includegraphics{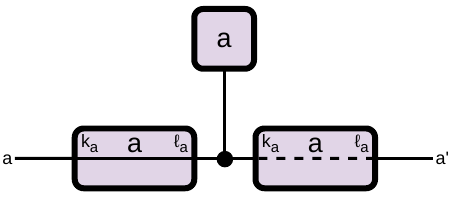}
        \caption{
          The component of our simulation of $G'$ that implements
          the $a\leftrightarrow a'$ transitions.
          All three boxes are part of the same flag, namely the flag
          for $a$.
          The bottom two boxes are checking tunnels; the left one is negative
          (and thus unlocked in the state shown, which has $a$ false)
          and the right one is positive.
          The top box is a writing entrance.
        }
        \label{fig:flag entrance}
      \end{figure}

      For transitions corresponding to transitions of $D$,
      we use the construction in \autoref{fig:flag transition}.
      The intended usage, to perform the transition
      $a\to b:s\to t$, is as follows:
      \begin{enumerate}
        \item The agent enters at location $T$ on the left,
          and proceeds across the top path.
        \item The agent sets $T$ to true, indicating that this transition is underway,
          and then returns across the top path.
        \item The checking tunnel on the entrance prevents the agent from exiting,
          but they can now crossing the bottom checking tunnel.
        \item The agent toggles the value of $a$, $b$, $s$, and $t$,
          and goes back across the bottom checking tunnel.
        \item Now the lower path is traversable, so the agent crosses it,
          unsets $T$, and returns across the lower path.
        \item Finally the agent crosses the first checking tunnel and exits
          the construction.
      \end{enumerate}
      If $a=b$ or $s=t$, we omit the corresponding writing entrances
      and negative checking tunnels, keeping the positive checking tunnels.

      \begin{figure}
        \centering
        \includegraphics{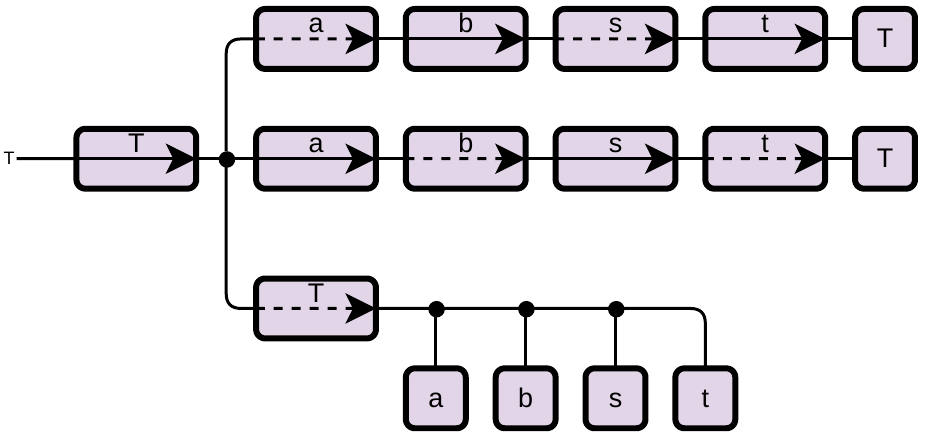}
        \caption{
          The component of our simulation of $G'$ that implements
          the $T\leftrightarrow T$ transitions.
          Each arrow is a checking tunnel for the indicated flag,
          and each square is a writing entrance for the indicated flag.
          The state shown has all flags currently false:
          the dashed arrows are positive checking tunnels,
          and so are locked,
          while the solid arrows are negative checking tunnels.
          These checking tunnels are $1,0$-tunnels (1-toggles).
        }
        \label{fig:flag transition}
      \end{figure}

      To confirm the correctness of our simulation of $G'$,
      we will show that the traversal sequences described above form a basis.
      They clearly satisfy conditions (2) and (3) of \autoref{def:basis}.
      Once we check condition (1), the induced NFA matches
      (the reachable portion of) our definition of $G'$, so the simulation is correct.

      To verify condition (1), let $X$ be a traversal sequence the simulation allows.
      Let $\widetilde X$ be a legal traversal sequence on the tensor product of the flags
      in the simulation with $\pi_{\sim_circ}^*(\widetilde X)\leadsto X$.
      Partition $\widetilde X=Y_1\dots Y_n$ into sections that contract to a single traversal
      in $X$.
      Our strategy is to replace each $Y_i$ with some basis element or self-loop
      $Z_i$ that changes the states of internal gadgets in exactly the same way
      and contracts to the same traversal.

      We consider several cases for the traversal that $Y_i$ contracts to.
      Because most locations are disconnected (and only interact by sharing flags),
      there are few possible such traversals.
      In particular, the only non-self-loop traversals $X$ can have
      are $a\leftrightarrow a'$.

      \paragraph{$a\to a'$:}
      The only flag that can be modified is $a$.
      To enter at $a$, this flag must be false,
      and to exit at $a'$, this flag must be true.
      In particular, performing $Y_i$ must produce $a$.
      The only other relevant piece of state is $n_a$.
      While performing $Y_i$, the agent net enters $a$ and exits $a'$ once,
      so $n_a$ is incremented.
      Let $Z_i$ be the intended path $a\to a'$ described above.
      Then if $Y_i$ is legal from some state, so is $Z_i$,
      and it changes the state of the component gizmos in exactly the same way.

      \paragraph{$a\to a$:}
      We claim such a $Y_i$ can't change the configuration of the simulation,
      and thus we take use the self-loop $Z_i=[a\to a]$.
      If the agent crosses the tunnel at $a$,
      the flag $a$ must be initially false.
      But in this case, the agent must end by traversing the same tunnel
      the other way, leaving $a$ false.
      Such a path can't change $n_a$ because the net number of entrances at $a$ is zero.

      \paragraph{$a'\to a'$:}
      This case is similar to $a\to a$; we use $Z_i=[a'\to a']$.

      \paragraph{$T\to T$:}
      We consider the case where $a\neq b$ and $s\neq t$;
      the other cases are similar.
      In order to enter at all, the flag $T$ must initially be false.
      When the agent leaves, $T$ must again be false.
      The only other relevant flags are $a$, $b$, $s$, and $t$.
      To modify any of them, the agent must first set $T$ to true.
      In particular, if $T$ is never modified while performing $Y_i$,
      then $Y_i$ doesn't change the configuration of the simulation
      and can be replaced by the self-loop $Z_i=[T\to T]$.

      If $T$ is modified, it is initially false.
      Consider the moment it first becomes true.
      The agent has reached one of the two writing entrances for $T$,
      which implies either $a$ and $s$ are true and $b$ and $t$ are false,
      or the opposite.
      That is, there are only two possible initial configurations for these four
      flags.
      Similarly, or by reversibility, we can say the same about
      the moment $T$ last changes from true to false, and thus
      there are the same two possible final configurations.
      Thus the overall change in state from performing $Y_i$
      is from one of these configurations to one of these configurations.
      If it starts and ends in the same configuration,
      we again take the self-loop $Z_i=[T\to T]$.
      If the start and end configurations are different,
      the intended path $T\to T$ described above changes the configuration
      in the same way, so we use it for $Z_i$.

      In conclusion, $Z=Z_1\dots Z_n$ is a legal sequence,
      $Z$ consists of basis elements and self-loops,
      and $\pi_{\sim_\circ}^*(Z)\leadsto X$.
      This confirms condition (1), so we have a basis,
      and thus the simulation is correct.

      Finally, we must use $G'$ to simulate $G$.
      Simply connect all locations of the form $a'$ or $T$,
      and restrict to locations of the form $a$.
      See \autoref{fig:flag final} for a demonstration.
      The initial configuration has the initial state of $G$
      and no other flags,
      and each $n_a=0$.

      \begin{figure}
        \centering
        \includegraphics[width=\linewidth]{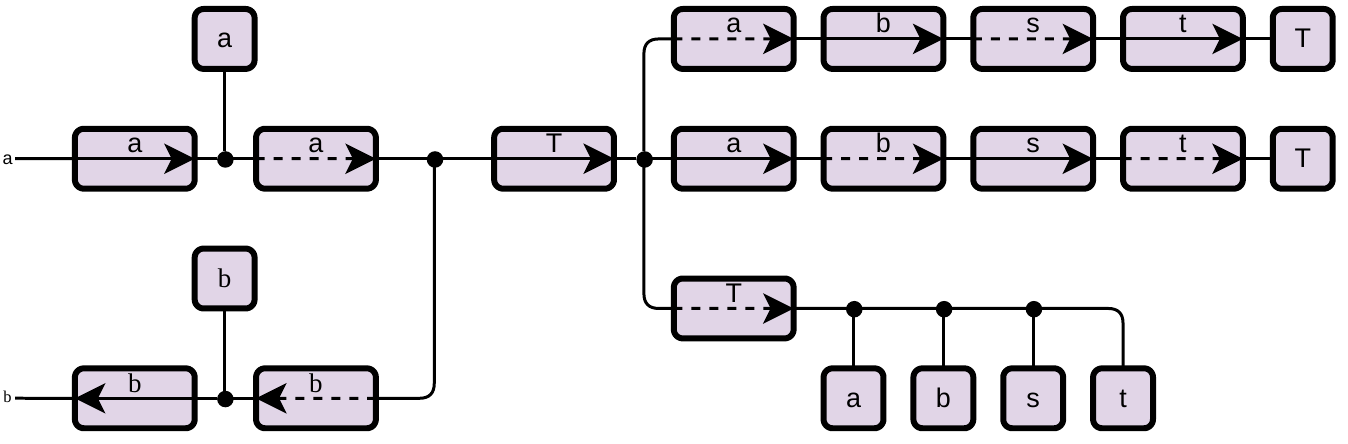}
        \caption{
          An example of our full simulation of $G$ using flags,
          where $G$ is the 1-toggle (\autoref{fig:1-toggle}).
          This $G$ has two locations $a$ and $b$,
          two states $s$ and $t$,
          and one pair of transitions $T=a\leftrightarrow b:s\leftrightarrow t$.
          The initial state is $s$.
          We have $k_a=\ell_b=1$ and $\ell_a=k_b=0$.
          For more complicated $G$, there would be more location
          and transition components all connected to the central dot.
        }
        \label{fig:flag final}
      \end{figure}

      We can observe some invariants of the ways
      traversals in $G'$ can change the state.
      Every reachable state has exactly one state flag.
      If the agent is currently inside the simulation
      (having traversed some $a\to a'$),
      there is exactly one location flag,
      and otherwise there are none.
      The transition flags are never true---they're only used
      internally by $G'$.

      The obvious path through the simulation of $G$ that
      implements a transition $T=a\to b:s\to t$
      is $[a\to a',T\to T,b'\to b]$.
      We claim such paths form a basis.
      As usual, conditions (2) and (3) are immediate,
      and the hard part is checking condition (1).

      Let $X$ be legal in the simulated gizmo $G'/\sim|_{\locs G}$, and consider
      a shortest legal $\widetilde X\in G'$
      with $\pi_{\sim_\circ}^*(\widetilde X)\leadsto X$.
      Consider a corresponding path through the state machine recognizing $G'$.
      Because $\widetilde X$ is as short as possible,
      every traversal of the form $T\to T$ will change the state.
      In addition,
      $\widetilde X$ has no self-loops on $a'$,
      and (by \autoref{lem:good preimage})
      does not backtrack inside a segment that contracts to a single traversal of $X$.

      It follows that $\widetilde X$ has a very particular structure.
      Each segment $\widetilde X_j$ that contracts to a single traversal of $X$
      is of the form either $[a\to a]$ or
      $[a\to a',T_1\to T_1,\dots,T_k\to T_k,b'\to b]$.
      In the former case, we need not change the self-loop, so let $Y_j=\widetilde X_j$.
      In the latter case, say $T_i$ is the transition $a_i\to b_i:s_i\to t_i$
      (in the direction that is used by the path through the state machine).
      For this sequence to be legal from a reachable state,
      we must have $a=a_1$, $b_i=a_{i+1}$, $t_i=s_{i+1}$, and $b=b_k$.
      Now replace this sequence with
      $$Y_j=[a_1\to a_1',T_1\to T_1,b_1'\to b_1,\dots,a_k\to a_k',T_k\to T_k,b_k'\to b_k].$$
      The point of this is that $Y_j$ consists of basis elements.
      Notice that, because $b_i=a_{i+1}$,
      we have $\pi_{\sim_\circ}^*(Y_j)\leadsto\pi_{\sim_\circ}^*(\widetilde X_j)$.

      Finally, $\pi_{\sim_\circ}^*(Y)\leadsto \pi_{\sim_\circ}^*(\widetilde X)\leadsto X$,
      and $Y=Y_1\dots Y_n$ is a concatenation of basis elements and self-loops.
      The subsequence of basis elements is legal because it changes the state
      in the same way as $\widetilde X$, except that sometimes it consumes
      and then immediately produces $b_i$.
      This confirms (1), so the paths $[a\to a',T\to T,b'\to b]$ form a basis.

      By design, the induced NFA is almost exactly the NFA $D$ that we began with.
      The only difference is that it also tracks each $n_a$, since that's
      part of the state of $G'$.
      But this has no effect on the reachable portion: because $G$ is balanced,
      the value of $n_a$ is determined by the current state,
      and never leaves the range $[k_a,\ell_a]$.
      In particular, the induced NFA recognizes the same language as $D$,
      and thus the simulated gizmo is $G$.
    \end{proof}

    \begin{corollary}\label{cor:universal balanced}
      The lockable toggle and the locking 2-toggle are each
      universal for regular balanced reversible prefix-closed gizmos.
    \end{corollary}

  \subsection{Strictly bounded gizmos}
    Next we consider bounded gizmos, which have a reasonably simple characterization in terms of NFAs.

    \begin{lemma}\label{lem:strictly bounded char}
      Every nonempty strictly bounded gizmo with finitely many locations is recognized by an NFA which has no cycles, other than those consisting entirely of transitions corresponding to self-loops of the form $a\to a:s\to s$. In particular, every strictly bounded gizmo with finitely many locations is regular.
    \end{lemma}

    We call such an NFA \emph{acyclic}. Other than the self-loops, the underlying directed graph is a DAG; this is the source of the name for DAG gadgets \cite{revdetdag,jaysonthesis} corresponding to our strictly bounded gizmos. Because gizmos are closed under insertion of self-loops, every NFA recognizing a nontrivial strictly bounded gizmo will have these trivial cycles.

    \begin{proof}
      Suppose $G$ is nonempty, strictly bounded by $n$ and has finitely many locations. We first show that $G$ is regular by constructing a NFA $D$ recognizing it, and then show $D$ is acyclic.

      We define $D$ in such a way that it could have infinitely many states,
      but then show that since $G$ is strictly bounded, $D$ is finite. We
      define $D$ as in \autoref{lem:myhill-nerode}:
      the states of $D$ are the nonempty gizmos
      $G[X]$, the starting state is $G$ and $G'$ accepts if $[~]\in
      G'$ (we need $G$ to be nonempty so that we have a state). There is
      a transition $t:G'\to X[t]$ for each $X$ and $t$. Clearly $D$
      recognizes $G$. We say a transition in $D$ of the form $a\to a:s\to s$ is
      \emph{trivial}.

      Suppose for contradiction that $D$ has infinitely many states. Consider the directed graph whose edges are the nontrivial transitions of $D$. Since $G$ has finite locations, each vertex has boundedly many outgoing edges. Then by K\"onig's lemma, since every vertex is reachable from $G$, there is an infinite path starting at $G$. Let $X=[t_1,t_2,\dots]$ be the infinite sequence of traversals which make $D$ follow this path, and let $X_i=[t_1,\dots,t_i]$ be the prefix of length $i$. Since the states of $D$ are nonempty, for each $i$ there is a $Y_i$ with $X_iY_i\in G$, so $X_i$ contains at most $n$ non-self-loop traversals. Then $X$ also contains at most $n$ non-self-loop traversals.

      Let $t_m$ be the last non-self-loop traversal in $X$, which exists since there are at most $n$ of them. For $i\geq m$, $t_{i+1}$ is a self-loop. Since the graph used to find an infinite path has only nontrivial transitions, $t_{i+1}$ must correspond to a state-changing transition: $G[X_i]\neq G[X_{i+1}]$ for $i\geq m$. Since gizmos are closed under self-loops, moreover $G[X_i]\subsetneq G[X_{i+1}]$. Let $Y_i\in G[X_{i+1}]\setminus G[X_i]$ for each $i$. Since $Y_i$ has at most $n$ non-self-loop traversals, there must be infinitely many with the same number of non-self-loop traversals. Call their indices $i_1,i_2,\dots$.

      By Higman's lemma \cite{higman}, there are some $j<k$ such that $Y_{i_j}$ is a subsequence of $Y_{i_k}$. Since $Y_{i_j}$ and $Y_{i_k}$ have the same number of non-self-loop traversals, we can construct $Y_{i_k}$ by inserting self-loops into $Y_{i_j}$. So $Y_{i_k}\in G[X_{i_j+1}]$. But since $G[X_i]\subset G[X_{i+1}]$ for all $i\geq m$ and $i<i_j+1\leq i_k$, also $Y_{i_k}\in G[X_{i_k}]$. But we chose $Y_{i_k}$ to not be in $G[X_{i_k}]$, so we have our contradiction: hence $D$ has finitely many states and is actually a DFA.

      We have actually shown that $D$ satisfies the stronger property of having no infinite paths of nontrivial transitions. In particular, it has no cycles of nontrivial transitions. We can remove any trivial transitions from any cycle with at least one nontrivial transition to make a cycle with only nontrivial transitions. Thus $D$ has no cycles other than those consisting entirely of trivial transitions, as desired.
    \end{proof}

    Clearly acyclic NFAs are also weakly acyclic, so we can explain the names `strictly bounded' and `weakly bounded':

    \begin{corollary}\label{cor:strictly => weakly bounded}
      Every strictly bounded gizmo is weakly bounded.
    \end{corollary}

    \begin{theorem}\label{thm:ordered dicrumblers universal strictly bounded}
      The ordered dicrumblers (\autoref{fig:ordered dicrumblers}) is universal for strictly bounded prefix-closed gizmos with finitely many locations.
    \end{theorem}

    \begin{proof}
      We label the locations of the ordered dicrumblers so that it is the minimal prefix-closed gizmo containing $[A\to B,C\to D]$.

      Let $G$ be a strictly bounded prefix-closed gizmo, and let $D$ be an acyclic NFA provided by \autoref{lem:strictly bounded char}. We define trivial transitions as in \autoref{lem:strictly bounded char}. Our simulation will use
      \begin{itemize}
        \item An ordered dicrumblers labeled $s$ for each state $s$ of $D$
        \item Two ordered dicrumblers labeled $(a\to b,s\to s')$ and $(a\to b,s')'$ for each nontrivial transition $a\to b:s\to s'$
        \item An ordered dicrumblers labeled $a$ for each location $a$ of $G$.
      \end{itemize}
      For a set $U$ of labels and a state $s\notin U$, let $G_\otimes^{U,s}$ be the tensor product of these ordered dicrumblers all in state 1, except that the one labeled $s$ is in state 2 and each with a label in $U$ is in state 2.

      At a high level, the idea is that the gizmos labeled with states encode the state of $D$: in $G_\otimes^{U,s}$, the current state is $s$, and $U$ contains the previously visited states and the gizmos implementing previously used transitions. At any time, exactly one gizmo will be in state 2 to represent the current state, and gizmos in state 3 have been consumed and will not be needed again. The gizmos labeled with transitions will prevent leaking when implementing transitions. A transition $a\to b:s\to s'$ should change gizmo $s$ from state 2 to 3, and change gizmo $s'$ from state 1 to 2. The gizmos labeled with locations are simply to ensure every location in $G$ has at least one preimage under $\pi_\sim$, and thus exists in the simulated gizmo---this is only necessary when a location is used by no transition in $D$.%
      \footnote{We do not need this for other universality proofs since those NFAs include self-loop traversals, which are guaranteed to exist.}

      \begin{figure}
        \centering
        \includegraphics{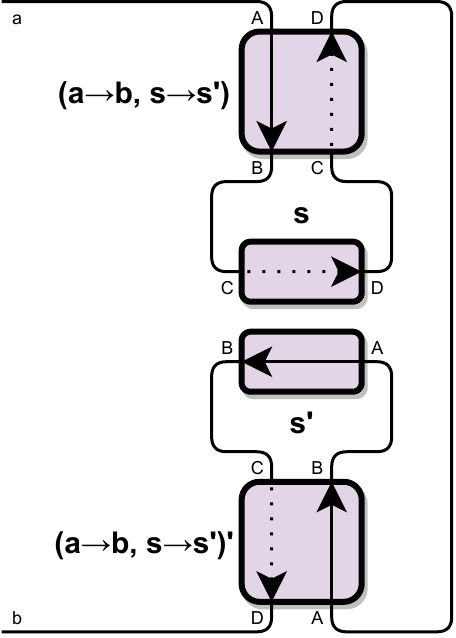}
        \caption{Our simulation of an arbitrary strictly bounded prefix-closed gizmo using ordered dicrumblers, showing the component involved in the nontrivial transition $a\to b:s\to s'$.}
        \label{fig:sim:ordered dicrumblers -> strictly bounded}
      \end{figure}

      One transition's worth of our simulation is shown in \autoref{fig:sim:ordered dicrumblers -> strictly bounded}. Formally, for each nontrivial transition $a\to b:s'$, we identify:
      \begin{itemize}
        \item $B_{(a\to b,s\to s')}\sim C_s$
        \item $D_s\sim C_{(a\to b,s\to s')}$
        \item $D_{(a\to b,s\to s')}\sim A_{(a\to b,s\to s')'}$
        \item $B_{(a\to b,s\to s')'}\sim A_{s'}$
        \item $B_{s'}\sim D_{(a\to b,s\to s')'}$.
      \end{itemize}

      Finally, for each $a\in\locs G$, we identify all locations of the form $A_{(a\to \cdot,\cdot\to \cdot)}$ or $D_{(\cdot\to a,\cdot\to\cdot)'}$ into a single location which we identify with $a$. Let $G^{U,s}$ be the subgizmo of $G_\otimes^{U,s}/{\sim}$ on these locations. We will show that for appropriate $U$, the language recognized by $D$ starting from $s$ is $G^{U,s}$, and in particular the language recognized from the starting state $s_0$ is $G^{\emptyset,s_0}\cong G$.

      Let $B_{s\to s'}^{a\to b}$ be the obvious path from $a$ to $b$ through \autoref{fig:sim:ordered dicrumblers -> strictly bounded}. For trivial transitions, let $B_{s\to s}^{a\to a}=[D_a\to D_a]$. Suppose none of $s$, $s'$, $(a\to b,s\to s')$, and $(a\to b,s\to s')'$ is in $U$, so gizmo $s$ is in state 2 and the others are in state 1 in $G^{U,s}$. Then by design, $G_\otimes^{U,s}[B_{s\to s'}^{a\to b}]=G_\otimes^{U\cup\{s,(a\to b,s\to s'),(a\to b,s\to s')'\},s'}$. If any of those labels is in $U$, then $G_\otimes^{U,s}[B_{s\to s'}^{a\to b}]=\emptyset$. Similarly to our previous universality proofs, the set $\mathcal B$ of $B_{s\to s'}^{a\to b}$ is a basis. By induction, the reachable internal states (from $G_\otimes^{\emptyset,s_0}$) are all $G_\otimes^{U,s}$ with $s\notin U$ (but not all states of this form are necessarily reachable).

      Now it suffices to show that $D_\mathcal B$ recognizes the same language as $D$. These NFAs are not isomorphic, since states $D_\mathcal B$ encode the entire history in $D$, but this history will not affect what is allowed for the future. Both NFAs have a transition $a\to a:s\to s$ for all $a$ and $s$, and no other transition $a\to b:s\to s$. So we can consider only paths that do not use these trivial transitions, and both NFAs will allow freely inserting self-loops. The nontrivial transitions in $D_\mathcal B$ are $a\to b:G_\otimes^{U,s}\to G_\otimes^{U\cup\{s\},s'}$ for each nontrivial transition $a\to b:s\to s'$ of $D$ and $U$ not containing $s$, $s'$, $(a\to b,s\to s')$, or $(a\to b,s\to s')'$.

      Suppose $D$ has a path $[a_1\to b_1,\dots,a_k\to b_k]:s_0\to\dots\to s_k$ of nontrivial transitions. Let the set of gizmos consumed before traversal $i$ be
      $$U_i=\{s_j,(a_{j+1}\to b_{j+1},s_j\to s_{j+1}),(a_{j+1}\to b_{j+1},s_j\to s_{j+1})'\mid j<i\}.$$
      Since $D$ is acyclic, the path does not repeat any states or transitions, so none of $s_i$, $(a_{i+1}\to b_{j+1},s_i\to s_{i+1})$, and $(a_{i+1}\to b_{j+1},s_i\to s_{i+1})'$ is in $U_j$ for $j\geq i$. So $D_\mathcal B$ has the path $[t_1,\dots,t_k]:G_\otimes^{U_0,s_0}\to\dots\to G_\otimes^{U_k,s_k}$. Thus $\mathcal L(D)\subset\mathcal L(D_\mathcal B)$. Conversely, suppose $D_\mathcal B$ has a path $[t_1,\dots,t_k]:G_\otimes^{U_0,s_0}\to\dots\to G_\otimes^{U_k,s_k}$ of nontrivial transitions with $U_0=\emptyset$. Then we can ignore the $U_i$, and $D$ has the corresponding path $[t_1,\dots,t_k]:s_0\dots,s_k$, so $\mathcal L(D_\mathcal B)\subset \mathcal L(D)$.
    \end{proof}

  \subsection{Weakly bounded gizmos}
    Our definition of weakly bounded provides a characterization of weakly bounded gizmos in terms of NFAs. We need to construct simulations based on weakly acyclic NFAs.

    \begin{theorem}\label{thm:brittle door universal weakly bounded}
      The brittle door (\autoref{fig:brittle door}) is universal for weakly bounded prefix-closed gizmos with finitely many locations.
    \end{theorem}

    \begin{proof}
      We label the locations of the brittle door the same way we label those of the door. The simulation will be similar to the one in \autoref{thm:ordered dicrumblers universal strictly bounded}, except that we need to account for state-preserving transitions.

      Let $G$ be a weakly bounded gizmo, recognized by a weakly acyclic NFA $D$. Our simulation will use
      \begin{itemize}
        \item A brittle door $s$ for each state $s$ of $d$
        \item A brittle door $(s,a\to b)$ for each state-preserving transition $a\to b:s\to s$
        \item Two brittle doors $(a\to b,s\to s')$ and $(a\to b,s\to s')'$ for each state-changing traversal $a\to b:s\to s'$ with $s\neq s'$
      \end{itemize}
    \end{proof}

    We will use gizmos $s$ and $(s,a\to b)$ to encode the state, $(a\to b,s\to s')$ and $(a\to b,s\to s')'$ to support state-changing traversals, and $(s,a\to b)$ also to support state-preserving traversals. For a set of labels $U$ and a state $s\notin U$ with each $(s,a\to b)\notin U$, let $G_\otimes^{U,s}$ be the tensor product of these brittle doors all in state 1, except that $s$ and $(s,a\to b)$ are in state 2, and each gizmo with label in $U$ is in state 3.

    \begin{figure}
      \centering
      \includegraphics{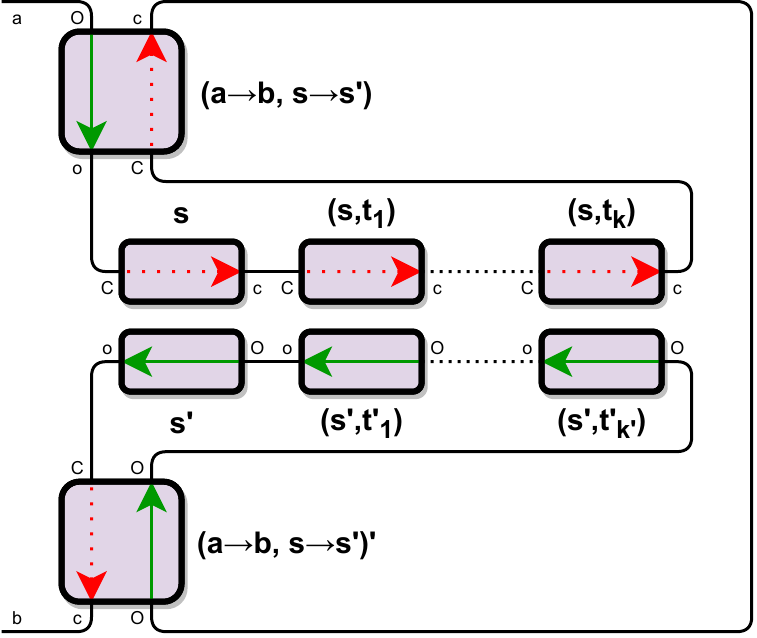}
      \caption{The component implementing the state-changing transition $a\to b:s\to s'$ in our simulation of an arbitrary weakly bounded prefix-closed gizmo using brittle doors.}
      \label{fig:sim:brittle door -> weakly bounded}
    \end{figure}

    Now we identify locations as shown in \autoref{fig:sim:brittle door -> weakly bounded}. Formally, for each state $s$, let the state-preserving transitions $a\to b:s\to s$ be $t_1$ through $t_k$, and identify
    \begin{itemize}
      \item $c_s\sim C_{(s,t_1)}$
      \item For each $i<k$, $c_{(s,t_i)}\sim C_{(s,t_{i+1})}$
      \item For each $i<k$, $o_{(s,t_{i+1})}\sim O_{(s,i)}$
      \item $o_{(s,t_1)}\sim O_s$.
    \end{itemize}

    Then, for each state-changing transition $a\to b:s\to s'$, suppose the state preserving transitions on $s$ and $s'$ are $t_1$ through $t_k$ and $t_1'$ through $t_{k'}'$, respectively. Identify:

    \begin{itemize}
      \item $o_{(a\to b,s\to s')}\sim C_s$
      \item $c_{(s,t_k)}\sim C_{(a\to b,s\to s')}$
      \item $c_{(a\to b,s\to s')}\sim O_{(a\to b,s\to s')'}$
      \item $o_{(a\to b,s\to s')'}\sim O_{(s,t_{k'}')}$
      \item $o_{s'}\sim C_(a\to b,s\to s')$.
    \end{itemize}
    If $k=0$, use $c_s$ instead of $c_{(s,t_k)}$, and similarly for $k'$.

    Finally, merge and identify with $a\in\locs G$ all locations of the forms
    \begin{itemize}
      \item $O_{(a\to\cdot,\cdot\to\cdot)}$
      \item $c_{(\cdot\to a,\cdot\to\cdot)}$
      \item $T_{(\cdot,a\to\cdot}c)$
      \item $t_{(\cdot,\cdot\to a}c)$.
    \end{itemize}
    Let $G^{U,s}$ be the subgizmo of $G_\otimes^{U,s}$ on these locations. If $s_0$ is the starting state of $D$, we will show that $D$ recognizes $G^{\emptyset,s_0}$, so $G^{\emptyset,s_0}\cong G$.

    The idea is that we implement state-changing transitions the same way as in \autoref{thm:ordered dicrumblers universal strictly bounded}, except that we open and close additional doors when setting the state. A state-preserving transition $a\to b:s\to s$ is implemented by the traverse tunnel on gizmo $(s,a\to b)$. The state $G_\otimes^{U,s}$ represents state $s$ of $D$ for appropriate $U$: the gizmos $s$ and $(s,a\to b)$ which represent state $s$ are all open, and only gizmos for states and transitions which have been used previously and thus will not be used again are in $U$. Gizmo $s$ is included to ensure there is at least one gizmo representing state $s$, to ensure the path through \autoref{fig:sim:brittle door -> weakly bounded} is only traversable in states representing $s$, though this is only needed in trivial cases.

    To prove correctness, let $B_{s\to s'}^{a\to b}$ be the obvious path from $a$ to $b$ through \autoref{fig:sim:brittle door -> weakly bounded} for each state-changing transition $a\to b:s\to s'$ (note that its length depends on $k$ and $k'$), and let $B_{s\to s}^{a\to b}=[T_{(s,a\to b)}\to t_{(s,a\to b)}]$ for each state-preserving transition $a\to b:s\to s$. By design, for a state-changing transition $a\to b:s\to s'$, if none of $s$, $(s,t_i)$, $s'$, $(s',t_j)$, $(a\to b,s\to s')$, and $(a\to b,s\to s')'$ is in $U$, then
    $$G_\otimes^{U,s}[B_{s\to s'}^{a\to b}]=G_\otimes^{U\cup\{s,(s,t_i),(a\to b,s\to s'),(a\to b,s\to s')'\},s'}.$$
    For a state-preserving transition $a\to b:s\to s$, if $(s,a\to b)$ is not in $U$, then $G_\otimes^{U,s}[B_{s\to s}^{a\to b}]=G_\otimes^{U,s}$.

    As in \autoref{thm:ordered dicrumblers universal strictly bounded}, these form a basis $\mathcal B$. The reachable states all have the form $G_\otimes^{U,s}$, with starting state $G_\otimes^{\emptyset,s_0}$. The transitions of $D_\mathcal B$ are described by the equations above.

    It suffices to show that $D$ and $D_\mathcal B$ recognize the same language. This follows much like in \autoref{thm:ordered dicrumblers universal strictly bounded}:

    Suppose $D$ has a path $[t_1,\dots,t_k]:s_0\to\dots\to s_k$. We describe a path in $D_\mathcal B$ by defining $U_i$ recursively, beginning with $U_0=\emptyset$. If $t_i$ is state-preserving, let $U_i=U_{i-1}$. If $t_i$ is state-changing, let $U_i=U_{i-1}\cup\{s_{i-1},(s_{i-1},t_j),(t_i,s_i\to s_{i+1}),(t_i,s_i\to s_{i+1})'\}$; we are simply adding the brittle doors consumed by the $i$th transition. Since $D$ has no cycles containing multiple states, there is never a state-changing transition from $s$ and then later a transition to $s$, and no state-changing transition is used multiple times. Thus $U_{i-1}$ contains no label of a gizmo needed for $B_{s_{i-1}\to s_{i}}^{t_i}$, so $D_\mathcal B$ has the path $[t_1,\dots,t_k]:G_\otimes^{U_0,s_0}\to\dots\to G_\otimes^{U_k,s_k}$.

    Conversely, if $D_\mathcal B$ has the path $[t_1,\dots,t_k]:G_\otimes^{U_0,s_0}\to\dots\to G_\otimes^{U_k,s_k}$ with $U_0=\emptyset$, then $D$ has the path $[t_1,\dots,T_k:s_0\to\dots\to s_k]$.

  \subsection{Subclasses of \texorpdfstring{$[ZXY\implies ZYX]$}{[ZXY->ZYX]} gizmos}\label{sec:o-i subclasses}
    We now move to gizmo classes simple enough
    that we don't need the machinery of \autoref{sec:basis theory}.
    Instead, the remaining universality results follow this simpler template:
    \begin{itemize}
      \item Show that a gizmo in the class is described by some relatively simple object.
      \item Construct a simulation based on that object,
        so that the simulated gizmo is similarly described by it.
      \item Because the given gizmo and the simulated gizmo are described by the same object,
        they are isomorphic.
    \end{itemize}

    The kind of object needed will of course depend on the class under consideration.
    For our first example, consider a gizmo $G$ satisfying $ZXY\implies ZYX$.
    We have
    $$ABCD \in G \implies ACDB \in G \implies ACBD \in G.$$
    For future implication chains like this, we will omit the `$\in G$'.
    It follows that we can freely rearrange the traversals in any sequence in $G$:
    in other words, $G$ does not care about the order of the traversals,
    but only the multiset of traversals.
    When $G$ contains a sequence of the traversals in a multiset $S$ (in any order),
    we say $S$ is \emph{good} for $G$.
    Thus we can describe $G$ by its collection of good multisets---this is the
    `simple object' in question.

    Furthermore, suppose $G$ is also prefix-closed.
    Then if $S$ is good, so is every submultiset $T$ of $S$:
    order the traversals of $S$ so that those in $T$ come first,
    and then take that prefix.
    So the collection of good multisets, which characterizes $G$,
    is \emph{downwards-closed}: if it contains $S$, it contains
    every submultiset of $S$.

    Finally, if $S$ is good, so is $S\cup\{a\to a\}$ for any location $a$,
    since we can insert self-loops while preserving containment in $G$.
    Because self-loops can be freely added to or removed from good multisets,
    we can ignore them, and only consider the multisets without them.
    We will do that for the rest of this section.

    \begin{lemma}\label{lem:characterize multisets}
      A $[ZXY\implies ZYX]$ prefix-closed gizmo is uniquely described
      by its good multisets,
      which form a downwards-closed collection of
      finite multisets of non-self-loop traversals.
    \end{lemma}

    In this section, we use refinements of this characterization
    to obtain universality results for several subclasses of such gizmos.

    With the right gizmo---such as the
    matched dicrumblers (\autoref{fig:matched dicrumblers})---it
    isn't difficult to implement good multisets,
    and thus to simulate any prefix-closed $[ZXY\implies ZYX]$ gizmo
    with finitely many good multisets.
    But we require simulations to be finite, which means this approach
    can't work for such gizmo with infinitely many good multisets
    (e.g. the diode).
    Indeed, the matched dicrumblers is strictly bounded,
    but there are prefix-closed $[ZXY\implies ZYX]$ gizmos which are not.

    More generally, to prove universality we need
    a finite object that characterizes gizmos in the relevant class.

    To prove finiteness for some of these classes,
    we will need some basic results of the theory of well-quasi-orders \cite{wqo},
    which we state here.

    \begin{definition}
      A \emph{well-quasi-order (wqo)} is a preorder%
      \footnote{
        All of the wqos we need in this paper are partial orders.
      }
      which has no infinite descending sequence
      and no infinite antichain.
    \end{definition}

    In particular, any well-order is a well-quasi-order.

    \begin{lemma}\label{lem:wqo product}
      The Cartesian product of finitely many wqos is a wqo.
    \end{lemma}

    A special case of this is called Dickson's lemma \cite{dickson}:

    \begin{lemma}\label{lem:dickson}
      $\mathbb N^k$ with the componentwise order is a wqo.
    \end{lemma}

    The reason this will be useful is that the poset of multisets of traversals
    is isomorphic to $\mathbb N^k$, where there are $k$ distinct traversals:
    each coordinate says how many copies of that traversal are in a multiset.
    We will describe a gizmo using an antichain in this (or a similar) poset,
    and since the poset is wqo the antichain is finite.

    We make one final observation that will help provide these antichains:

    \begin{proposition}\label{prop:antichain}
      Let $S$ be a subset of any poset.
      Then the maximal elements of $S$ form an antichain.
    \end{proposition}

    \subsubsection{Strictly bounded \texorpdfstring{$[ZXY\implies ZYX]$}{[ZXY->ZYX]} gizmos}
    \label{sec:sb o-i}
      Inspired by our comment about the matched dicrumblers,
      we begin with strictly bounded prefix-closed gizmos satisfying $ZXY\implies ZYX$.
      It is not difficult to argue that such a gizmo has finitely many
      good multisets,%
      \footnote{
        This uses the fact that we are considering only multisets without self-loops.
      }
      so we could simply implement all of them.
      We will take a slightly more complicated approach that better prepares
      us for the other results in this section, and incidentally results
      in more efficient simulations.

      \begin{lemma}\label{lem:bounded o-i maximal}
        A strictly bounded $[ZXY\implies ZYX]$ prefix-closed gizmo is uniquely described
        by its maximal good multisets.
      \end{lemma}

      \begin{proof}
        It suffices to show that every good multiset is contained in a maximal good multiset:
        then the good multisets can be recovered as all submultisets of maximal
        good multisets.

        Let $G$ be such a gizmo, and suppose $G$ is strictly bounded by $n$.
        Then every good multiset has size at most $n$.
        For a good multiset $S$, consider all good supermultisets of $S$,
        and let $T$ be one with the largest size,
        which exists because sizes are bounded.
        Then $T$ is a maximal multiset containing $S$.
      \end{proof}

      By \autoref{prop:antichain}, these maximal good multisets are an antichain,
      and by \autoref{lem:dickson}, there are finitely many of them.
      This is overkill: we can explicitly bound the number in terms of the bound $n$
      on $G$---but we will not have that option when we drop
      the strictly bounded assumption.

      \begin{theorem}\label{thm:universal sb zxy->zyx}
        The matched dicrumblers (\autoref{fig:matched dicrumblers})
        is universal for strictly bounded $[ZXY\implies ZYX]$ prefix-closed gizmos
        with finitely many locations.
      \end{theorem}

      \begin{proof}
        Let $A$ be an antichain of multisets of traversals.
        We will simulate the minimal $[ZXY\implies ZYX]$ prefix-closed gizmo
        for which the multisets in $A$ are good.
        Universality follows from \autoref{lem:bounded o-i maximal}:
        to simulate $G$, take $A$ to be the maximal good multisets of $G$.

        For each $S\in A$ and each instance of a traversal $a\to b$ in $S$,
        our simulation has a path from $a$ to $b$ that goes through some gizmos.
        Each path will go through a dicrumbler (obtained from half of a matched dicrumblers)
        to ensure it is directed and single-use.
        In addition, for each pair of paths that come from different multisets,
        we place a matched dicrumblers on this pair of paths: each path
        goes through one of the two tunnels, in the appropriate direction.

        Now we must that we have simulated the correct gizmo.
        Each multiset $S$ in $A$ is good, because the agent can use all of the
        paths corresponding to traversals in $S$.
        Conversely, consider a traversal sequence $X$ on the simulated gizmo.
        Let $S$ be the multiset of non-self-loop traversals in $X$,
        and assume $S$ is nonempty (if $S$ is empty, $X$ is only self-loops,
        and thus always legal).
        Now $X$ must come from (via transitive contraction in the quotient)
        a sequence of walks along paths in the simulation
        (and possibly irrelevant self-loop visits).
        Let $S$ be the multiset of traversals corresponding to these paths.
        Note that a single traversal in $X$ may come from a walk
        that uses multiple paths, and thus corresponds to multiple traversals in $S$.
        In this case, we replace this traversal with the corresponding sequence of traversals
        in $S$, obtaining a legal traversal sequence $Y$
        that is an ordering of $S$, with $Y\leadsto X$.

        By design, each path can be used at most once,
        and only in the intended direction, and
        two paths from different multisets in $A$ can't both be used.
        In particular, the paths that are used all come from the same element $T$ of $A$,
        and thus $S\subset T$.
        So $Y$ is legal in any gizmo for which $T$ is good,
        and since $Y\leadsto X$, this is also true of $X$.

        We have shown that the simulated gizmo has elements of $A$ as good multisets,
        and that every legal traversal sequence is also legal in any gizmo with
        this property. So the simulated gizmo is the desired minimal gizmo.
      \end{proof}

      \subsubsection{Strictly bounded \texorpdfstring{$[YX\implies YX^{-1}]$}{[YX->YX']} gizmos}
      \label{sec:sb d-b}

      You may wonder why this gizmo class appears in the section on subclasses of
      $[ZXY\implies ZYX]$ gizmos. It turns out $YX\implies YX^{-1}$ is strictly stronger.

      \begin{proposition}\label{prop:d-b o-i}
        Any gizmo that satisfies $YX\implies YX^{-1}$ also satisfies $ZXY\implies ZYX$.
      \end{proposition}
      \begin{proof}
        We have
        $ZXY \implies ZXY^{-1} \implies Z(XY^{-1})^{-1} = ZYX^{-1} \implies ZYX$.
      \end{proof}

      Let $G$ satisfy $YX\implies YX^{-1}$.
      We know (recall \autoref{lem:characterize multisets})
      that we can freely reorder traversal sequences in $G$.
      But we can also use this new implication property to reverse
      the direction of the last traversal in a traversal sequence,
      and thus freely flip the direction of any traversals
      in legal traversal sequences, or in good multisets.
      In particular, there is no need to pay attention to the direction of a traversal.
      So in this context we will consider multisets of \emph{undirected traversals}
      $a\leftrightarrow b$, which we consider to be the same as $b\leftrightarrow a$
      (formally, these are unordered pairs).

      \begin{lemma}\label{lem:characterize undir multisets}
        A $[YX\implies YX^{-1}]$ prefix-closed gizmo is characterized
        by its good multisets,
        which form a downwards-closed collection of
        finite multisets of non-self-loop undirected traversals.
      \end{lemma}

      Now we proceed exactly as in the previous section,
      except that all of the traversals in our multisets are unordered this time.

      \begin{lemma}\label{lem:bounded d-b maximal}
        A strictly bounded $[YX\implies YX^{-1}]$ prefix-closed gizmo is uniquely described
        by its maximal good multisets.
      \end{lemma}

      As before, there are finitely many maximal good multisets.

      \begin{theorem}\label{thm:universal sb yx->yx'}
        The matched crumblers (\autoref{fig:matched crumblers})
        is universal for strictly bounded $[YX\implies YX^{-1}]$ prefix-closed gizmos
        with finitely many locations.
      \end{theorem}

      \begin{proof}
        The proof is very similar to that of \autoref{thm:universal sb zxy->zyx}.
        The difference is that this time we work with undirected traversals,
        and our paths will be undirected out of necessity.

        Given an antichain $A$ of multisets of traversals,
        the construction is essentially the same:
        for each $(a\leftrightarrow b)\in S\in A$,
        we have a path connecting $a$ and $b$ which goes through a crumbler.
        We place a matched crumblers on each pair of paths from different multisets.

        The proof of correctness is the same as in the previous subsection.
      \end{proof}

    \subsubsection{\texorpdfstring{$[ZXY\implies ZYX]$}{[ZXY->ZYX]} gizmos}
    \label{sec:o-i}

      We must now address the difficulty of having infinitely many good
      multisets.
      We have already seen a hint towards this: use only the maximal multisets,
      which form an antichain (\autoref{prop:antichain}) which is finite
      (\autoref{lem:dickson}).
      But the maximal good multisets no longer characterize the good multisets,
      because there can be a good multiset that is not contained in any maximal one.
      For example, for the diode (\autoref{fig:diode}),
      the multiset with any number of copies of $a\to b$ is good,
      and there are no maximal multisets.

      Our solution is to extend the poset of multisets to include infinite ones,
      replacing $\mathbb N^k$ with $(\omega+1)^k$ (where $\omega+1$ is the ordinal,
      interpreted as an order)---\autoref{lem:wqo product} says this is another wqo.

      For clarity, we will continue to call finite multisets simply `multisets'.
      We use the term \emph{general multiset} for a multiset which is allowed
      to have any natural number or infinity copies of each traversal;
      the poset of general multisets is isomorphic to $(\omega+1)^k$.

      Let $G$ be a $[ZXY\implies ZYX]$ prefix-closed gizmo.
      We know what it means for a multiset to be good for $G$,
      but not a general multiset.

      \begin{definition}
        A general multiset is \emph{good for $G$} if every finite submultiset of it
        is good for $G$ in the original sense.
      \end{definition}

      If $S$ is a general multiset that happens to be finite,
      these two definitions align: if $S$ is a good multiset,
      since good multisets are downwards-closed, $S$ is a good general multiset;
      conversely, $S$ is a finite submultiset of itself.

      Returning to our diode example,
      the good multisets are $\{(a\to b)^k\}$ for any finite $k$,
      using the exponent to denote multiplicity.
      There is one additional good general multiset: $\{(a\to b)^\infty\}$,
      since its finite submultisets are precisely $\{(a\to b)^k\}$.

      More generally, the general multiset $\{p^2,q^\infty,r,s^3,t^\infty\}$
      (where letters are traversals) represents the claim that $G$
      allows (permutations of) the traversal sequence $[p,p,r,s,s,s,q,\dots,q,t,\dots,t]$
      with an unlimited number of copies of $q$ and $t$.

      We are now ready to follow a path similar to that of the strictly bounded case
      in \autoref{sec:sb o-i}.

      \begin{lemma}\label{lem:general multisets}
        A $[ZXY\implies ZYX]$ prefix-closed gizmo is uniquely described by its maximal
        good general multisets.
      \end{lemma}

      \begin{proof}
        It suffices to show that every good multiset is contained in a maximal
        good general multiset: then the good multisets can be recovered as all
        finite submultisets of maximal good general multisets.

        Let $S$ be a good multiset.
        We define a sequence of good multisets $S=S_0\subset S_1\subset S_2\subset\dots$:
        construct $S_{i+1}$ by adding one copy of as many traversals as possible
        to $S_i$ (if $S_i$ is maximal, this gives $S_{i+1}=S_i$).
        Consider the `limit' $S_\infty$ of this sequence,
        namely the minimal general multiset containing each $S_i$.
        Clearly $S\subset S_\infty$.

        We claim $S_\infty$ is good.
        For a finite submultiset $T$, we can take $i$
        large enough that $T\subset S_i$ (e.g. $i=|T|$ works).
        Since $S_i$ is a good general multiset,
        $T$ is good.

        Finally, we claim $S_\infty$ is maximal.
        If not, there's a traversal $t$ which appears finitely many times in $S_\infty$
        such that $T=S_\infty\cup\{t\}$ is still good.
        Since $t$ appears finitely many times, when constructing some $S_{i+1}$
        we didn't add $t$ to $S_i$.
        But $S_{i+1}\subset S_\infty$, so $S_{i+1}\cup\{t\}\subset T$ is a good multiset,
        which contradicts that we added as many traversals as possible.
      \end{proof}

      Now we finally have a finite description of such a gizmo.
      We can adapt the simulation in \autoref{thm:universal sb zxy->zyx}
      to implement general multisets, handling traversals differently
      depending on whether they appear infinitely many times.

      \begin{theorem}\label{thm:universal zxy->zyx}
        The mutually closing diodes (\autoref{fig:mutually closing diodes})
        and the dicrumbler (\autoref{fig:dicrumbler})
        together are universal for $[ZXY\to ZYX]$ prefix-closed gizmos
        with finitely many locations.
      \end{theorem}

      \begin{proof}
        The structure of the proof is the same as in \autoref{thm:universal sb zxy->zyx},
        but the construction must be different.

        We are given an antichain $A$ of general multisets of traversals.
        For each $S\in A$ we will have some paths.
        Specifically:
        \begin{itemize}
          \item For each traversal $a\to b\in S$ multiplicity $k$,
            we have $k$ paths from $a$ to $b$, each of which goes through a dicrumbler.
          \item For each traversal $a\to b\in S$ with infinite multiplicity,
            we have a single path from $a$ to $b$ that goes through a diode
            (made from half of mutually closing diodes).
        \end{itemize}
        Finally, we place a mutually closing diodes on each pair of paths that come
        from different general multisets.

        As before, it is impossible to use two paths from different general multisets.
        If we use only paths from $S$, we can perform precisely
        the finite submultisets of $S$:
        we can use each finite-multiplicity traversal once for each path,
        and we can use each infinite-multiplicity traversal any number of times.
        The remaining details are the same as in \autoref{thm:universal sb zxy->zyx}.
      \end{proof}

      \begin{corollary}\label{cor:o-i wb}
        All $[ZXY\implies ZYX]$ prefix-closed gizmos are weakly bounded and
        opening state-preserving.
      \end{corollary}

      This follows because both properties are closed under simulations,
      and the mutually closing diodes and dicrumbler satisfy them.
      One could try to prove this directly---by constructing a weakly
      acyclic NFA for an arbitrary $[ZXY\implies ZYX]$ gizmo,
      and hoping it's also OSP---but it is not immediately obvious
      how to do that.

    \subsubsection{\texorpdfstring{$[YX\implies YX^{-1}]$}{[YX->YX']} gizmos}
    \label{sec:d-b}

      To prove universality for $[YX\implies YX^{-1}]$ gizmos,
      we simply need to combine the ideas of sections \ref{sec:sb d-b}
      and \ref{sec:o-i}.
      In particular, \autoref{prop:d-b o-i} lets us use \autoref{lem:general multisets},
      and then we observe that whether a general multiset is good
      doesn't depend on the orientations of traversals.
      Thus we can consider general multisets of undirected traversals.

      \begin{lemma}
        A $[YX\implies YX^{-1}]$ prefix-closed gizmo is uniquely described by its maximal
        good general multisets (of undirected traversals).
      \end{lemma}

      Nothing surprising happens in the remainder of the proof;
      it is the undirected analog of \autoref{thm:universal zxy->zyx}.

      \begin{theorem}\label{thm:universal yx->yx'}
        The mutually closing wires (\autoref{fig:mutually closing wires})
        and the crumbler (\autoref{fig:crumbler})
        together are universal for $[YX\to YX^{-1}]$ prefix-closed gizmos
        with finitely many locations.
      \end{theorem}

      \begin{proof}
        As usual, we are given an antichain $A$, this time of
        general multisets of undirected traversals.
        For each $S\in A$, we create a path with a crumbler for each instance
        of a finite-multiplicity traversal,
        and a path with a wire for each infinity-multiplicity traversal.
        Each pair of paths from different multisets shares a mutually closing wires.
        Correctness is as before.
      \end{proof}

      \subsubsection{Undirected state-preserving \texorpdfstring{$[ZXY\implies ZYX]$}{[ZXY->ZYX]} gizmos}
      \label{sec:usp o-i}

      Notice that $YX\implies YX^{-1}$ implies USP:
      it says that \emph{all} transitions are bidirectional,
      not just the state-preserving ones. Alternatively,
      the mutually closing wires and the crumbler are USP,
      so all $[YX\implies YX^{-1}]$ gizmos are.

      So the class of gizmos considered in this section
      lies in between $YX\implies YX^{-1}$ and $ZXY\implies ZYX$.
      To prove universality, we will need to implement directed
      state-changing paths and undirected state-preserving paths.
      The state-preserving transitions are those that
      appear infinitely many times in a good general multiset.

      More precisely, let $G$ be a USP $[ZXY\implies ZYX]$ gizmo.
      Let $D$ be a weakly bounded USP NFA for $G$ with $n$ states.
      We begin with \autoref{lem:general multisets}, describing $G$
      via maximal good general multisets.
      Consider a good general multiset $S$ that has a traversal $t$
      with infinite multiplicity.
      Let $X$ be a sequence of traversals from $S$.
      Consider a path in $D$ corresponding to $Y=X[t]^n$.
      During $[t]^n$, it must visit a state more than once,
      and since $D$ is weakly acyclic, this is only possible
      via a state-preserving transition $t:s\to s$.
      Since $D$ is USP, there is also a transition $t^{-1}:s\to s$,
      which implies we can insert $t^{-1}$
      at the appropriate position in $Y$, and $D$ will still accept.

      It follows that $S\cup\{t^{-1}\}$ is good.
      In particular, every maximal good general multiset
      with infinitely many copies of $t$ also has infinitely many copies of $t^{-1}$.
      Thus we can treat infinite-multiplicity traversals
      as undirected.
      In this section, we will use general multisets that have
      finitely many directed traversals
      and undirected traversal of infinite multiplicity.

      \begin{lemma}
        A USP $[ZXY\implies ZYX]$ gizmo is uniquely described by
        its maximal good general multisets,
        where directed traversals have finite multiplicity
        and undirected traversals have infinite (or zero) multiplicity.
      \end{lemma}

      Now we just need to implement each type of traversal,
      following the same structure as always.

      \begin{theorem}\label{thm:universal usp zxy->zyx}
        The mutually closing wires (\autoref{fig:mutually closing wires})
        and the dicrumbler (\autoref{fig:dicrumbler})
        together are universal for undirected state-preserving
        $[ZXY\implies ZYX]$ prefix-closed gizmos
        with finitely many locations.
      \end{theorem}

      \begin{proof}
        Given an antichain $A$ of the kind of general multiset described above,
        we construct paths for each element of each multiset, as usual.
        Paths for finite-multiplicity traversals have dicrumblers
        in the appropriate direction.
        When two paths are from different multisets,
        we place a mutually closing wires between them.
      \end{proof}

    \subsubsection{\texorpdfstring{$[X\implies XX]$ $[XY\implies YX]$}{[X->XX] [XY->YX]} gizmos}

      This is another class that does not obviously imply $ZXY\implies ZYX$.
      Let $G$ be prefix-closed and satisfy $X\implies XX$ and $XY\implies YX$.
      We have
      $$ABC\implies CAB \implies CA \implies AC,$$
      so we can freely remove a substring of a legal traversal sequence.
      Using this three times,
      $$ZXY\implies ZXYZXY\implies ZYX.$$
      Thus we can still describe gizmos with good multisets.
      But in this case, we also have
      $$AB\implies ABAB\implies ABB,$$
      so we can add additional copies of traversals to a good multiset
      without ruining its goodness.
      This implies that every maximal good general multiset
      has only infinite multiplicities.

      But such a general multiset is equivalent to a set of traversals,
      since the multiplicity no longer conveys information.
      We will say a set $S$ of traversals is \emph{good}
      if a traversal sequence $X$ which contains precisely the
      traversals in $S$ is legal.
      Since we can reorder, duplicate, and remove traversals,
      this doesn't depend on the choice of $X$.
      Just as with multisets, self-loops can be freely added
      and removed, so we ignore them.

      \begin{lemma}\label{lem:characterize sets}
        A $[X\implies XX]$ $[XY\implies YX]$ prefix-closed gizmo
        is uniquely described by its good sets of non-self-loop traversals.
      \end{lemma}

      If $G$ has finitely many locations, there are finitely many
      sets of traversals, so this description is finite.
      Note that the good sets are downwards-closed.

      \begin{theorem}\label{thm:universal x->xx xy->yx}
        The mutually closing diodes (\autoref{fig:mutually closing diodes})
        is universal for $[X\implies XX]$ $[XY\implies YX]$ prefix-closed
        gizmos with finitely many locations.
      \end{theorem}

      \begin{proof}
        The construction and correctness proof
        is essentially the same as the others in this section.
        We wish to simulate a gizmo with some collection of good sets.
        For each good set $S$ and traversal $a\to b$ in $S$,
        we have a path from $a\to b$ which goes through a diode.
        For any two paths from different good sets, we place
        a mutually closing diodes preventing the paths from both being used.
      \end{proof}

      \subsubsection{\texorpdfstring{$[X\implies XX]$ $[YX\implies YX^{-1}]$}{[X->XX] [YX->YX']} gizmos}
      Let $G$ be a prefix-closed satisfying $X\implies XX$ and $YX\implies YX^{-1}$.
      By \autoref{prop:d-b o-i}, $G$ also satisfies $ZXY\implies ZYX$, and thus $XY\implies YX$ by taking $Z$ to be empty.
      So the characterization in the previous subsection holds.
      Furthermore, by \autoref{lem:characterize undir multisets}, we only need to consider undirected traversals.
      Combining these, $G$ is described by its good sets of non-self-loop undirected traversals.

      \begin{theorem}\label{thm:universal x->xx yx->yx'}
        The mutually closing wires (\autoref{fig:mutually closing wires})
        is universal for $[X\implies XX]$ $[YX\implies YX^{-1}]$ prefix-closed gizmos with finitely many locations.
      \end{theorem}

      \begin{proof}
        For each good set $S$ and undirected traversal $a\leftrightarrow b$ in $S$,
        there is a bidirectional path between $a$ and $b$ that goes through at least one wire.
        Any two paths from different good sets share a mutually closing wires, preventing them from both being used.
        The correctness proof is similar to the previous several.
      \end{proof}

    \subsection{Unchanging gizmos}\label{sec:unchanging}

    We are now reaching some rather weak classes of gizmos. 

    \begin{definition}\label{def:unchanging}
      A prefix-closed gizmo is \emph{unchanging} if it satisfies both implication properties $XY\implies Y$ and $X,Y\implies XY$.
    \end{definition}

    Together the two implication properties say that $G[X]=G$ whenever $X\in
    G$;
    since $G$ is prefix-closed, $G[X]$ is empty when $X\notin G$.
    Unchanging prefix-closed gizmos correspond to the unchanging gadgets from
    Lynch \cite{jaysonthesis}. Since each implication property defines a closed
    class, and unchanging gizmos are the intersection of two of them,
    unchanging gizmos are closed under arbitrary simulation. The combination of
    the three implication properties defining unchanging prefix-closed gizmos
    has a simple description: $XY$ is allowed if and only if both $X$ and $Y$
    individually are.

    We first show that a nonempty unchanging prefix-closed gizmo is determined by the single traversals it allows, and then use this to prove universality.

    \begin{lemma}\label{lem:unchanging char}
      If $G$ is a nonempty unchanging prefix-closed gizmo, then a traversal
      sequence $[t_1,\dots,t_k]$ is in $G$ if and only if $[t_i]\in G$ for
      each $i$.
    \end{lemma}

    \begin{proof}
      For the forwards direction, since $G$ is prefix-closed $[t_1,\dots,t_i]\in G$ and then since $G$ satisfies $XY\implies Y$, $[t_i]\in G$.

      For the reverse direction, we induct on $k$.
      When $k=0$ the claim is that $[~]\in G$, which
      follows from $G$ being nonempty and prefix-closed. Assume
      $[t_i]\in G$ for each $1\leq i\leq k+1$.
      By inductive hypothesis, $[t_1,\dots,t_k]\in G$.
      Then since $G$ satisfies $X,Y\implies XY$,
      also $[t_1,\dots,t_k,t_{k+1}]\in G$.
    \end{proof}

    \begin{theorem}\label{thm:diode universal unchanging}
      The diode (\autoref{fig:diode}) is universal for unchanging prefix-closed gizmos with finitely many locations.
    \end{theorem}

    \begin{proof}
      We call the input and output of the diode $I$ and $O$, so the diode is the minimal prefix-closed gizmo containing $(I\to O)^*$.

      Let $G$ be a nonempty unchanging prefix-closed gizmo with finitely many locations. Our simulation of $G$ will have a diode labeled with each traversal $t$ for which $[t]\in G$. For each $a\in\locs G$, we identify all locations of the form $I_{a\to\cdot}$ or $O_{\cdot\to a}$ into a single location, which we identify with $a$. Let $G_\otimes$ be the tensor product of the diodes and $G'$ be the resulting simulated gizmo. We wish to show that $G=G'$.

      \autoref{lem:unchanging char} tells us that a nonempty prefix-closed gizmo is determined by its traversal sequences of length one. So it suffices to prove that for any single traversal $t$, $[t]\in G$ if and only if $[t]\in G'$.

      If $[t]\in G$, notice that $[I_t\to O_t]\in G_\otimes$ and ${\pi_\sim}_\circ(I_t\to O_t)=t$. Thus $[t]\in G'$. This is easy because we specifically included a diode to support $t$.

      Conversely, suppose $[t]\in G'$. Then there is some $\widetilde X\in G_\otimes$ with ${\pi_\sim}_\circ^*(\widetilde X)\leadsto [t]$. 
      Each traversal in $\widetilde X$ is either a self-loop or crosses a diode, and thus each traversal in ${\pi_\sim}_\circ^*(\widetilde X)$ is in $G$. By \autoref{lem:unchanging char}, ${\pi_\sim}_\circ^*(\widetilde X)\in G$. Since $G$ is a gizmo and ${\pi_\sim}_\circ^*(\widetilde X)\leadsto [t]$, also $[t]\in G$.
    \end{proof}

  \subsection{\texorpdfstring{$[X\implies X^{-1}]$}{[X->X']} unchanging gizmos}
    This class is even weaker than unchanging gizmos, and is the subject of our final universality result.

    \begin{theorem}\label{thm:wire universal reversible unchanging}
      The wire (\autoref{fig:wire}) is universal for $[X\implies X^{-1}]$ unchanging prefix-closed gizmos with finitely many locations.
    \end{theorem}

    \begin{proof}
      The gizmos in question satisfy four implication properties: $$X,Y\implies XY;\;\;\;\; XY\implies X;\;\;\;\; XY\implies Y;\;\;\;\; X\implies X^{-1}.$$ Note in particular that if $[a\to b]$ is allowed by such a gizmo, then so is $[b\to a]$.

      Our proof is very similar to the proof of \autoref{thm:diode universal unchanging}, but using wires instead of diodes. We call the locations of the wire $I$ and $O$, so the wire in the minimal prefix-closed gizmo containing $(I\to O|O\to I)^*$.

      Let $G$ be a nonempty $[X\implies X^{-1}]$ unchanging prefix-closed gizmo. Our simulation has a wire labeled $a\leftrightarrow b$ for each pair of opposite traversals $a\to b$ and $b\to a$ with $[a\to b]$ and $[b\to a]$ both in $G$; this is equivalent to either one being in $G$. For each $a\in\locs G$, we identify all locations of the form $I_{a\leftrightarrow\cdot}$ or $O_{\cdot\leftrightarrow a}$ into a single location, which we identify with $a$. Let $G_\otimes$ be the tensor product of the wires and $G'$ be the resulting simulated gizmo.

      To show that $G=G'$, by \autoref{lem:unchanging char} it suffices to show that they agree on length-one traversal sequences. If $[a\to b]\in G$, then there is a wire labeled either $a\leftrightarrow b$ or $b\leftrightarrow a$. Then $[I_{a\leftrightarrow b}\to O_{a \leftrightarrow b}]$ or $[O_{b\leftrightarrow a}\to I_{b\leftrightarrow a}]$, respectively, is a witness for $[a\to b]\in G'$.

      Conversely, suppose $[t]\in G'$. Then there is some $\widetilde X\in G_\otimes$ with ${\pi_\sim}_\circ^*(\widetilde X)\leadsto [a\to b]$. Each traversal in $\widetilde X$ is either a self-loop or is one direction of $I_{a'\leftrightarrow b'}\leftrightarrow O_{a'\leftrightarrow b'}$ across some wire. So each traversal in ${\pi_\sim}_\circ^*(\widetilde X)$ is either a self-loop or one direction of $a'\leftrightarrow b'$, and in either case is in $G$. By \autoref{lem:unchanging char}, ${\pi_\sim}_\circ^*(\widetilde X)\in G$, so $[t]\in G$.
    \end{proof}

\section{Future directions}\label{sec:future}

  We have defined a formal notion corresponding to the simulation of motion-planning gadgets studied in previous work \cite{pullingblocks,planardoors,iogadgets,2statereversible,revdetdag,jaysonthesis}, and proved a handful of both positive and negative results about the existence of simulations. Each of our results is a partial answer to \autoref{ques:gizmo sim prefix-closed}, which is itself a special case of \autoref{ques:gizmo sim}. In particular, each of our universality results exactly characterizes the gizmos which a specific small set of gizmos can simulate. A far-reaching goal would be to obtain a complete answer to \autoref{ques:gizmo sim}, but there is a lot more work left to do if we are to fully understand gadget simulation, both within our formalism and beyond it.

  \subsection{Within the system}
    First, we pose several problems about gizmo simulation as we have defined it, which would contribute to answering \autoref{ques:gizmo sim}.
    \begin{itemize}
      \item What other interesting classes of gizmos are closed under simulation? Can they be described in terms of implication properties, or another infinite family of closed properties? Can we find universal sets of gizmos for them?
      \item Can we define weakly bounded gizmos (\autoref{def:weakly bounded}) without resorting to NFAs? What about OSP, CSP, or USP gizmos?
      \item Can we find universal sets of gizmos for other closed classes we
        have defined? Our method for proving universality seems to work fairly
        generally, so likely without too much trouble we can adapt it to
        additional classes. For instance, a reasonable
        candidate for universality for balanced gizmos would be something like
        the minimal prefix-closed gizmo containing $(A\to B,C\to D,B\to A,D\to
        C)^*$.
      \item It would be particularly exciting to prove infinitely many universality results to match our infinite family of closed classes. Can we find a universal set for any implication property? Perhaps it helps to impose a further constraint on the implication property, such as that it has only one antecedent.
      \item In \autoref{sec:o-i subclasses}, we gave several universality proofs all following essentially the same template.
        Can we prove a more general result that covers all of them?
      \item What about universality for classes of gizmos that are not prefix-closed? For instance, can we adapt \autoref{thm:door universal all} to show that the set containing all gizmos corresponding to the door gadget, in different states and with different target sets, is universal for regular gizmos?
      \item One approach to characterizing simulability is to define, for each
        gizmo $G$, the class $\mathcal C_G$ of gizmos which $G$ simulates.
        This class is immediately closed under simulation, and has $G$ as a universal gizmo.
        For a finite collection of gizmos, such as those which have 2 locations and
        (are recognized by an NFA with) at most 2 states, it may be tractable
        to determine which of these gizmos simulate each other, defining a
        preorder on them and determining which $\mathcal C_G$ are equal. This
        may in turn lead to insights toward a more direct characterization of
        $\mathcal C_G$ for specific gizmos.
      \item What can we say about relationships between gizmo classes? In
        complexity theory, people care about results like
        $\text{BPP}\subset\Sigma_2^{\text P}$, but in this paper we have
        largely ignored inclusions between gizmo classes like this (with some
        exceptions, such as \autoref{cor:strictly => weakly bounded}).
        Just as with complexity theory and completeness, one way to prove such
        results is using universality,
        such as \autoref{cor:o-i wb}.
      \item What are the applications to complexity theory? Gadgets were
        invented for proving hardness, so studying them should give insight
        into complexity theory. Sometimes there are upper bounds corresponding
        to closed classes of gizmos; for instance, we claim without proof that
        targeted set reconfiguration with any finite set of weakly bounded
        gizmos is in NP.
        The notion of gizmos has been useful for establishing
        PSPACE-hardness of Push-1 \cite{push-1}.
    \end{itemize}

  \subsection{Outside the system}
    Finally, we pose several problems about gadget simulation which are not specifically about gizmos. These are situations outside the limited scope of targeted set reconfiguration which gizmos are appropriate for. Each of these situations would require a new notion of simulation, and possibly a new notion of gadgets when gizmos are not sufficient. These appear to vary in difficulty from being resolved by a minor modification to gizmo simulation, to requiring a brand new formalism which likely needs to be significantly more complicated than gizmos.

    \begin{description}
      \item[Planarity.]
        Prior work has extensively used gadgets to prove hardness of planar problems, and thus
        considered planar networks of gadgets
        \cite{2statereversible,revdetdag,nintendo,atomix,jaysonthesis,mariodoors,pullingblocks,viglietta,robots}.
        MIT Hardness Group \cite{push-1} briefly defines planar gizmos and simulation,
        but they leave a lot unsaid: how do the identities of \autoref{sec:gizmo props} carry over?
        Which of our universality results hold in the planar setting?
        Does planarity introduce any interesting new closed classes?
        When is there a simulation but \emph{not} a planar simulation?
      \item[Reconfiguration.] Gizmos are able to handle targeted (set) reconfiguration, but not reconfiguration where the agent is allowed to end anywhere. Can we define a notion of simulation which preserves hardness of reconfiguration problems? The difficulty arises when the agent ends inside a simulation; we would likely need to make sure that it is impossible to win the reconfiguration problem while inside a simulation.
      \item[Input/output gadgets.] Input/output gadgets, studied by Demaine et al.\ \cite{iogadgets}, are the gadget framework's answer for fully deterministic situations, like a train following tracks according to the behavior of switches. Can we describe this situation using something like gizmos?
      \item[1-toggle-protected.]
        In some contexts, we are not able to build freely usable wires,
        but can instead only connect gadgets with wires that act as 1-toggles.
        This model is used by Akitaya et al.\
        \cite{robots} to prove PSPACE-hardness for problems where traversing a
        wire requires moving a resource across it, so wires are naturally
        balanced. What can we say about simulations with this
        constraint?
      \item[No branching hallways.] To generalize both input/output gadgets and
        1-toggle-protected motion planning, what if we change how we are
        allowed to connect locations? Our notion of simulations allows
        us to connect any number of locations.
        If we prefer to connect only two locations at a time,
        the natural operation seems to be connecting and removing pairs of
        locations. To reintroduce merging many locations, we can allow the
        branching hallway in our simulations.%
        \footnote{In fact, the motion-planing gadget framework has been described this way \cite{2statereversible}.}
        But when we `connect' two locations, it does not need to be with a
        wire:
        in the 1-toggle-protected model, it's with a 1-toggle,
        and input/output gadgets can be thought of as `diode-protected'.
        Can we say anything in general about
        this kind of model?
      \item[Multiple agents.] Often, such as in the situations considered by
        Holzer and Schwoon \cite{atomix} and Akitaya et al.\ \cite{robots}, an
        agent is allowed to control several `robots' in disparate locations.
        Coulombe et al.\ \cite{manyrobots} considered the gadget framework in this context.
        Can we adapt gizmos to handle multiple agents?
        It seems we would need to allow multiple agents to be `inside' a gizmo
        simultaneously.
      \item[Multiplayer.] Multiplayer games on systems of gadgets have been studied before \cite{revdetdag}, and naturally describe many situations with multiple agents with conflicting goals. There are several issues that arise, and a full theory of multiplayer gadget simulation would need to address all of them. Here are a few:
        \begin{description}
          \item[Multiple agents.] If the multiplayer game has an agent controlled by each player,
            studying it appears strictly harder than the single-player many-agent case.
          \item[One-player incentives.] We need to know not just which sequences are legal, but when one player can choose to make a sequence stop being legal. This is related to the one-player incentives discussed in \autoref{sec:ignore irr diff}. By analogy with the difference between 1-player SAT and 2-player QBF, it seems we need to replace traversal sequences with some notion of `quantified' traversal sequences, possibly decorating each traversal with either $\forall$ or $\exists$.
          \item[Superposition.] Somewhat similarly, for one-player motion planning the agent can always know in advance what they will need to do, and thus choose the correct state of a gadget whenever the gizmo representing it would enter a superposition. In multiplayer, which traversals a player will want available can depend on what the other player does, which can depend on which state of the superposition was chosen.
          \item[Timing.] Hardness proofs for multiplayer games using the gadget framework need to worry about how long it takes players to do things. The sections of Demaine, Hendrickson, and Lynch \cite{revdetdag} on multiplayer problems spend a lot of time building complicated timer gadgets and ensuring that paths are just the right length to prevent each player from `cheating'. Multiplayer simulation would need to consider how long it takes to traverse a simulation, and be robust to (or prevent) the other player entering the simulation during this interval.
          \item[Visibility.] If we want to consider games with imperfect information, such as those considered by Demaine, Hendrickson, and Lynch \cite{revdetdag}, we need to define what information each player gets. We need some map from the location of a player to the set of states a gadget might be in given the information they can see at that location. How does such a map transform under the operations of simulation?
        \end{description}
    \end{description}

\bibliographystyle{alpha}
\bibliography{main}

\appendix

\section{Proofs of basic properties}\label{app:proofs}
  In this appendix, we prove the results stated in \autoref{sec:gizmo props}.

  \propgizmoafter*

  \begin{proof}
    These are all straightforward.
    \begin{enumerate}
      \item We must show $G[X]=\{Y\mid XY\in G\}$ is transitive and has self-loops. For transitivity, 
        \begin{align*}
          Y[a\to b,b\to c]Z\in G[X]&\iff XY[a\to b,b\to c]Z\in G\\&\implies XY[a\to c]Z\in G\iff Y[a\to c]Z\in G[X].
        \end{align*}
        For self-loops,
        \begin{align*}
          YZ\in G[X]&\iff XYZ\in G\\&\implies XY[a\to a]Z\in G\iff Y[a\to a]Z\in G[X].
        \end{align*}
      \item $Z\in G[X][Y]\iff YZ\in G[X]\iff XYZ\in G\iff Z\in G[XY]$.
      \item We have $YZ\in G\implies Y\in G$, so
        \begin{align*}
          YZ\in G[X]\iff XYZ\in G\implies XY\in G\iff Y\in G[X].
        \end{align*}
    \end{enumerate}
  \end{proof}

  \tensorproductgizmo*

  \begin{proof}
    For transitivity, suppose $X[a\to b,b\to c]Y\in\bigotimes\limits_{i\in I}G_i$. Then for some $i,i'\in I$, we have $a,b\in \locs G_i$ and $b,c\in\locs G_{i'}$. So $i=i'$ and $\locs G_i$ contains all three locations. Thus each traversal in $X[a\to c]Y$ is on a single multiplicand. The restriction $(X[a\to b,b\to c]Y)|_{\locs G_i}=X_{\locs G_i}[a\to b,b\to c]Y_{\locs G_i}\in G_i$, so $X_{\locs G_i}[a\to c]Y_{\locs G_i}=(X[a\to c]Y)|_{\locs G_i}\in G_i$. The other restrictions do not change when we contract $[a\to b,b\to c]$. Hence $X[a\to c]Y\in\bigotimes\limits_{i\in I}G_i$.

    For self-loops, suppose $XY\in\bigotimes\limits_{i\in I}G_i$ and $a\in\locs G_i$. Then $X_{\locs G_i}Y_{\locs G_i}\in G_i$, so $X_{\locs G_i}[a\to a]Y_{\locs G_i}\in G_i$, and other restrictions do not change upon inserting $a\to a$. The only new traversal $a\to a$ is on $\locs G_i$, so $X[a\to a]Y\in\bigotimes\limits_{i\in I}G_i$.
  \end{proof}

  \propquotientgizmo*

  \begin{proof}
    Transitivity is immediate from the definition of $G/{\sim}$. For self-loops, suppose $XY\in G/{\sim}$ and $[a]\in\locs G/{\sim}$. Then $XY$ is a transitive contraction of ${\pi_\sim}_\circ^*(Z)$ for some $Z\in G$. We can decompose $Z$ as $Z=X' Y'$ where ${\pi_\sim}_\circ^*(X')\leadsto X$ and ${\pi_\sim}_\circ^*(Y')\leadsto Y$. Since $G$ is a gizmo, $X'[a\to a]Y'\in G$. But ${\pi_\sim}_\circ^*(X'[a\to a]Y')\leadsto X[[a]\to[a]]Y$, so we have $X[[a]\to[a]]Y\in G/{\sim}$.
  \end{proof}

  \propsubgizmo*

  \begin{proof}
    If $X[a\to b,b\to c]Y\in G|_L$, then $X[a\to b,b\to c]Y\in G$, so $X[a\to c]Y\in G$. But all the locations in $X[a\to c]Y$ are in $L$, so $X[a\to c]Y\in G|_L$. Next, if $XY\in G|_L$ and $a\in L$, then $X[a\to a]Y\in G$ and again all locations are in $L$, so $X[a\to a]Y\in G|_L$.
  \end{proof}

  \propsimaftercommute*

  \begin{proof} Let $Y$ be a traversal sequence on the appropriate set.
    \begin{enumerate}
      \item Each traversal in $X$ must be on a single multiplicand. If this is not also true of $Y$, then $Y$ is in neither gizmo. Otherwise,
        \begin{align*}
          Y\in\left(\bigotimes_{i\in I}G_i\right)[X]&\iff XY\in\bigotimes_{i\in I}G_i \\
                                                    &\iff \forall i\in I:(XY)|_{\locs G_i}\in G_i \\
                                                    &\iff \forall i\in I:Y|_{\locs G_i}\in G_i[X|_{\locs G_i}] \\
                                                    &\iff Y\in\bigotimes_{i\in I}(G_i[X|_{\locs G_i}]).
        \end{align*}
      \item The union comes from the fact that there may be many traversal sequences in $G$ corresponding to $X$, and $(G/{\sim})[X]$ is the superposition of all states reachable by such sequences. Formally:
        \begin{align*}
          Y\in(G/{\sim})[X] &\iff XY\in G/{\sim} \\
                            &\iff \exists \widetilde{XY}\in G: {\pi_\sim}_\circ^*(\widetilde{XY})\leadsto XY \\
                            &\iff \exists \widetilde X, \widetilde Y: \widetilde X\widetilde Y\in G~\&~ {\pi_\sim}_\circ^*(\widetilde X)\leadsto X~\&~{\pi_\sim}_\circ^*(\widetilde Y)\leadsto Y \\
                            &\iff \exists \widetilde X: {\pi_\sim}_\circ^*(\widetilde X)\leadsto X~\&~ Y\in G[\widetilde X]/{\sim} \\
                            &\iff Y\in\bigcup_{\stackrel{\widetilde X\in\travseq{\locs G}}{{\pi_\sim}_\circ^*(\widetilde X)\leadsto X}}G[\widetilde X]/{\sim}.
        \end{align*}
      \item A sequence $Y\in\travseq L$ is in each gizmo if and only if $XY\in G$, since both $X$ and $Y$ are on $L$.
    \end{enumerate}
  \end{proof}

  \propsimalgebra*

  \begin{proof}
    The isomorphisms are the obvious bijections between location sets.

    \begin{enumerate}
      \item Whether a traversal has both locations on the same $G_{ih}$ is clearly equivalent for both sides. Let $X$ be a traversal sequence on $\bigsqcup\limits_{i\in I,h\in H_i} \locs G_{ih}$ in which every traversal is on a single gizmo. Then
        \begin{align*}
          X\in\bigotimes\limits_{i\in I}\bigotimes\limits_{h\in H_i}G_{ih}
          &\iff \forall i\in I: X\left|_{\bigsqcup\limits_{h\in H_i}\locs G_{ih}}\right.\in\bigotimes\limits_{h\in H_i}G_{ih} \\
          &\iff \forall i\in I, h\in H_i: \left(X\left|_{\bigsqcup\limits_{h\in H_i}\locs G_{ih}}\right.\right)\big|_{\locs G_{ih}}\in G_{ih} \\
          &\iff \forall i\in I, h\in H_i: X|_{\locs G_{ih}}\in G_{ih} \\
          &\iff X\in\bigotimes\limits_{(i,h)\in\bigsqcup\limits_{i\in I} H_i}G_{ih}.
        \end{align*}
      \item Suppose $X\in G/{\sim}/{\sim'}$. Then ${\pi_{\sim'}}_\circ^*(Y)\leadsto X$ for some $Y\in G/{\sim}$. But then ${\pi_\sim}_\circ^*(Z)\leadsto Y$ for some $Z\in G$. So we have ${\pi_{\sim'}}_\circ^*({\pi_\sim}_\circ^*(Z))\leadsto{\pi_{\sim'}}_\circ^*(Y)\leadsto X$. Under the isomorphism between $\locs G/{\sim}/{\sim'}$ and $\locs G/(\sim'\circ\sim)$, we have $\pi_{(\sim'\circ\sim)})Z)\leadsto X$, so $X\in G/(\sim'\circ\sim)$.

        Conversely, suppose $X\in G/(\sim'\circ\sim)$. Then $\pi_{(\sim'\circ\sim)}(Z)\leadsto X$ for some $Z\in G$. Then we can take $Y={\pi_\sim}_\circ^*(Z)\in G/{\sim}$, and up to the same isomorphism ${\pi_{\sim'}}_\circ^*(Y)\leadsto X$, so $X\in G/{\sim}/{\sim'}$.

      \item For $G|_L|_{L'}$ to be defined, $L'\subset L$, so $G|_L|_{L'}=G\cap\travseq L\cap\travseq{L'}=G\cap\travseq{L'}=G|_{L'}$.
      \item Whether both locations of a traversal are on the same multiplicand is clearly equivalent on both sides, since $\sim_i$ is confined to $\locs G_i$. 

        Take $X\in\bigotimes\limits_{i\in I}G_i/{\sim_i}$, so $X|_{\locs G_i/{\sim_i}}\in G_i/{\sim_i}$. But then ${\pi_{\sim_i}}_\circ^*(Y_i)\leadsto X|_{\locs G_i/{\sim_i}}$ for some $Y_i\in G_i$. Let $\widetilde X\in\travseq{\bigsqcup\limits_{i\in I}\locs G_i}$ be the interleaving of $Y_i$ corresponding to $X$ (thought of as an interleaving of $X|_{\locs G_i/{\sim_i}}$).
        Then $\widetilde X\in\bigotimes\limits_{i\in I} G_i$, and ${\pi_{\bigsqcup\limits_{i\in I}\sim_i}}_\circ^*\left(\widetilde X\right)\leadsto X$, so $X\in\left.\bigotimes\limits_{i\in I} G_i\right/\left(\bigsqcup\limits_{i\in I}\sim_i\right)$.

          Conversely, take $X\in\left.\bigotimes\limits_{i\in I} G_i\right/\left(\bigsqcup\limits_{i\in I}\sim_i\right)$, so we have ${\pi_{\bigsqcup\limits_{i\in I}\sim_i}}_\circ^*\left(\widetilde X\right)\leadsto X$ for some $\widetilde X\in\bigotimes\limits_{i\in I}G_i$.
            Each contraction occurs between traversals on the same multiplicand, so they can all be performed on each $\widetilde X|_{\locs G_i}$ separately. That is, ${\pi_{\sim_i}}_\circ^*(\widetilde X|_{\locs G_i})\leadsto X|_{\locs G_i/{\sim_i}}$, so $X|_{\locs G_i/{\sim_i}}\in G_i/{\sim_i}$, and hence $X\in\bigotimes\limits_{i\in I}G_i/{\sim_i}$.

          \item Once again, it is clearly equivalent on both sides whether the locations of a traversal come from the same gizmo. Conditioned on this being true for a traversal sequence $X\in\travseq{\bigsqcup\limits_{i\in I}L_i}$,

            \begin{align*}
              X\in\bigotimes_{i\in I}G_i|_{L_i}
          &\iff \forall i\in I: X|_{L_i}\in G_i|_{L_i} \\
          &\iff \forall i\in I: X|_{\locs G_i}\in G_i|_{L_i} \\
          &\iff \forall i\in I: X|_{\locs G_i}\in G_i \\
          &\iff X\in\bigotimes_{i\in I}G_i \\
          &\iff X\in\left.\bigotimes_{i\in I}G_i\right|_{\bigsqcup\limits_{i\in I}L_i}.
            \end{align*}
            Note that we use the fact that $X$ is on $\bigsqcup\limits_{i\in I}L_i$.
          \item Suppose $X\in G|_L/{\sim}$. Then ${\pi_\sim}_\circ^*(Y)\leadsto X$ for some $Y\in G|_L$. Then we have $Y\in G$, and ${\pi_\sim}_\circ^*(Y)={\pi_{(\sim\cup=)}}_\circ^*(Y)$, so $X\in G/(\sim\cup=)$. Since $X$ is on $L/{\sim}$, also $X\in G/(\sim\cup=)|_{L/{\sim}}$.

            Now suppose $X\in G/(\sim\cup=)|_{L/{\sim}}$, and think of $X$ as a traversal sequence on $\locs G/(\sim\cup=)$. Then ${\pi_{(\sim\cup=)}}_\circ^*(Y)\leadsto X$ for some $Y\in G$. 
            Suppose a traversal in $Y$ has a location $a$ not in $L$. Then this location must be contracted away in the conversion to $X$, so the appropriate location $b$ in an adjacent traversal in $Y$ must be in the same equivalence class under $(\sim\cup=)$ as $a$. But the only nontrivial relations are between elements of $L$, so $a=b$ and this transitive contraction can be performed in $Y$ before taking the quotient (since $G$ is transitive). Hence, by taking $Y$ to have minimal length, we can assume $Y$ is on $L$. Thus $Y\in G|_L$, and $X$ is a transitive contraction of ${\pi_{\sim}}_\circ^*(Y)$, so $X\in G|_L/{\sim}$.
    \end{enumerate}
  \end{proof}

  \lemsimtransitive*

  \begin{proof}
    Since $S'$ simulates $G$, we have $G \cong \bigotimes\limits_{i\in I}G_i/{\sim}|_L$ with $G_i\in S'$, $\sim$ an equivalence relation on $\bigsqcup\limits_{i\in I}\locs G_i$, and $L\subset\left.\bigsqcup\limits_{i\in I}\locs G_i\right/{\sim}$. For each $i\in I$, since $S$ simulates $G_i$, we have $G_i \cong \bigotimes\limits_{h\in H_i}G_{ih}/{\sim}_i|_{L_i}$ with $G_{ih}\in S$. For sanity, assume $L_i=\locs G_i$ and these isomorphisms are the identity; otherwise we would need to adjust $\sim$ and $L$ according to the isomorphisms. We proceed algebraically using \autoref{prop:sim algebra}:
      \begin{align*}
        G &\cong \left.\left.\bigotimes_{i\in I}G_i\right/{\sim}~\right|_{L} \\
          &\cong \bigotimes_{i\in I}\left.\left.\left(\bigotimes_{h\in H_i}G_{ih}/{\sim}_i|_{L_i}\right)\right/{\sim}~\right|_{L} \\
          &\cong \left.\left.\bigotimes_{i\in I}\left.\left(\bigotimes_{h\in H_i}G_{ih}/{\sim}_i\right)\right|_{\bigsqcup\limits_{i\in I}L_i}\right/{\sim}~\right|_{L} \\
          &\cong \left.\left.\bigotimes_{i\in I}\left.\left(\bigotimes_{h\in H_i}G_{ih}/{\sim}_i\right)\right/(\sim\cup=)~\right|_{\left.\bigsqcup\limits_{i\in I}L_i\right/{\sim}}\right|_{L} \\
          &\cong \left.\left.\bigotimes_{i\in I}\left(\bigotimes_{h\in H_i}G_{ih}/{\sim}_i\right)\right/(\sim\cup=)~\right|_{L} \\
          &\cong \left.\left.\left.\bigotimes_{i\in I}\bigotimes_{h\in H_i}G_{ih}\right/\bigsqcup_{i\in I}{\sim}_i\right/(\sim\cup=)~\right|_{L} \\
          &\cong \left.\left.\left.\bigotimes_{(i,h)\in\bigsqcup I}G_{ih}\right/\bigsqcup_{i\in I}{\sim}_i\right/(\sim\cup=)~\right|_{L} \\
          &\cong \left.\left.\bigotimes_{(i,h)\in\bigsqcup I}G_{ih}\right/\left((\sim\cup=)\circ\bigsqcup_{i\in I}{\sim}_i\right)~\right|_{L}.
          \end{align*}
          For the finite simulation case, if $I$ and $H_i$ are all finite, then so is $\bigsqcup I = \{(i,h)\mid i\in I,h\in H_i\}$.
  \end{proof}

  \coreasysim*

  \begin{proof}
    These follow from \autoref{lem:sim transitive} by making some components of simulations trivial:
    \begin{enumerate}
      \item $\{G_i\}_{i\in I}$ simulates $\bigotimes\limits_{i\in I}G_i$, by taking $\sim$ to be equality and $L=\bigcup\limits_{i\in I}\locs G_i$.
      \item $G$ simulates $G/{\sim}$, by taking $I=\{0\}$, $G_0=G$, and $L=\locs G/{\sim}$.
      \item $G$ simulates $G|_L$, by taking $I=\{0\}$, $G_0=G$, and $\sim$ to be equality.
    \end{enumerate}
    Here we use the fact that $G$, $\bigotimes_{i\in\{1\}}G$, $G/{=}$, and $G|_{\locs G}$ are all isomorphic, and tensor product, quotient, and subgizmo preserve isomorphism.
  \end{proof}

\end{document}